\documentclass[a4paper,english,numberwithinsect,nolineno]{socg-lipics-v2021}

\hideLIPIcs
\usepackage{microtype} 

\graphicspath{{./figures/}}

\usepackage[LGR, T1]{fontenc}
\usepackage[utf8]{inputenc}
\usepackage{lmodern, amsmath}

\usepackage{hyperref}
\usepackage{xcolor}
\definecolor{darkgreen}{RGB}{0,100,0}
\definecolor{darkred}{RGB}{139,0,0}

\usepackage{graphicx}
\usepackage{tikz}
\usetikzlibrary{arrows.meta}
\usetikzlibrary{calc}
\usetikzlibrary{decorations.pathmorphing}
\usetikzlibrary{positioning}
\usepackage{mathtools, amsmath, amsthm, amssymb}
\usepackage{booktabs}
\usepackage[linesnumbered,ruled,vlined]{algorithm2e}

\newcommand\R{\mathbb{R}}

\newcommand{\M}{\mathcal{M}}

\newcommand{\Sphere}{\mathbb{S}}
\newcommand{\symm}{\operatorname{sym}}

\newcommand {\scalprod}[2] {{\langle #1 , #2 \rangle}}

\newcommand{\norm}[1]      {\|{#1}\|}

\newcommand{\Skip}[1]      {}

\def\barroman#1{\sbox0{#1}\dimen0=\dimexpr\wd0+1pt\relax
  \makebox[\dimen0]{\rlap{\vrule width\dimen0 height 0.06ex depth 0.06ex}%
    \rlap{\vrule width\dimen0 height\dimexpr\ht0+0.03ex\relax 
            depth\dimexpr-\ht0+0.09ex\relax}%
    \kern.5pt#1\kern.5pt}}

\title{
Visualising persistence transforms and bifurcation sets: Bouquet2D and BouquetPHT 
}
\titlerunning{ Bouquet2D and BouquetPHT}

\author{Erin Chambers}{University of Notre Dame\\{[Notre Dame, IN, USA]}}{echambe2@nd.edu}{https://orcid.org/0000-0001-8333-3676}{Supported by NSF award 2444309.}

\author{Shankha Shubhra Mukherjee}{University of Notre Dame\\{[Notre Dame, IN, USA]}}{smukher4@nd.edu}{https://orcid.org/0009-0009-6779-059X}{}

\author{
Rohit Roy}{Inria Centre d'Universit{\'e} C{\^o}te d'Azur\\{[Sophia Antipolis, France]}  }{rohit.a.roy@inria.fr}{https://orcid.org/0009-0002-1927-2172}{Supported by the French National Science Agency (ANR) under the StratMesh grant (ANR-24-CE48-1899).}

\author{
Mathijs Wintraecken}{Inria Centre d'Universit{\'e} C{\^o}te d'Azur\\{[Sophia Antipolis, France]}  }{mathijs.wintraecken@inria.fr}{https://orcid.org/0000-0002-7472-2220}{Supported by the French National Science Agency (ANR) grant StratMesh (ANR-24-CE48-1899) and the welcome package from IDEX of the Universit{\'e} C{\^o}te d'Azur (ANR-15-IDEX-01).
}

\authorrunning{E. Chambers, S. Mukherjee, R. Roy, 
and M. Wintraecken}

\Copyright{Erin Chambers, Shankha Shubhra Mukherjee, Rohit Roy, and Mathijs Wintraecken}



\funding{}

\acknowledgements{We thank Chris Fillmore and Elizabeth Stephenson for preliminary discussions. We are grateful to Hannah Schreiber for her input on GUDHI.
Mathijs Wintraecken expresses his gratitude for the administrative support he received from Sophie Honnorat, Stephanie Verdonck, and Vanessa Wallet at Inria in general and the administrative staff at the University of Notre Dame  during his visit there. 
}

\begin{document}

\maketitle

\begin{abstract}
Persistent homology transforms have emerged as a powerful topological summary for shape analysis.  The Persistent Homology Transform (PHT) encodes the shape via a sublevel set persistence diagram in every possible direction.  The Radial Persistence Transform (RPT) in contrast gives a persistence diagram for every point in the ambient space via a distance filtration.  Both are injective, and have seen success for data analysis pipelines as a shape descriptor.  In either setting, a 1-parameter time varying set of functions yields a vineyard, and a recent line of papers has shown the monodromy and  knotting can occur in these vineyards, even in low dimensions.

We present two interactive web tools for studying vineyards: \textsc{Bouquet2D} for the RPT of planar shapes along loops of centres, and \textsc{BouquetPHT} for the PHT of curves and surfaces in $\mathbb{R}^3$ along loops of directions on the sphere. The bifurcation set, where critical points become degenerate or critical values coincide, provides a geometric framework for studying changes in the persistence diagrams.
Both tools display bifurcation sets alongside the resulting vineyards and let users edit spline-based loops to explore vineyard topology and monodromy. For the planar RPT, we build on Bruce, Giblin, and Gibson's work on symmetry and focal sets. For the PHT in $\mathbb{R}^3$, we define the bifurcation set explicitly and give algorithms to compute it for curves and surfaces. The classical paraboloid lifting relates the planar RPT of a curve to the PHT of its lift in $\mathbb{R}^3$.

\end{abstract}

\section{Introduction}

Topological data analysis (TDA) seeks computable topological invariants that are useful in shape analysis pipelines.  Perhaps the central technique in the field is persistent homology, {see e.g.~\cite{ChazalMichel2021, DeyWang2022, FrosiniEtAl2026, Munch2017, PolterovichWeinberger2025,  SchniderSlotWeber2025, Virk2022} for recent introductions,} which encodes the homology groups of a space equipped with a real-valued function as a set of points in the plane, each of which corresponds to a topological feature that is born and then dies along the sublevel set filtration of a space with respect to the function. 


The Persistent Homology Transform (PHT), introduced by Turner, Mukherjee, and Boyer~\cite{Curry2022,PL-TMB2014}, associates to a shape $M\subset\mathbb{R}^d$ the persistence diagrams of the height functions $h_v(x)=\langle x,v\rangle$, indexed by directions $v\in S^{d-1}$. Each direction therefore describes a sweep of the shape by parallel hyperplanes. The transform is injective on suitable classes of shapes: although an individual persistence diagram discards geometric information, the full family determines the original object. This property, together with its use in statistical shape analysis, has motivated substantial interest in the PHT and its generalizations. The Radial Persistence Transform (RPT), introduced as a special case of a more general object by Onus, Otter, and Turke\v{s}~\cite{Shoving}, instead studies a shape via distance from a point $c\in\mathbb{R}^d$. Here we use the squared-distance functions $r_c(x)=|x-c|^2$, whose sublevel sets are intersections of the shape with expanding balls. Thus, the PHT is parameterized by a sphere of directions, whereas the RPT is parameterized by the set of points in the ambient space. Radial filtrations also fit into the broader family of transforms based on distance to affine subspaces~\cite{Shoving}.

A path through either parameter space produces a one-parameter family of functions and hence a time-varying family of persistence diagrams, known as a vineyard. 
By stability, points in persistence diagrams vary continuously with the parameter, tracing out curves called vines \cite{CohenSteiner2006, turner2026representingvineyardmodules}, allowing the evolution of topological features to be studied as the direction or centre moves. Vineyards were introduced by Cohen-Steiner, Edelsbrunner, and Morozov~\cite{CohenSteiner2006}, together with an algorithm for updating persistence pairings as a filtration changes. These objects have many applications across topological data analysis \cite{Bergomi2020, DeeAlgar2021, Yoo2016}.
When the parameter follows a closed loop, the initial and final diagrams agree, but individual points need not return to their original positions~\cite{Arya2024}. Instead, they may undergo a nontrivial permutation, giving rise to monodromy. Closed vineyards can also exhibit knotting and linking; indeed, prior work shows that every link can occur within a closed vineyard~\cite{chambers2025braidingvineyards}. These phenomena reveal structure in a family of persistence diagrams that is invisible in any single diagram.

\subparagraph{The bifurcation set}
Studying this structure experimentally requires connecting several geometric objects: the input shape, a path through the parameter space, and the vineyard generated by that path. A visualisation of the vineyard alone does not explain which geometric events produce its behavior, nor how to choose a loop that exhibits a particular phenomenon. For this purpose, it is useful to identify the parameter values at which {the function is not Morse, that is} critical points become degenerate or distinct critical points have equal function values. 
{These points} form the bifurcation set of the family {of functions}. Away from this set, {points in the persistence diagram} 
can be continued locally {in parameter space}, and their birth and death values of the points in the persistence diagram 
retain their order. The bifurcation set therefore provides a geometric guide to the events that can affect persistence as the parameter varies.

For the RPT of a smooth planar curve, this guide has a classical description: equal critical values of the squared-distance function correspond to circles tangent to the curve at distinct points, whose centres form the symmetry set (perhaps after taking the closure, depending on convention)~\cite{Bruce1985symmetry}.  Degenerate critical points give the focal set, or evolute, and the union of the symmetry and focal sets forms the bifurcation set. These objects were studied extensively in singularity theory, see e.g.~\cite{arnol1993singularity,Bruce1985symmetry,bruce1992curves, damon2017medial, Looijenga1974Thesis, porteous1971normal}. 
Recent work~\cite{chambers2026singularsourcevineyardmonodromy} connects this geometry to radial vineyards, identifying the local singularity configurations that can support monodromy. This connection motivates a computational approach in which the bifurcation set and the vineyard are explored together: the former helps users select and interpret loops, while the latter reveals the resulting behavior of persistence features.

In this paper, we develop this approach through two interactive web-based tools: \textsc{Bouquet2D} for the planar RPT and \textsc{BouquetPHT} for the PHT of curves and surfaces in $\mathbb{R}^3$. Both tools visualise bifurcation sets and vineyards arising from user-controlled loops, either in the plane of centres or on the sphere of directions. Direct manipulation of spline-based loops allows users to explore how changes in the chosen path affect the vineyard. Our aim is to make the relationship between parameter-space geometry and vineyard topology accessible to experimentation, supporting the construction of examples and the investigation of monodromy and linking.

Developing these tools requires algorithms that {compute} 
the relevant bifurcation sets. 
For \textsc{Bouquet2D}, we build on classical methods for the symmetry and focal sets of planar curves, implementing an approach originally outlined by Bruce and Giblin~\cite{Bruce1985symmetry}. A closely related implementation was given by~\cite{Kuijper2003SymmetrySets}, but is no longer available. For \textsc{BouquetPHT}, we develop a description of the bifurcation set for directional height functions and design new algorithms to compute it for curves and surfaces in $\mathbb{R}^3$. These algorithms provide the computational foundation for exploring directional vineyards in three dimensions. 
Together, these contributions turn the geometric study of persistence transforms into an interactive framework for investigating the topology of their vineyards.  We further relate the planar RPT to the PHT of curves lifted onto a paraboloid in $\mathbb{R}^3$, connecting the two settings through a common geometric construction, which gives us a number of interesting examples for study.  




\section{Preliminaries}

\subsection{Persistence and the radial and height filtrations}

While a full review of persistent homology is beyond the scope of this paper, we briefly recall the essentials here, and refer the interested reader to texts for full details, i.e.~\cite{DeyWang2022}.  Throughout, homology is taken with coefficients in a fixed field $\mathbb{F}$
(in our implementation $\mathbb{F}=\mathbb{Z}/2\mathbb{Z}$), and $\M\subset\mathbb{R}^d$
is a smooth compact embedded submanifold without boundary.

Let $f\colon\M\to\mathbb{R}$ be continuous and write
$\M_a=f^{-1}(-\infty,a]$ for its sublevel sets. As $a$ increases, the spaces $\M_a$ form a nested family of spaces, the \emph{sublevel set filtration} of $f$, and for
$a\le b$ the inclusion $\M_a\hookrightarrow\M_b$ induces linear
maps $H_k(\M_a)\to H_k(\M_b)$ in every degree $k$. A class is
\emph{born} at $b$ if it appears in $H_k(\M_b)$ but is not in the image
of $H_k(\M_a)$ for any $a<b$, and it \emph{dies} at $d$ if on entering
$\M_d$ it becomes trivial or merges with a class born earlier. Under
mild tameness assumptions, satisfied for instance when $f$ is Morse or when $f$
is a lower-star function on a finite simplicial complex~\cite{PL-CDGO2016}, this
information is captured by a finite multiset of intervals $[b,d)$, where
$d=\infty$ for classes that survive to $H_k(\M)$. The \emph{persistence
diagram} $\mathrm{Dgm}_k(f)$ is the multiset of points $(b,d)$ with $b<d$,
together with the diagonal counted with infinite multiplicity.  We write $\mathrm{Dgm}(f)=\bigl(\mathrm{Dgm}_k(f)\bigr)_{k\ge 0}$ for the
collection of diagrams in all degrees; when discussing vines and monodromy we
work in an arbitrary but fixed degree $k$, and by abuse of notation also write
$\mathrm{Dgm}(f)$ for $\mathrm{Dgm}_k(f)$.

Points with $d=\infty$ are called
\emph{essential}. Diagrams can be  compared with the bottleneck distance $d_B$, and
they are stable~\cite{CohenSteinerStability,PL-CDGO2016}, so $d_B\bigl(\mathrm{Dgm}_k(f),\mathrm{Dgm}_k(g)\bigr)\;\le\;\|f-g\|_\infty$.  We note that many of our algorithms rely on \emph{extended persistence}, which additionally sweeps back down
through relative homology of superlevel sets, so that essential classes are also paired and every
point of the diagram is finite~\cite{CohenSteiner2008,Turner2024}.

In this paper we will consider the following filtrations:
\begin{definition}[Restricted squared-distance and height functions]\label{def:functions}
For a point $c\in\mathbb{R}^d$ we consider the squared (Euclidean) distance function
from $c$, $d_\mathbb{E}^2 (\cdot,c)\colon\mathbb{R}^d\to\mathbb{R}$, $x\mapsto d_\mathbb{E}^2(x,c)$.
We call its restriction $d_\mathbb{E}^2(\cdot,c)|_{\M}\colon\M\to\mathbb{R}$
the \emph{restricted (squared) distance function}. For a direction $v\in S^{d-1}$, the
\emph{height function} is $h_v\colon\M\to\mathbb{R}$,
$x\mapsto\langle x,v\rangle$.
\end{definition}

Their sublevel sets are
$d_\mathbb{E}^2(\cdot,c)|_{\M}^{-1}(-\infty,a]=\M\cap\overline{B}(c,a)$ and 
$h_v(-\infty,a]{|_{\M}}^{-1}=\M\cap\{x:\langle x,v\rangle\le a\}$: the
\emph{radial filtration} grows a ball about $c$, while the \emph{height}
(or \emph{directional}) \emph{filtration} sweeps a hyperplane orthogonal to $v$
across $\M$.

\begin{definition}[PHT and RPT]\label{def:transforms}
The \emph{persistent homology transform} of $\M$ is the map
$v\mapsto\mathrm{Dgm}(h_v)$ on $S^{d-1}$, and the \emph{radial persistence
transform} is the map $c\mapsto\mathrm{Dgm}(d_\mathbb{E}^2(\cdot,c)|_{\M})$ on
$\mathbb{R}^d$. 
\end{definition}

The PHT~\cite{Curry2022,Ghrist2018,PL-TMB2014} and the RPT~\cite{Shoving} are injective on suitable classes of
shapes. 
Both are also continuous in their parameter: by the triangle inequality,
$|d_\mathbb{E}(x,c)-d_\mathbb{E}(x,c')|\le\|c-c'\|$, and
$|h_v(x)-h_w(x)|\le\|x\|\,\|v-w\|$, so by stability
$c\mapsto\mathrm{Dgm}(d_\mathbb{E}^2(\cdot,c)|_{\M})$ 
and
$v\mapsto\mathrm{Dgm}(h_v{|_{\M}})$ are $\varrho$-Lipschitz (where $\varrho$ is the radius of a bounding ball of $\M$ centred at the origin and in the former case we assume that $c$ is restricted to this ball) with respect to the distance between unit vectors.  
Consequently,
any path in the space of centres or on the sphere of directions yields a continuous
one-parameter family of persistence diagrams. Changes in the combinatorics of these diagrams for a time varying function is governed by the Morse theory of these functions, which we
recall next. 
\subsection{Morse theory and Bifurcation sets}
\label{subsec:morse_theory}

We next briefly recall some essentials of Morse theory, and refer the reader to relevant text for full details~\cite{matsumoto2002introduction,milnor1963morse,Morse1934}. 
Let $\mathcal{M}$ be a smooth manifold without boundary and let $f\colon\mathcal{M}\to\mathbb{R}$ be a smooth function.
A point $x\in\mathcal{M}$ is a \emph{critical point} of $f$ if the differential $df_x$ vanishes on $T_x\mathcal{M}$. 
The number $f(x)$ is then a \emph{critical value}.
At a critical point, the Hessian of $f$ defines a symmetric bilinear form on $T_x\mathcal{M}$, represented in local coordinates by the matrix of second derivatives.
The critical point is \emph{nondegenerate}, or a \emph{Morse critical point}, if this form is non singular, and \emph{degenerate} otherwise.
The \emph{Morse index} of a nondegenerate critical point is the number of negative eigenvalues of its Hessian matrix, counted with multiplicity.


A \emph{Morse function} is a smooth function whose critical points are all nondegenerate. 
Distinct critical points of a Morse function may have the same critical value. However, if there is only one critical point associated to each critical value, we will call the Morse function excellent. 


{Consider a family of functions, all of which are excellent Morse except for a finite number. More precisely, let $f_t \colon M \to \mathbb{R}$, $t \in [0,1]$, be a
smooth one-parameter family such that $f_t$ is excellent Morse for all but finitely
many values of $t$. We call a parameter value $t_0$ at which $f_{t_0}$ fails to be excellent Morse a \emph{bifurcation}. 
There are logically two ways in which a function can be fail to be excellent Morse: 
\begin{itemize} 
\item It can fail to be excellent, that is multiple critical points have the same critical value. The set of centres $c$ for which a radial filtration function $d_{\mathbb{E}} (\cdot,c)|_\M$ fails to be excellent is called the \textbf{symmetry set}. The set of directions $v \in \mathbb{S}^2$ for which the height function $h_v(\cdot)=\scalprod{\cdot}{v}|_{\M}$ restricted to $\M$ fails to be excellent will be called the \textbf{simultaneity set}.  
\item It can fail to be Morse, that is there is a degenerate critical point. The set of centres $c$ for which a radial filtration function $d_{\mathbb{E}} (\cdot,c)|_\M$ fails to be non-degenerate is called the \textbf{focal set}.
The set of directions $v \in \mathbb{S}^2$ for which the height function $h_v(\cdot)=\scalprod{\cdot}{v}|_{\M}$ restricted to $\M$ fails to be non-degenerate will be called the \textbf{inflection set}. 
\end{itemize}

We note that Cerf \cite{Cerf_1970, Hatcher_cerf_theory_1973} proved that any two Morse functions can be connected by a one-parameter family of functions such that each function in the family is only degenerate in one coordinate and this degeneracy is of third order. We stress that for multi-parameter families of functions the picture is significantly more complicated, and is fully treated by singularity theory, see e.g.  \cite{Arnold1972, arnol2003catastrophe, arnol1993singularity, Looijenga1974Thesis}

These notions connect directly to persistence. If $f$ is Morse on the compact
manifold $\M$, the homotopy type of $\M_a$ changes only when $a$
passes a critical value, and passing a critical point of index $k$ attaches a
$k$-cell, which either creates a class in $H_k$ or kills one in $H_{k-1}$. Hence
every finite coordinate of a point of $\mathrm{Dgm}(f)$ is a critical value, and
if $f$ is excellent, each off-diagonal point corresponds to a unique pair of
critical points (or a single critical point, if the point is essential). Along a
path of excellent Morse functions, the critical points move smoothly and their
values never cross, so this pairing cannot change {due to the stability of persistence diagrams~\cite{CohenSteinerStability}, as we'll discuss in more detail in the next subsection}. Only at bifurcations can
points of the diagram collide, appear or disappear.



\subsection{Vineyards and monodromy}


A \emph{vineyard} records how persistence diagrams evolve along a one-parameter family of filtrations~\cite{CohenSteiner2006}.


\begin{definition}[Vineyard]
A closed or periodic \textbf{vineyard} denoted $\mathcal{V}$ of a (smooth) periodic family of functions $f_t$, with $t \in S^1$, is the subset of $S^1 \times \overline{\mathbb{R}}^2$ given by:
\[
\mathcal{V} = \bigcup_{t \in S^1} \{t\} \times \mathrm{Dgm}(f_t)
\]
where $\mathrm{Dgm}(f_t)$ is the persistence diagram of the sublevel set filtration of $f_t$.
\end{definition}

By stability of sublevel-set persistence, we know that persistence diagrams  vary continuously in bottleneck distance~\cite{PL-CDGO2016}.
A continuous trajectory of persistence points is called a \emph{vine}.
Its coordinates record how the birth and death values of a persistence pair change as the centre moves. 
An off-diagonal point of multiplicity one can be followed uniquely for nearby parameter values.
When two diagram points coincide, their continuations through the collision may be ambiguous; see also~\cite{turner2026representingvineyardmodules,giunti2026canopiesgeneralizationvinesvineyards}.


Fix a base parameter $t_0\in S^1$ in a closed vineyard, and consider the finite off-diagonal points of $\mathrm{Dgm}(f_{t_0})$ in a fixed homological degree. 
Following these points along their vines through one traversal of the parameter loop brings them back to the same diagram. 
Whenever this continuation gives a bijection on the starting points, it defines a permutation $\sigma$, called the \emph{monodromy permutation}. 
The vineyard exhibits \emph{nontrivial monodromy} if $\sigma$ moves at least one point \cite{chambers2025braidingvineyards,chambers2026singularsourcevineyardmonodromy}.
If the vines pass through a collision or are connected along the diagonal, the permutation is defined relative to the chosen continuation.



As we have seen in Section~\ref{subsec:morse_theory}, the bifurcation set and changes in the persistence diagram are related. If a family $f_t$ avoids the bifurcation set, that is it is excellent Morse for all $t\in S^1$, then 
each persistence point retains the ranks of its birth and death values in the ordered list of critical values throughout the traversal, c.f.  \cite{chambers2026singularsourcevineyardmonodromy}.


\subsection{Geometry of curves and surfaces}

Our algorithms heavily rely on a couple of geometric observations, which follow from standard texts on the topic, i.e.~\cite{doCarmo2016, ONeill2006}.  We briefly note two of the most essential here:
\begin{itemize}
    \item For a (generic) curve the height function restricted to a curve is degenerate at a point $p$ on the curve if the direction of the first and second order derivatives of the curve at $p$ are orthogonal to the direction of the height function. The direction orthogonal to the first and second derivatives is called (plus or minus) the binormal. 
    \item For a surface the height function is degenerate at a point $p$ if the direction of the height function is (plus or minus) the normal and the Gauss curvature of the surface is zero. 
\end{itemize}
To fully explain this we need to develop some (well known) differential geometric machinery, which due to space constraints is deferred to Appendix~\ref{sec:geometryBackground}. 


\section{Equivalence of radial transform and PHT}
\label{sec:pl-lifting}

We begin by noting 
that up to a translations the following functions are the same: First, the squared radial distance function to a point $p$ restricted to a manifold $\M\subset\mathbb{R}^d$. Secondly, the height function $h_u(y)=\langle y,u\rangle$ in the direction $u_p =\frac{(-2p,1)}{\sqrt{1+4\|p\|^2}}$, restricted to the lifting of $\M$ to the paraboloid, see~\cite{Boissonnat_Yvinec_1998, deBerg2008, Gallier2001} and Figure~\ref{fig:paraboloid} for an illustration. We stress that in both cases we regard the function as a function on $\M$. 
It follows immediately that the persistence diagrams are the same up to an affine transformation on the birth and death coordinates.

In other words, paraboloid lifting realizes radial persistence as the restriction of a directional persistent homology transform to an open hemisphere, after an explicit affine coordinate transition on the birth and death coordinates.
The same identity identifies the critical configurations of the two families and transports their vineyards via this affine coordinate transformation that acts on each time slice in the vineyard; this is in particular an ambient isotopy in $\mathbb{R}^3$.  See Appendix~\ref{sec:paraboliclift} for full discussion.

\begin{figure}[tb]
 \centering
 \includegraphics[width=0.47\linewidth]{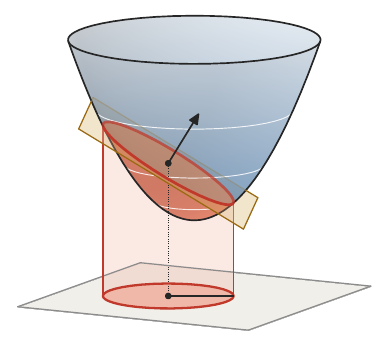}
 \caption{A hyperplane with upward-pointing normal cuts the paraboloid
 in a set whose projection is a sphere when $a>0$. Its sublevel
 halfspace projects to the corresponding closed ball. Parallel cuts
 keep the centre fixed and vary the squared radius affinely.}
 \label{fig:paraboloid}
\end{figure}

\section{Algorithms}

We next describe our main contribution, namely the various algorithms.  
Before outlining our new contributions, we briefly mention our 2D implementation of an algorithm for calculation of the symmetry set and focal set in 2D: \textsc{Bouquet2D}.  This algorithm is based on~\cite{Bruce1985symmetry}, although we are unaware of any available implementation; see Appendix~\ref{sec:symmAlg2d} for details and the full algorithm.
We also note that both 2D and 3D algorithms include functionality to visualise the vineyards, utilizing the  GUDHI library~\cite{gudhi:urm}. 
See Appendix~\ref{sec:vineyardComputation} for full details.


We next introduce our algorithm to compute the bifurcation set for the PHT in 3D: \textsc{BouquetPHT}. For $v\in S^2$, let $h_v(x)=\scalprod{x}{v}$ be the height function on $\M \subset \R^3$. We denote $\mathcal{D(M)}$ as the inflection set, meaning the set of directions in which $h_v|_\M$ has a degenerate critical point, and $\mathcal{C(M)}$ as the simultaneity set, which is the closure of the set of directions $v$ where $h_v|_\M$ has at least 2 distinct critical points with the same value. Both are symmetric under $v\mapsto-v$ since $h_{-v}=-h_v$. We start with curves $(\dim\M = 1)$, where $\mathcal{D(M)}$ and $\mathcal{C(M)}$ 
follow from a parametrization and can be computed, and then treat surfaces given as triangle meshes $(\dim\M=2)$. In the tool, the curve algorithms run in the browser and the surface algorithms on a C++ server built on CGAL \cite{cgal:eb-26b}. 

\subsection{Curves: The one-dimensional case}
\label{subsec:bpht-curves}

Let $\M$ be a closed {smooth generic} curve 
$\Gamma:S^1\to\R^3$, with $\Gamma'\neq 0$. For a fixed $v\in S^2\subset \mathbb{R}^3$, the height function on $\M$ is then $h_v(t)=\scalprod{\Gamma(t)}{v}$, with derivatives $h_v^{(k)}(t)=\scalprod{\Gamma^{(k)}(t)}{v}$.


\subparagraph{Inflection condition} 

{The function $h_v(t)=\scalprod{\Gamma(t)}{v}$ has a degenerate critical point if 
\begin{align} 
h_v'(t)& = \scalprod{\Gamma'(t)}{v} = 0 &  
h_v''(t)&=\scalprod{\Gamma''(t)}{v}=0,
\end{align}
that is, the tangent vector $\Gamma'(t)$, respectively $\Gamma''(t)$, is orthogonal to $v$. Note that $\Gamma'(t) \neq 0$ by assumption (any smooth curve can be reparametrized so that this holds). However, for a general smooth curve it can happen that $\Gamma''(t)= 0$, however this is not generic, in the sense that a small perturbation can remove this.\footnote{This is only true in three and more dimensions. In the plane the curvature is naturally signed, where the signs correspond to either turning left or right. If a curve changes from turning left to turning right, it must become straight in between, that is has to have zero curvature in between. In three or higher dimension points with zero curvature can be perturbed away. One way to see this is to note that a straight piece of curve can be replaced by a corkscrew around the piece of curve, which has non-zero curvature. 
}  

From this point on, we will concentrate on the generic case, that is, where $\Gamma'' \neq 0$. 
We recall that the affine plane spanned by $\Gamma'(t)$ and $\Gamma'' (t)$ through the point $\Gamma(t)$ is called the osculating plane of $\M$ and at $\Gamma(t)$. So $t$ is a degenerate critical point of $h_v$ when $v$ is normal to the osculating plane.  
Hence, the inflection set consists of all normals of osculating planes to $\M$. As we have recalled in Section \ref{sec:Frenet}, the direction orthogonal to $\Gamma'(t)$ and $\Gamma'' (t)$ is plus or minus the binormal $B$.   

This means that the inflection set $\mathcal{D}(\M)$ is given by
\begin{equation*}
    \mathcal{D}(\M) = \left\{ \pm B(t):t\in S^1 \right\},
\end{equation*}  or in other words it is 
the curve traced on the sphere by the binormal, and its antipode.
Thanks to the Frenet formula for $B'$, see \eqref{eq:FrenetSeretFormulae}, 
the binormal curve $B(t)$ has speed $\norm{B'}=|\tau|\norm{\Gamma'}$. 
This means that $B(t)$ is regular when $\tau\neq0$. 

We now make the following claim:
\begin{lemma} The binormal curve $B(t)$ of a generic curve $\M$ has cusp singularity $t=t_0$ if at $t_0$ we have that $\tau=0$.
\label{lem:binormal_cusp}
\end{lemma}

}


\begin{figure}[htbp]
  \centering
  \includegraphics{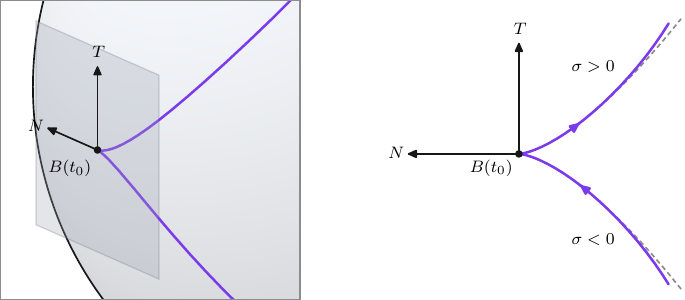}
  \caption{The cusp of the binormal at $t_0=0$, a zero of the torsion of the curve of Figure~\ref{fig:frenet}, seen from outside the sphere. Left: the unit sphere $\Sphere^2$, the binormal curve on it, and the tangent plane of $\Sphere^2$ at $B(t_0)$, spanned by $N(t_0)$ and $T(t_0)$. Right: the same plane face on, with the binormal in the coordinates $x$ along $N$ and $y$ along $T$ (solid), and its leading terms $(a\sigma^2,b\sigma^3)$ (dashed). The arrows point towards increasing $t$: the binormal comes in along the branch $\sigma<0$, stops at $B(t_0)$, and leaves along the branch $\sigma>0$, both in the direction of $aN$, here $-N$.}
  \label{fig:cusp}
\end{figure}


\begin{figure}[htbp]
  \centering
  \includegraphics{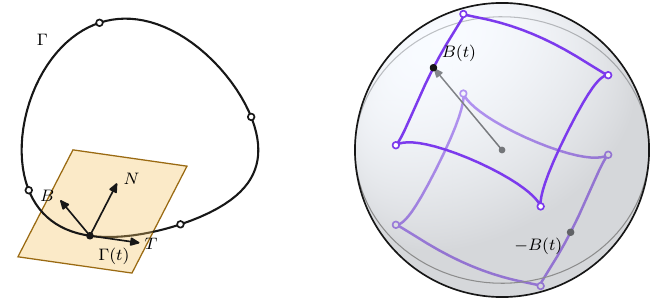}
  \caption{Left: the curve $\Gamma(t)=(\cos t,\sin t,0.3\cos 2t)$, its Frenet frame at one point $\Gamma(t)$,
    and the osculating plane there, spanned by $T$ and $N$. Since $\tau\neq0$ at $t$, $\Gamma$ crosses this plane (the part behind it is drawn faded), and $h_B$ has a degenerate critical point at $t$. Right: the inflection set $\mathcal{D}(\Gamma)$, the binormal curve $B$ in the upper hemisphere and its antipode $-B$, seen from the same direction, so that $B(t)$ is parallel to the arrow $B$ on the left; the parts behind     the sphere are drawn faded. Here $\det(\Gamma',\Gamma'',\Gamma''')=1.8\sin 2t$, so $\tau$ vanishes at the highest and lowest points of $\Gamma$ (circles), and $\pm B$ have a cusp at each of them (circles).}
  \label{fig:frenet}
\end{figure}



{As a consequence of Lemma \ref{lem:binormal_cusp}, or rather its proof and in particular the Frenet formula for $B$ (see~\eqref{eq:FrenetSeretFormulae} in Appendix~\ref{sec:Frenet}), we see that the speed of the binormal depends on $\tau$, so}
it slows down when $\tau\to 0$, which means that equally spaced parameters give points that are crowded together exactly when $B$ turns back at the cusp. For the curve of Figure~\ref{fig:frenet} with 8192 samples, consecutive binormals are about 50-1600 times more dense near the cusps than on average, so indeed what you see in the figure is not an artifact, and it captures the geometry of the shape correctly.

In \textsc{BouquetPHT}, $\Gamma$ is given by an implicit curve, or is the closed cubic B-spline through the user's points, as in \textsc{Bouquet2D}; in both cases its derivatives are computed algebraically.
Algorithm~\ref{alg:curve_inflection} computes $B$ from $\Gamma'$ and $\Gamma''$ at $k$ equally spaced parameters, and joins consecutive binormals into a polyline, drawn with its antipode.

\subparagraph{Simultaneity condition} 
Two distinct points of $\Gamma$ are critical points of one height $h_v$ with the same value when they lie on one plane normal to $v$, and tangent to $\Gamma$ at both of those points, which we refer to as a \emph{bitangent plane}. As such a plane rolls along $\Gamma$, its two points of contact move along the curve, so the bitangent planes form one-parameter families, and their normals form curves on the sphere. In other words, two parameters $t\neq s$ give such a pair when a unit vector $v$ is orthogonal to $\Gamma'(t),\Gamma'(s)$ and the chord $\Gamma(t)-\Gamma(s)$, so
\begin{equation*}
  \mathcal{C}(\Gamma)=
  {\bigl\{v\in\Sphere^2  \big | v\perp\Gamma'(t),\ v\perp\Gamma'(s),\
    v\perp\Gamma(t)-\Gamma(s)\ \text{for some } t\neq s\bigr\}}.
\end{equation*}

Such a $v$ exists exactly when the three vectors are linearly dependent, which {can be expressed as a} 
single equation
$
\mathfrak{C}(t,s)=\det\left(\Gamma'(t),\Gamma'(s),\Gamma(t)-\Gamma(s)\right)=0
$ in two unknowns.
Its solutions are one dimensional structures on the torus $S^1\times S^1$ of pairs of parameters.

At a solution, the three vectors lie in one plane parallel to the bitangent plane, so its unit normal $v$ is the normalized cross product of any 2 of them that are linearly independent. We take the tangent at $s$ and the chord:
\begin{equation*}v=\pm\frac{\Gamma'(s)\times(\Gamma(t)-\Gamma(s))}{\|\Gamma'(s)\times(\Gamma(t)-\Gamma(s))\|}.
\end{equation*}

This also shows what happens {in the limit where $s$ tends to $t$.} 
Let $h=s-t$, and by Taylor's approximation, $\Gamma(t)-\Gamma(s)=-h\Gamma'(t)-\frac{h^2}2\Gamma''(t)+O(h^3)$ and $\Gamma'(s)=\Gamma'(t)+h\Gamma''(t)+O(h^2)$. Hence, $\Gamma'(s)\times(\Gamma(t)-\Gamma(s))=\tfrac{h^2}2\,\Gamma'(t)\times\Gamma''(t)+O(h^3)$.
So, where $\kappa(t)>0$, {we have that
\begin{align}
\lim_{s\to t} v =\pm\Gamma'\times\Gamma''/\norm{\Gamma'\times\Gamma''}=\pm B(t),
\label{eq:LimitIsB}
\end{align}
}
a point of the inflection set $\mathcal{D}(\Gamma)$.


The function $\mathfrak{C}$ is symmetric, $\mathfrak{C}(s,t)=\mathfrak{C}(t,s)$, and it vanishes on the whole diagonal $\Delta=\{(t,t):t\in S^1\}$ of the torus, since $\Gamma(t)-\Gamma(s)=0$. 
The simultaneity curves end on $\Delta$ {(which is not formally part of the simultaneity set)}, where their two contact points merge, so the zero set of $\mathfrak{C}$ is singular there, and near $\Delta$ the values of $\mathfrak{C}$ are tiny and their sign is unreliable. We therefore divide out the vanishing of $\mathfrak{C}$ along $\Delta$. 
\begin{lemma}\label{lem:behaviorF} {Assume that $\Gamma$ is generic curve of class {$C^5$}.}
The function 
\begin{equation*}
\mathfrak{F}(t,s)=
\begin{cases}
\dfrac{\mathfrak{C}(t,s)}{w(s-t)} & \text{if } s\neq t,\\[2ex]
\tfrac1{12}\det\bigl(\Gamma'(t),\Gamma''(t),\Gamma'''(t)\bigr)=\tfrac1{12}\,\tau(t)\,\|\Gamma'(t)\times\Gamma''(t)\|^2 & \text{if } s=t,
\end{cases}
\end{equation*}
with $w(\theta)=(2\sin(\theta/2))^4$, is $C^1$ has the same zeros a $\mathfrak{C}(t,s)$ off the diagonal $s=t$ and vanishes on the diagonal only at zeros of the torsion. In particular the simultaneity set ends on zeros of the torsion, which are singularities of the inflection set. 
\end{lemma}

The same assumptions make these ends easy to find on a  grid of the pairs $(t_i,t_j)$ with $t_i=2\pi i/m$ with $m\times m$ being the grid size,
where the zero set of $\mathfrak{F}$ is found if a cell is crossed when its four corners do not all have the same sign (a zero counting as positive). Away from the torsion zeros, $\mathfrak{F}(t,t)\neq0$, so on a fine enough grid all four corners of a cell on $\Delta$ have the sign of $\tau$, and the cell is not crossed. The cell on $\Delta$ that contains $t^*$ is crossed, since $\mathfrak{F}(t,t)$ changes sign at $t^*$, and $t^*$ is found by bisecting $\mathfrak{F}(t,t)$, a function of one variable, in that cell. Whereas, $\mathfrak{C}$ is $0$ at the two corners of a cell on $\Delta$ and has the sign of $\tau$ at the other two, so a sign test on $\mathfrak{C}$ finds a crossing in every cell along the stretches of $\Delta$ where $\tau<0$, whatever the resolution.

Algorithm~\ref{alg:curve_simultaneity} finds the zero set of $\mathfrak{F}$ on a grid over one half of the torus, refines it by Newton's method~\cite{AllgowerGeorg2003}, closes the ends on the diagonal, and maps each pair to its direction, drawn with its antipode.  See Figure~\ref{fig:simultaneity}.

\begin{figure}[htbp]
  \centering
  \includegraphics{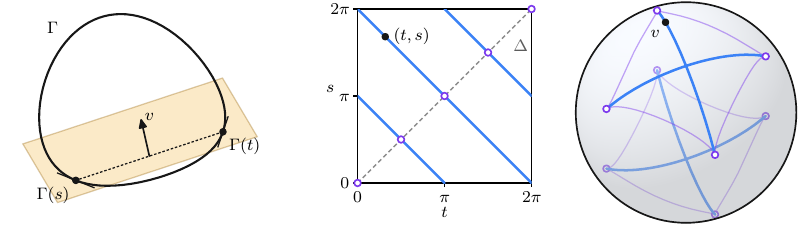}
  \caption{The simultaneity set of the curve $\Gamma$ of Figure~\ref{fig:frenet}. Left: a bitangent plane, tangent to $\Gamma$ at $\Gamma(t)$ and $\Gamma(s)$, and its unit normal $v$; the height $h_v$ has its minimum at both points. Middle: the zero set of $\mathfrak{F}$ on the torus of pairs $(t,s)$, whose opposite sides are identified. It is symmetric about the diagonal $\Delta$, which it crosses at the zeros of the torsion (circles); for this symmetric curve, it consists of the lines $t+s\equiv0$ and $t+s\equiv\pi$. Right: the simultaneity set $\mathcal{C}(\Gamma)$, the directions $\pm v$ of these pairs, seen as in Figure~\ref{fig:frenet}. It ends at the cusps of the inflection set (faded, circles), where the two contact points merge.}
  \label{fig:simultaneity}
\end{figure}


\subparagraph{Lifting plane curves to the paraboloid}
 We stress that although plane curves are non-generic and in particular can have zero curvature in specific points, however, a curve on the paraboloid necessarily has non-zero curvature, which suffices for our computational framework. This is important for the lifting of plane curves to the paraboloid as discussed in  Section~\ref{sec:pl-lifting}.


\subsection{Surface Meshes: The 2D case}


Let now $\M$ be a closed surface, with unit normal $N$ and Gauss curvature $K$. A point $p$ is a critical point of $h_v|_\M$ exactly when $v$ is normal to $\M$ at $p$, that is, when $v=\pm N(p)$. Considering the Monge form $z$ at $p$ of $\M$, 
{we have $h_{\pm N(p)}=\pm\bigl(h_{N(p)}(p)+z\bigr)$ near $p$, so the Hessian of $h_{\pm N(p)}$ at $p$ is $\pm\operatorname{diag}(k_1,k_2)$,}
with $k_1,k_2$ the principal curvatures, see Section \ref{sec:surfaceGeometry}.} It is  degenerate exactly when a principal curvature vanishes, which means that the Gaussian curvature $K(p)=0$. Hence
\begin{equation*}
    \mathcal{D(M)} = \left\{\pm N(p):p\in \M, K(p)=0\right\},
\end{equation*}
the image of the { zero Gauss curvature} 
under the Gauss map. Two points $p\neq q$ are critical points of {the same} height 
when $\M$ has the same tangent plane at both: $N(p)=\pm N(q)$ and $\scalprod{p-q}{N(p)}=0$.

In \textsc{BouquetPHT}, $\M$ is given by a triangle mesh with vertices $p_1,\dots,p_n$ and mean edge length $\ell$, and the sets are computed in one of two ways. The first estimates $N$ and $K$ by jet fitting, and computes the sets of the piecewise-linear interpolation, as in Algorithms~\ref{alg:mesh_inflection} and~\ref{alg:mesh_simultaneity}. 
{The second computes the sets of a smooth surface $\{F=0\}$. If $\M$ is given by an equation $F=0$, \textsc{BouquetPHT} meshes it with CGAL~\cite{cgal:rty-m3-26b} and uses this $F$; otherwise $F$ is the \emph{jet blend}, fitted to the mesh by blending the jets of the first method with a partition of unity as in~\cite{Ohtake2003}. The first method, run with the normals and curvature computed from the derivatives of $F$ rather than estimated, then gives us the starting points, and after that, Newton's method moves them into parabolic curves of $\{F=0\}$, and onto its curves of pairs of points with a common tangent plane, these curves are traced by continuation, and their normals give the two sets (Algorithm~\ref{alg:jet_blend}). The sets are thus exact for $\{F=0\}$, upto tolerance of Newton's method; and when $F$ is the jet blend, $\{F=0\}$ only approximates the mesh.
}

\subparagraph{Inflection set of a mesh} {The curvature} $K$ is interpolated linearly over each triangle. On a triangle whose vertices do not all have the same sign of $K$, the zero set is a segment between the zeros on the two edges where $K$ changes sign; on the other triangles it is empty. The normals are interpolated at these zeros as well, and the segments of normals make up $\mathcal{D(M)}$. Algorithm~\ref{alg:mesh_inflection} computes them triangle by triangle.

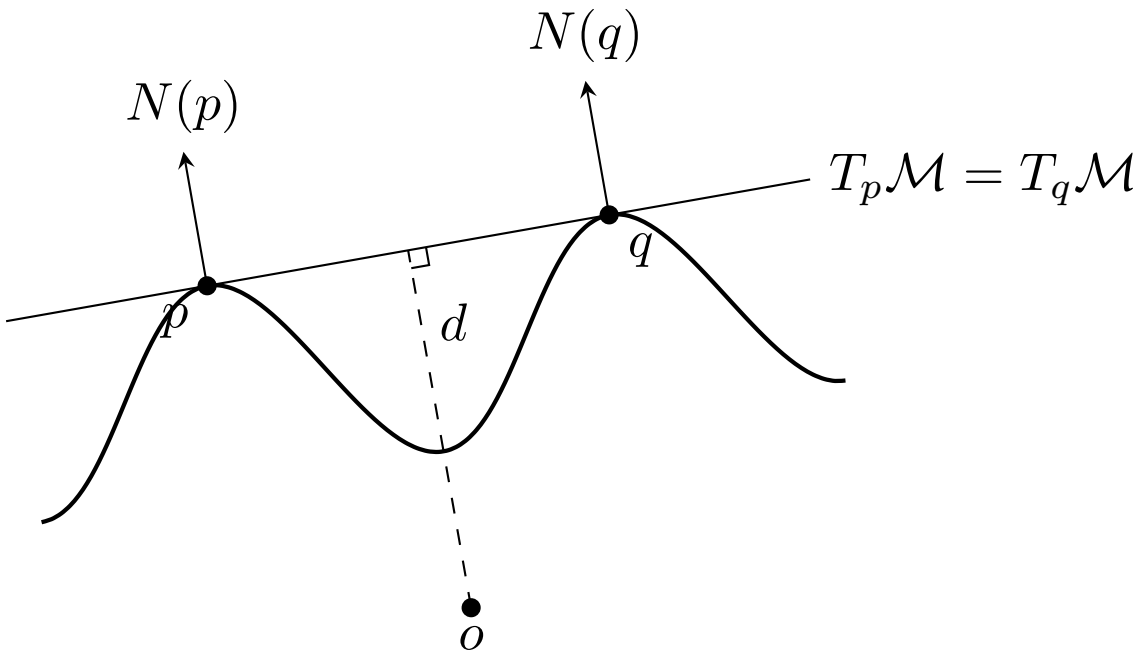
\begin{figure}[htbp]
  \centering
  \begin{tikzpicture}[scale=1.5,>=stealth,rotate=10]
    \draw[thick,domain=0.1:3.7,smooth,samples=80] plot (\x,{0.75+0.45*cos(deg(2*pi*(\x-1)/1.8))});
    \draw (0.1,1.2) -- (3.7,1.2) node[right] {$T_p\M=T_q\M$};
    \draw[->] (1,1.2) -- (1,1.8) node[above] {$N(p)$};
    \draw[->] (2.8,1.2) -- (2.8,1.8) node[above] {$N(q)$};
    \fill (1,1.2) circle (1.2pt) node[below left] {$p$};
    \fill (2.8,1.2) circle (1.2pt) node[below right] {$q$};
    \draw[dashed] (1.9,-0.4) -- node[pos=0.8,right] {$d$} (1.9,1.2);
    \draw (1.98,1.2) -- (1.98,1.12) -- (1.9,1.12);
    \fill (1.9,-0.4) circle (1.2pt) node[below] {$o$};
  \end{tikzpicture}
  \caption{A bitangent plane, in cross-section. The tangent planes at $p$ and $q$ coincide, so $\mathfrak{m}(p)=\mathfrak{m}(q)=(N,d)$: their common unit normal $N=N(p)=N(q)$, and the signed distance $d=\scalprod{p-o}{N}=\scalprod{q-o}{N}$ from $o$ to the plane. The direction $N$ lies in $\mathcal{C(M)}$.}
  \label{fig:tangent-plane-map}
\end{figure}

\subparagraph{Simultaneity set of a mesh}
We fix an origin $o$ and write every plane $P\subset \R^3$ in Hesse normal form, $P=\{x:\scalprod{x-o}{n}=d\}$, with $n\in S^2$ a unit normal of $P$ and $d\in \R$ the signed distance from $o$ to $P$. Note that the pairs $(n,d)$ and $(-n,-d)$ describe the same plane. Mapping every point of $\M$ to its tangent plane in this form gives the \emph{tangent-plane map}
    $\mathfrak{m}:\M\to S^2\times \R$, defined by 
    $\mathfrak{m}(p)=\left(N(p),\scalprod{p-o}{N(p)}\right)$;
see Figure~\ref{fig:tangent-plane-map}.
Two distinct points $p,q\in\M$ are critical points of one height $h_v$ with one value exactly when $\M$ has the same tangent plane at $p$ and at $q$, a bitangent plane, and $v$ is normal to it, see again Figure~\ref{fig:tangent-plane-map}. So $\mathcal{C(M)}$ is the set of the normals of the bitangent planes of $\M$.

In terms of $\mathfrak{m}$, the tangent planes at $p$ and $q$ coincide exactly when $\mathfrak{m}(q)=\mathfrak{m}(p)$, or $\mathfrak{m}(q)=-\mathfrak{m}(p)$, the same plane with opposite normals. So the bitangent planes are the points where the surface $\mathfrak{m}(\M)\cup-\mathfrak{m}(\M)$ in $S^2\times\R$ crosses itself, and $\mathcal{C(M)}$ is the projection of these self-intersections to $S^2$.

\begin{figure}[htbp]
  \centering
  \includegraphics{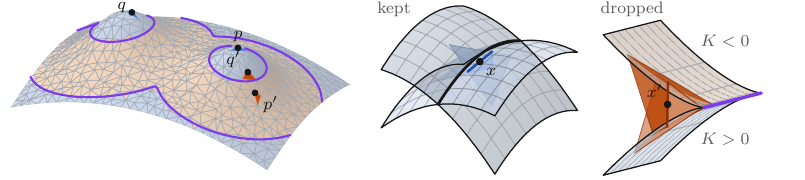}
  \caption{A kept and a dropped crossing. Left: a mesh of two bumps on a dome, shaded blue where $K>0$ and orange where $K<0$, with its parabolic curves (purple). Middle and right: sketches of the image of $E\circ\mathfrak{m}$ near the two crossings. Middle: near the images of $p$ and $q$, the image is two sheets that cross along a curve (black) of planes tangent at both bumps, and the images of the blue triangles cross at $x$, next to it, which are kept. Right: the image of the parabolic curve is a cuspidal edge (purple), along which the images of the sides $K>0$ and $K<0$ meet tangentially, without crossing. The images of the orange triangles, within $3\ell$ across the parabolic curve, still cross at $x'$, which are dropped. 
  }
  \label{fig:fold}
\end{figure}

On a mesh, $\mathfrak{m}$ is known at the vertices, and its image is approximated by triangles. Their self-intersections are found with CGAL, which intersects triangles in $\R^3$. To do this, we first take a radius $R$ larger than every $|\scalprod{p-0}{N(p)}|$, then we have our image space of $\mathfrak{m}$ to be $S^2\times (-R,R)$, which is then embedded into $\R^3$ by the map $E(v,\vartheta)=(R+\vartheta)\cdot v$. 
This map is injective onto a spherical shell, so two points of the image meet exactly when they are the same plane, and an intersection point $x$ gives the direction $v=x/\norm{x}$. Along the curve where the Gauss map is singular, the image turns back on itself (a cuspidal edge), so image triangles from nearby points of $\M$ on either side of that curve can cross (Figure~\ref{fig:fold}), c.f. \cite{BanchoffGaffneyMcCrory1982, porteous2001geometric}. 
Such crossings are not pairs of distinct points with one tangent plane, and are dropped. Algorithm~\ref{alg:mesh_simultaneity} evaluates $\mathfrak{m}$ at the vertices, joins the images $E(\pm\mathfrak{m})$ of the vertices into triangles, finds the self-intersections of these triangles, and maps each crossing back to the two contact points on $\M$ by barycentric coordinates.

\section{Examples and Demonstration}

{

We now give a glimpse of \textsc{Bouquet2D} and \textsc{BouquetPHT}, in pictures exported from them. In both, the focal set and inflection set are drawn in violet, the symmetry set and the simultaneity set drawn in blue, and the observation loop and the loop of directions in dark red with the current point of observation as yellow. An anonymized repository of both the apps along with directions to use them are here: \href{https://anonymous.4open.science/r/bouquet-submission-B3CA/}{https://anonymous.4open.science/r/bouquet-submission-B3CA/}. 

\subsection{Bouquet2D}

\textsc{Bouquet2D} computes the focal set, the symmetry set and the vineyard of the RPT of plane curves. The curve is the closed spline through points placed by the user, or comes from a preset or a file, and several curves can be drawn as well. The focal set follows the curve as it is edited, and the symmetry set is computed once the curve stabilizes after editing.

\subparagraph{Focal and symmetry sets}
Figure~\ref{fig:b2d-ellipses} follows the two sets as an ellipse is deformed into a bean, as in~\cite{WrongVersionGiblin}. Figure~\ref{fig:b2d-curves} shows them for a curve drawn by hand, and for two curves, whose symmetry set also contains the centres of the circles tangent to both.

\begin{figure}[htbp]
  \centering
    \fcolorbox{gray!60}{white}{%
    \includegraphics[width=0.47\linewidth]{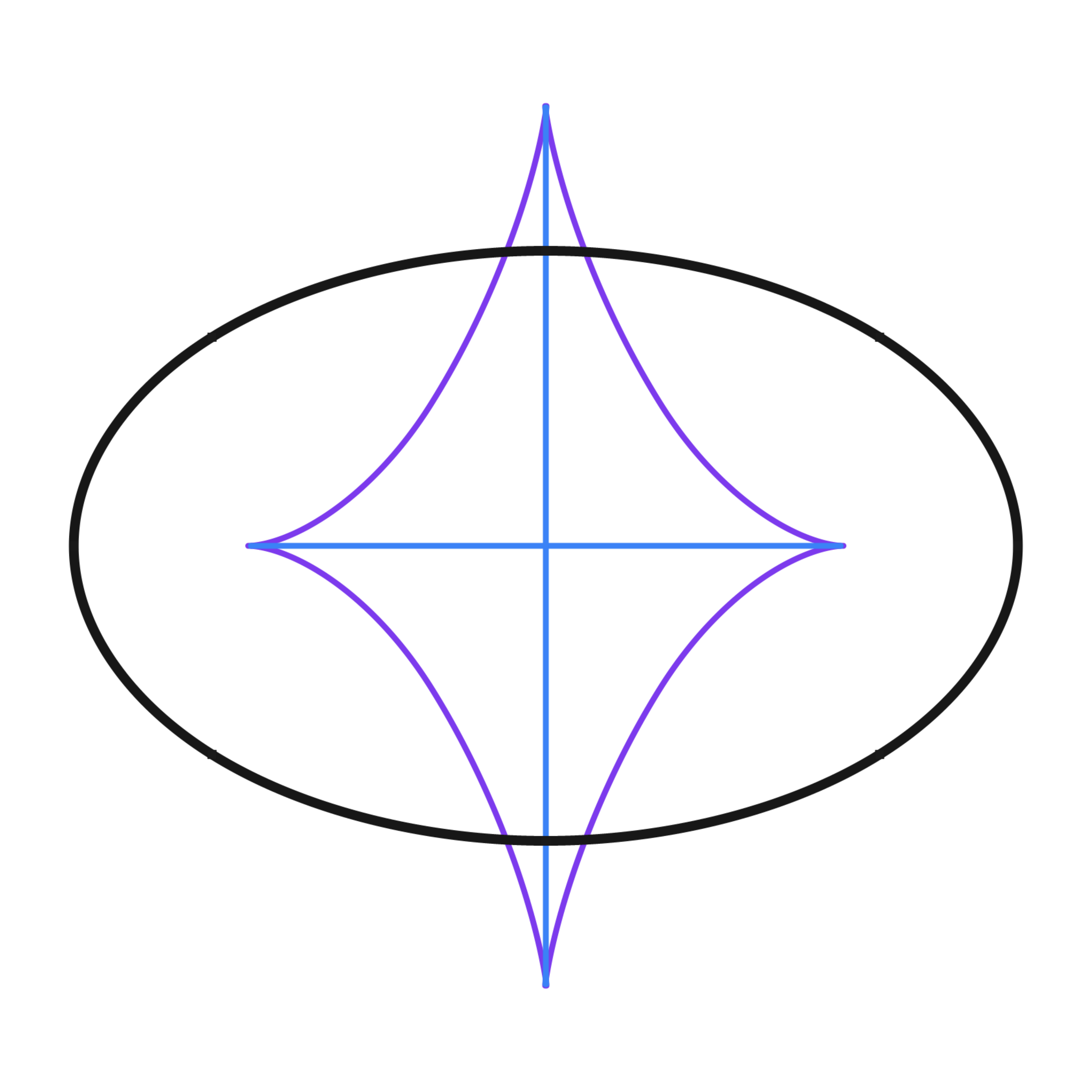}}
    \hfill
    \fcolorbox{gray!60}{white}{%
    \includegraphics[width=0.47\linewidth]{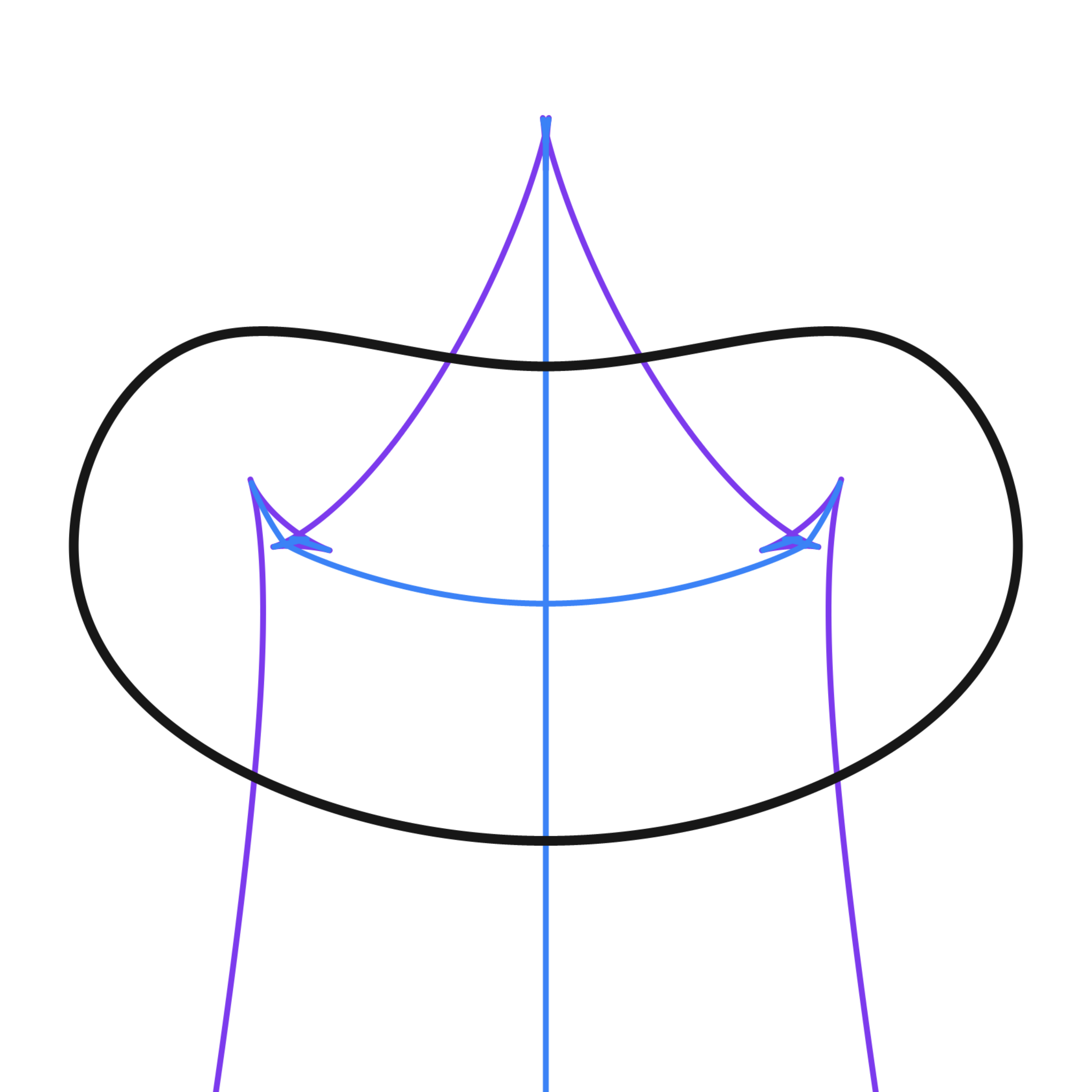}}

    \fcolorbox{gray!60}{white}{%
    \includegraphics[width=0.47\linewidth]{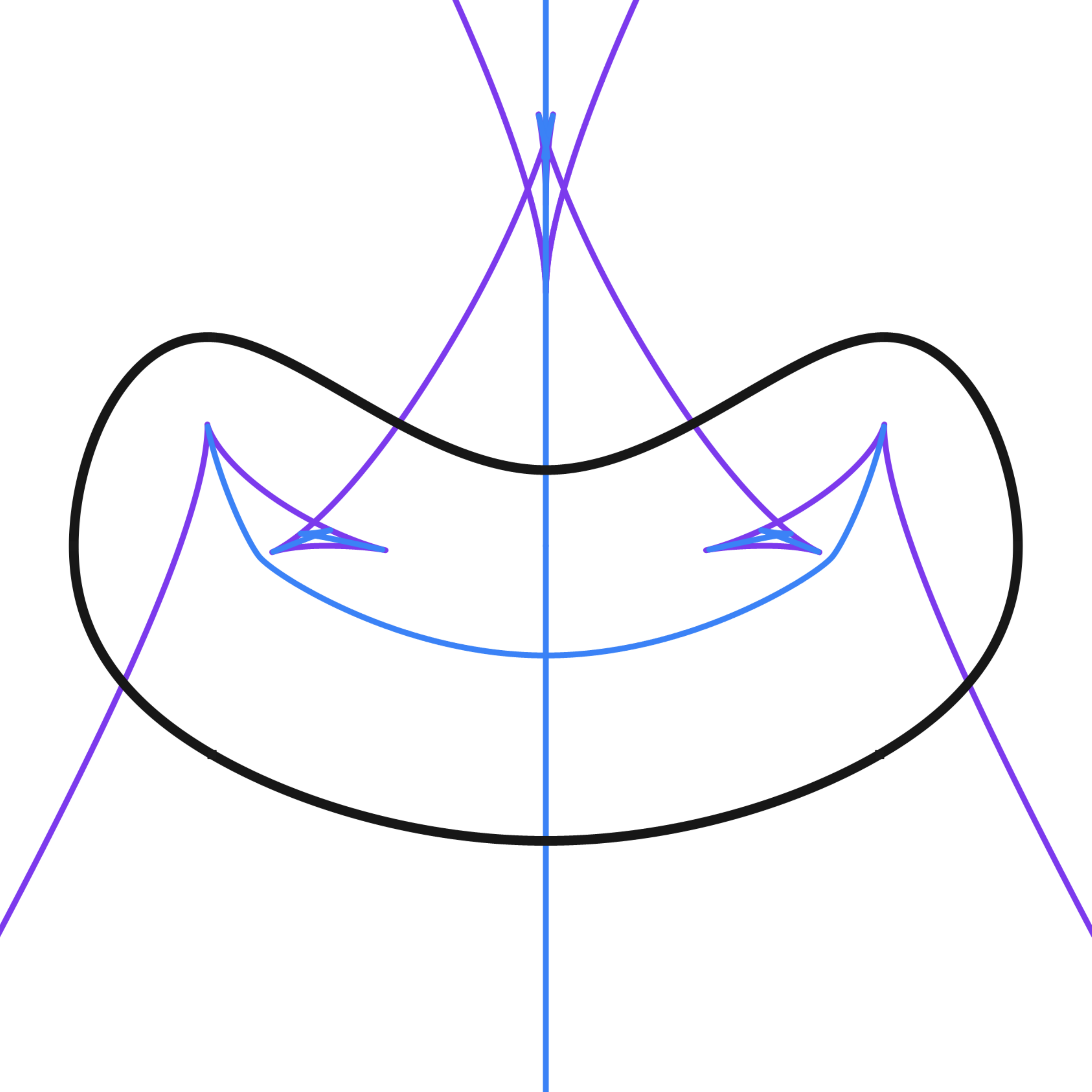}}
    \hfill
    \fcolorbox{gray!60}{white}{%
    \includegraphics[width=0.47\linewidth]{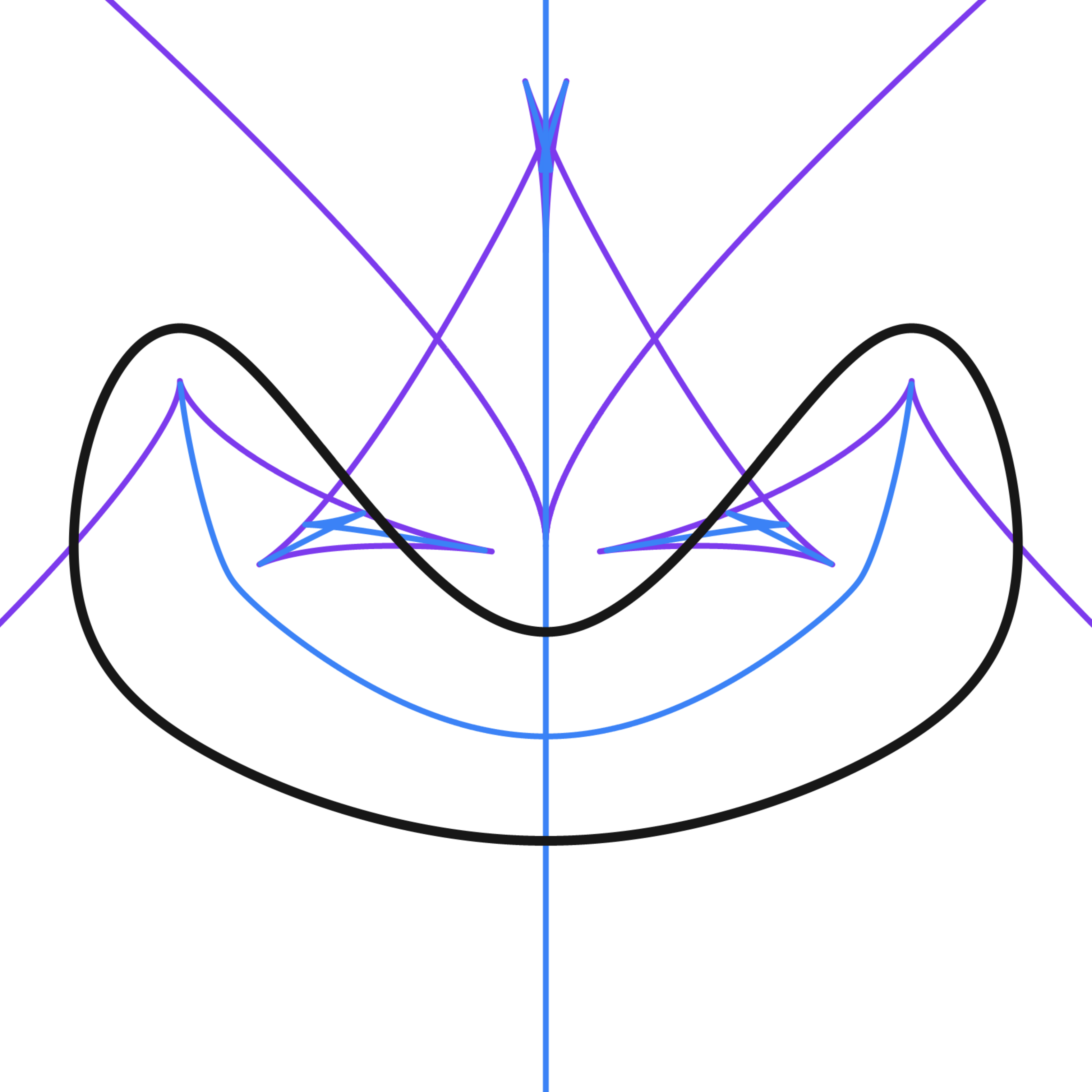}}
  \caption{The focal set and symmetry set of an ellipse deformed into a bean, in reading order. 
  {A similar example was studied in \cite{giblin2003symmetry}, which focuses on the change of the symmetry set under deformations. Our tool allows one to study this almost in real time and draws the focal set as well, which gives additional insight.  }
  }
  \label{fig:b2d-ellipses}
\end{figure}

\begin{figure}[htbp]
  \centering
    \fcolorbox{gray!60}{white}{%
    \includegraphics[width=0.47\linewidth]{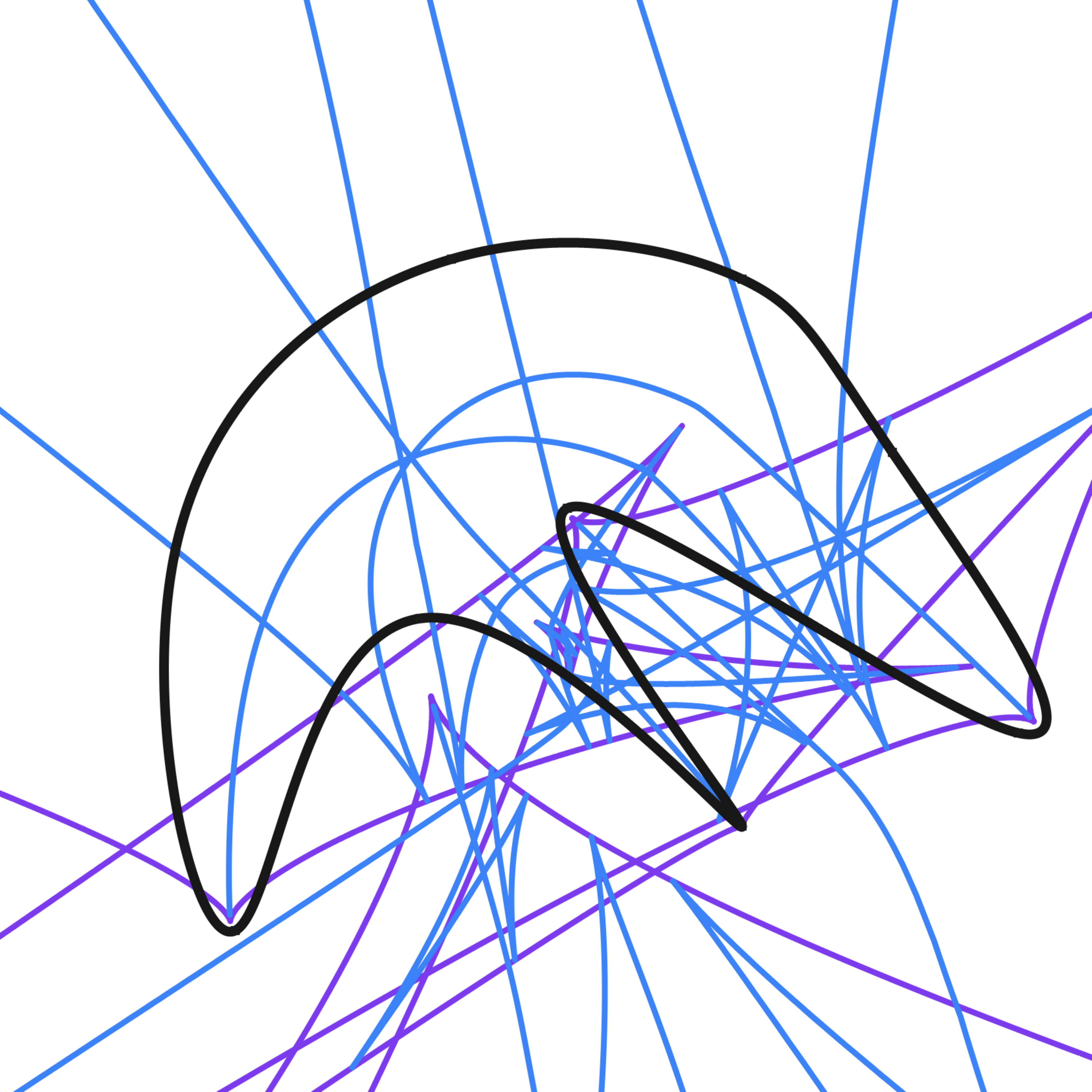}}
    \hfill
    \fcolorbox{gray!60}{white}{%
    \includegraphics[width=0.47\linewidth]{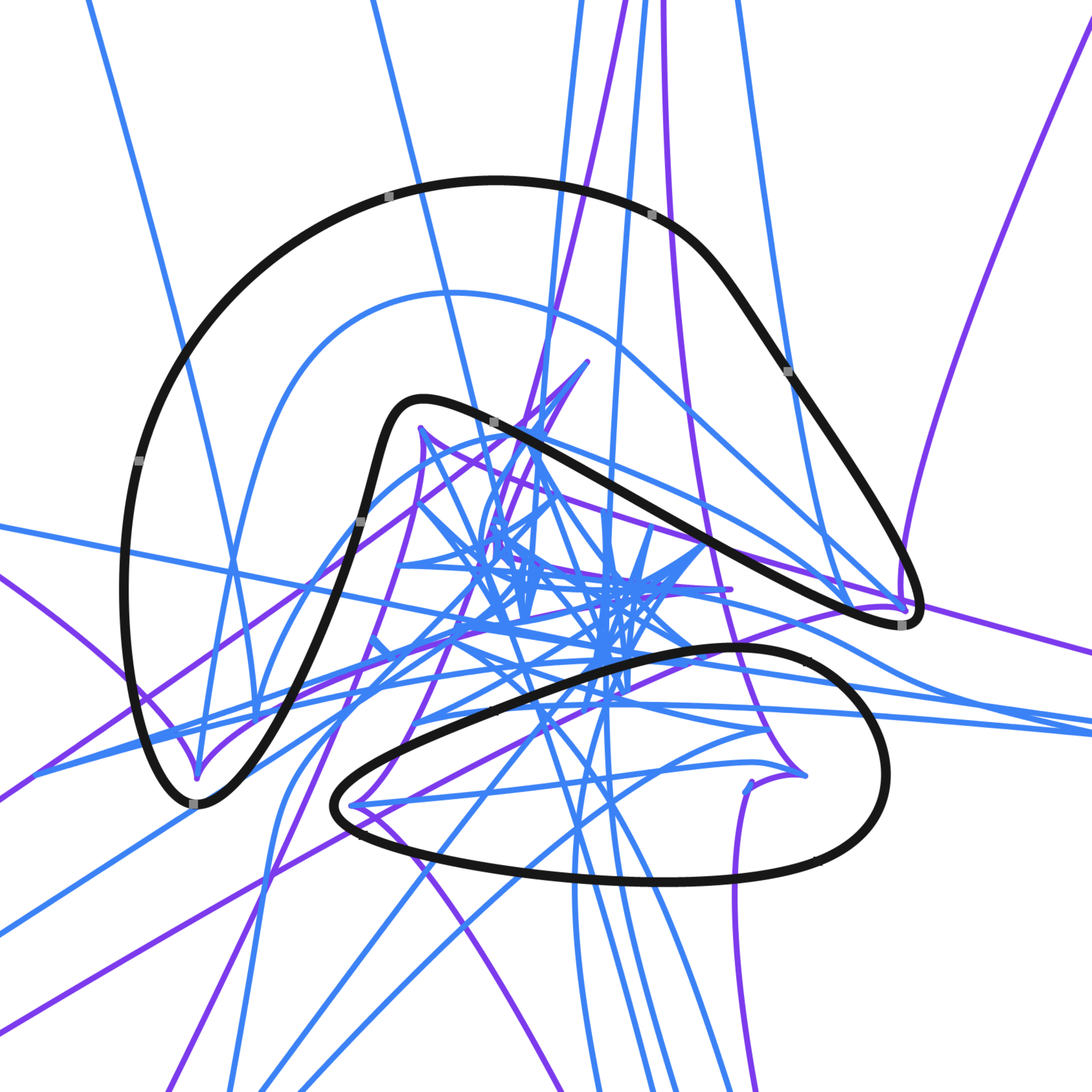}}
  \caption{The focal set and symmetry set of a curve drawn by hand (left), and of two curves (right).}
  \label{fig:b2d-curves}
\end{figure}

\subparagraph{Vineyards}
The vineyard along an observation loop stacks the extended persistence diagrams of the squared distance function from the centres along it. The observation loop is a circle about a point placed by the user, or a spline drawn by the user, as shown in Figure~\ref{fig:b2d-loops}. 

\begin{figure}[htbp]
  \centering
    \fcolorbox{gray!60}{white}{%
    \includegraphics[width=0.31\linewidth]{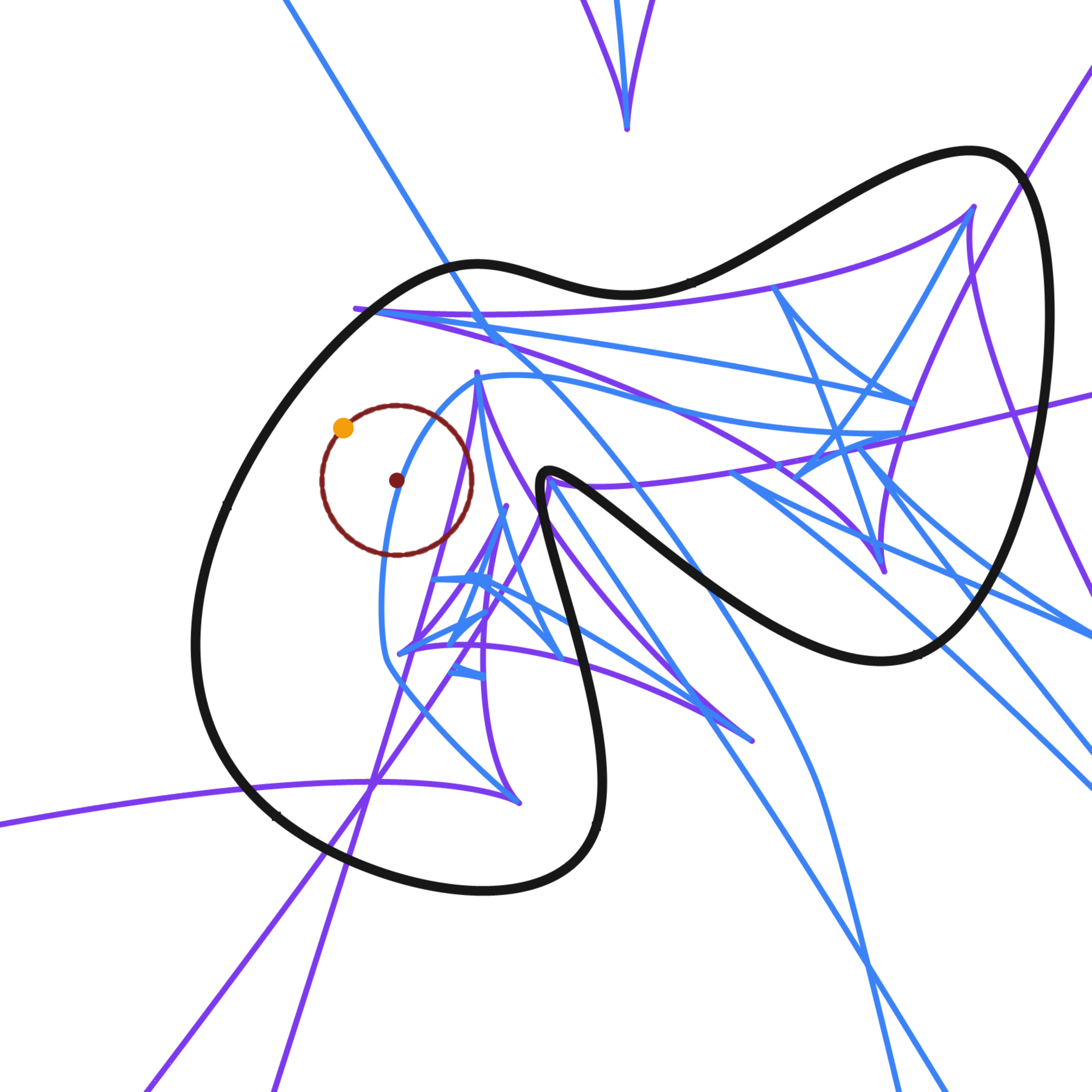}}
    \fcolorbox{gray!60}{white}{%
    \includegraphics[width=0.31\linewidth]{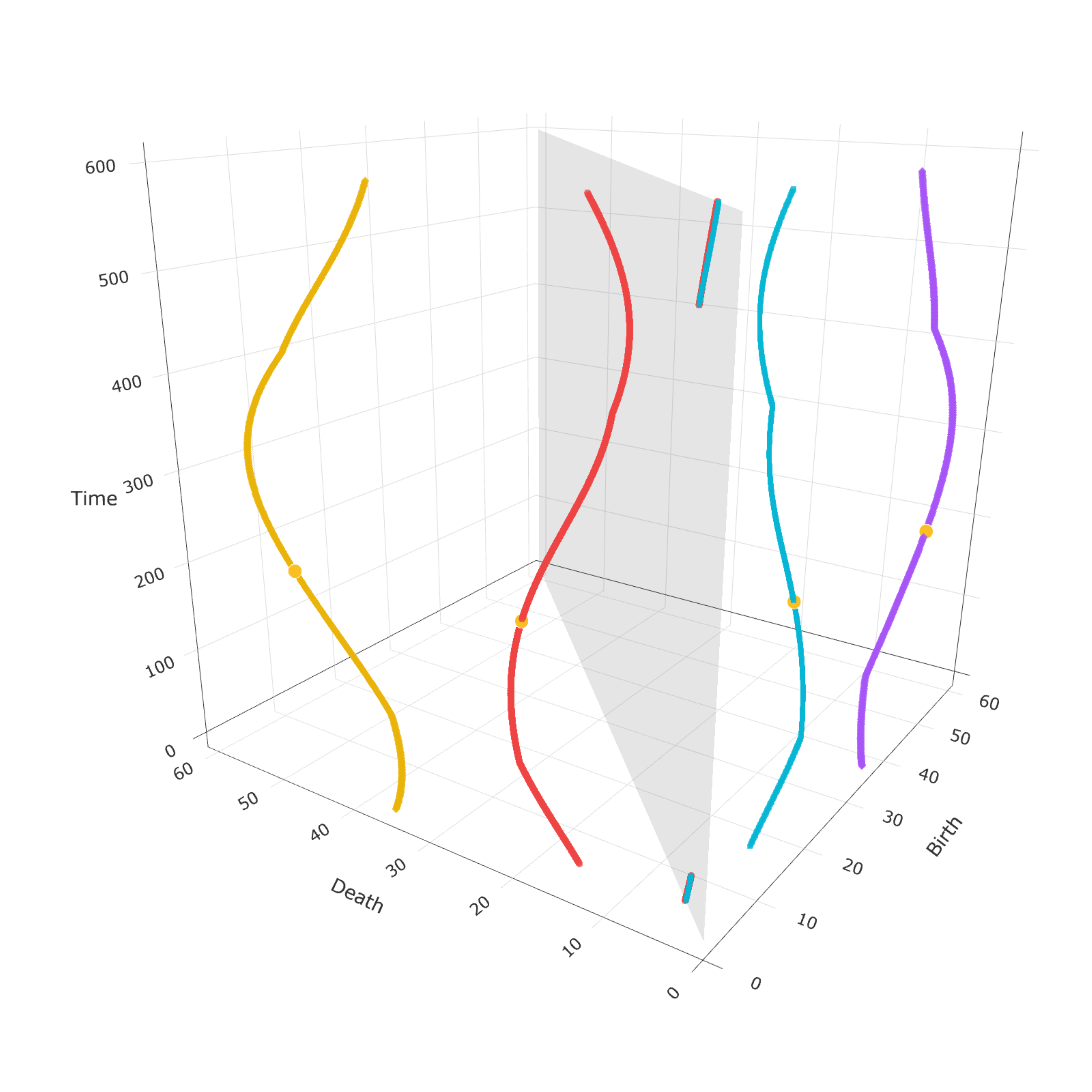}}
    \fcolorbox{gray!60}{white}{%
    \includegraphics[width=0.31\linewidth]{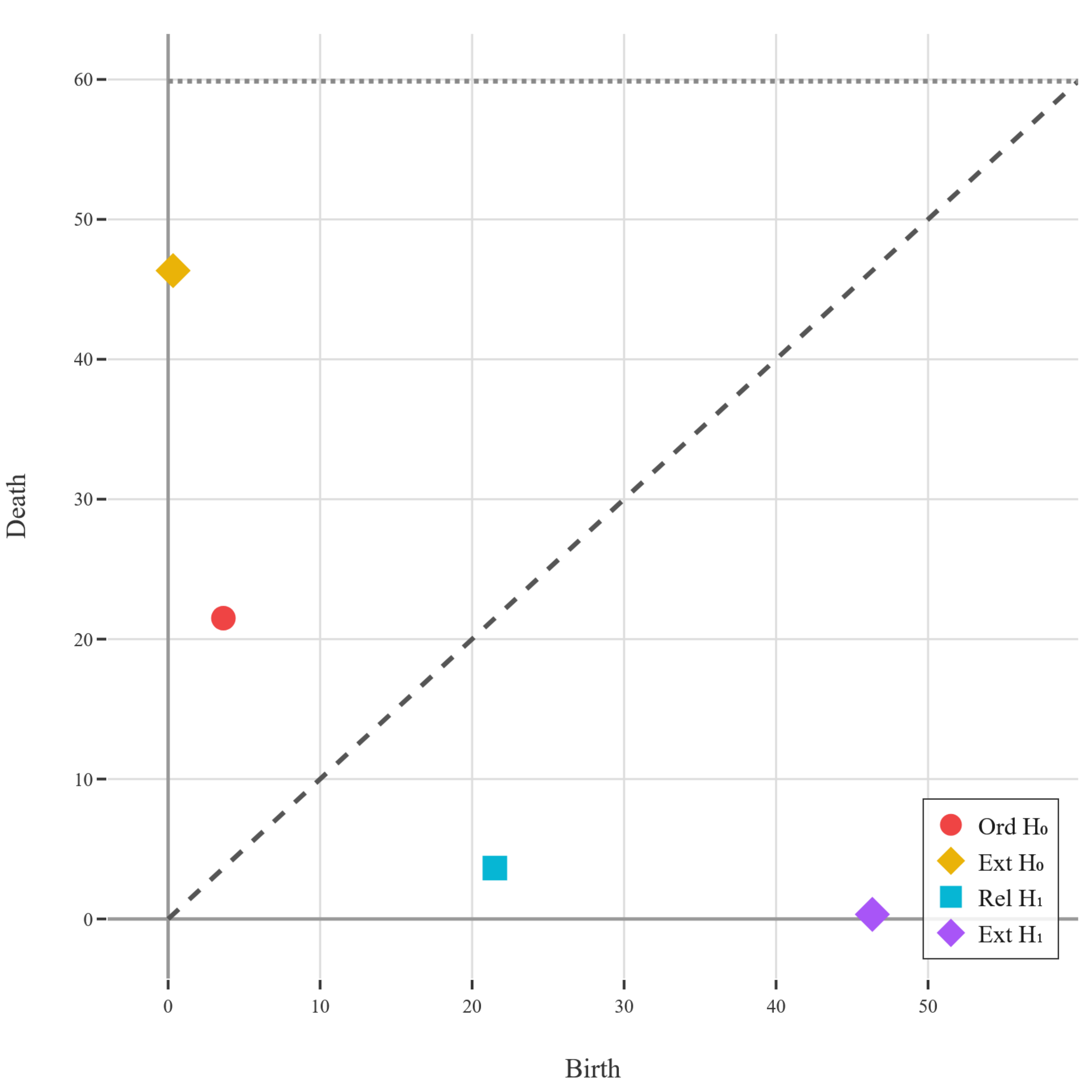}}

    \fcolorbox{gray!60}{white}{%
    \includegraphics[width=0.31\linewidth]{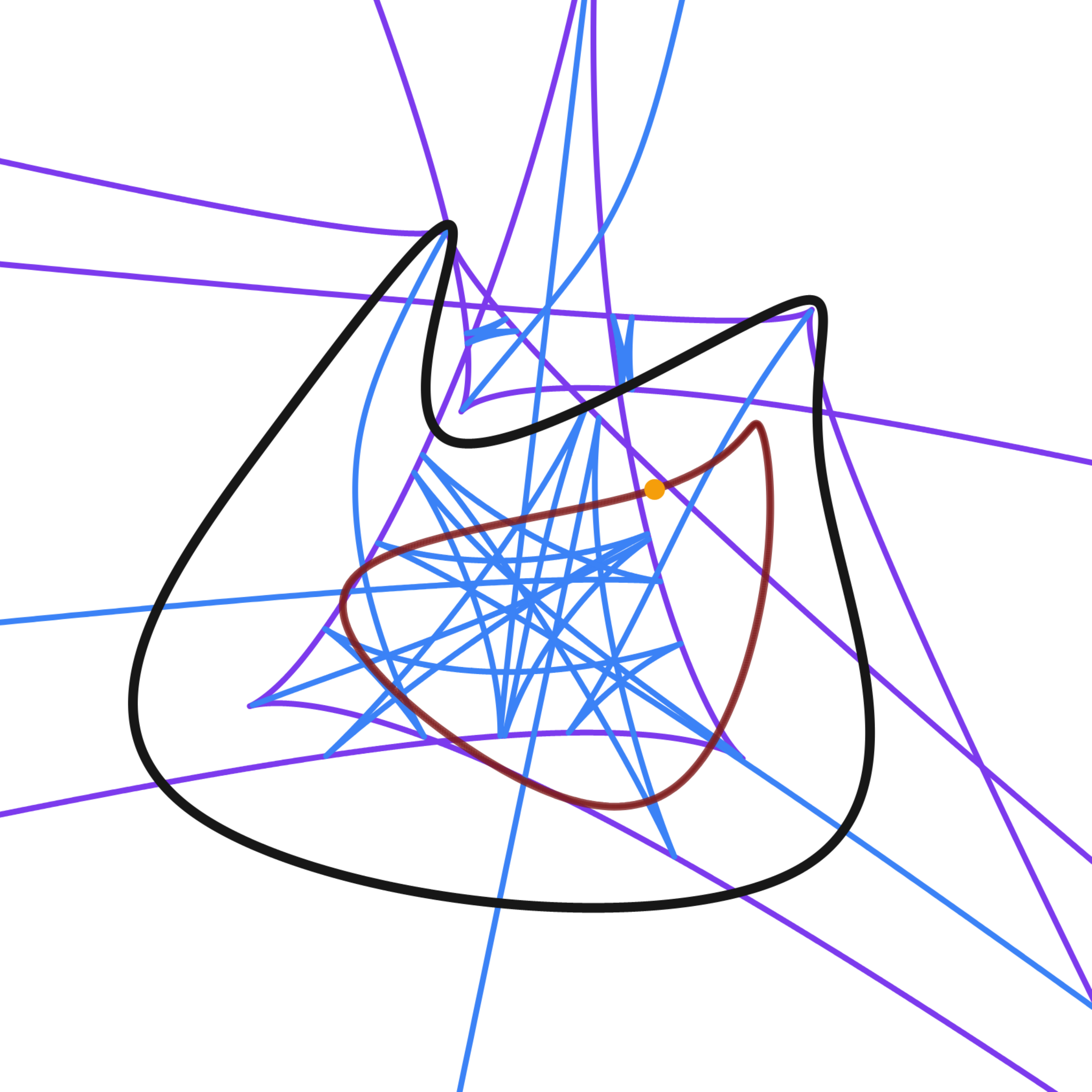}}
    \fcolorbox{gray!60}{white}{%
    \includegraphics[width=0.31\linewidth]{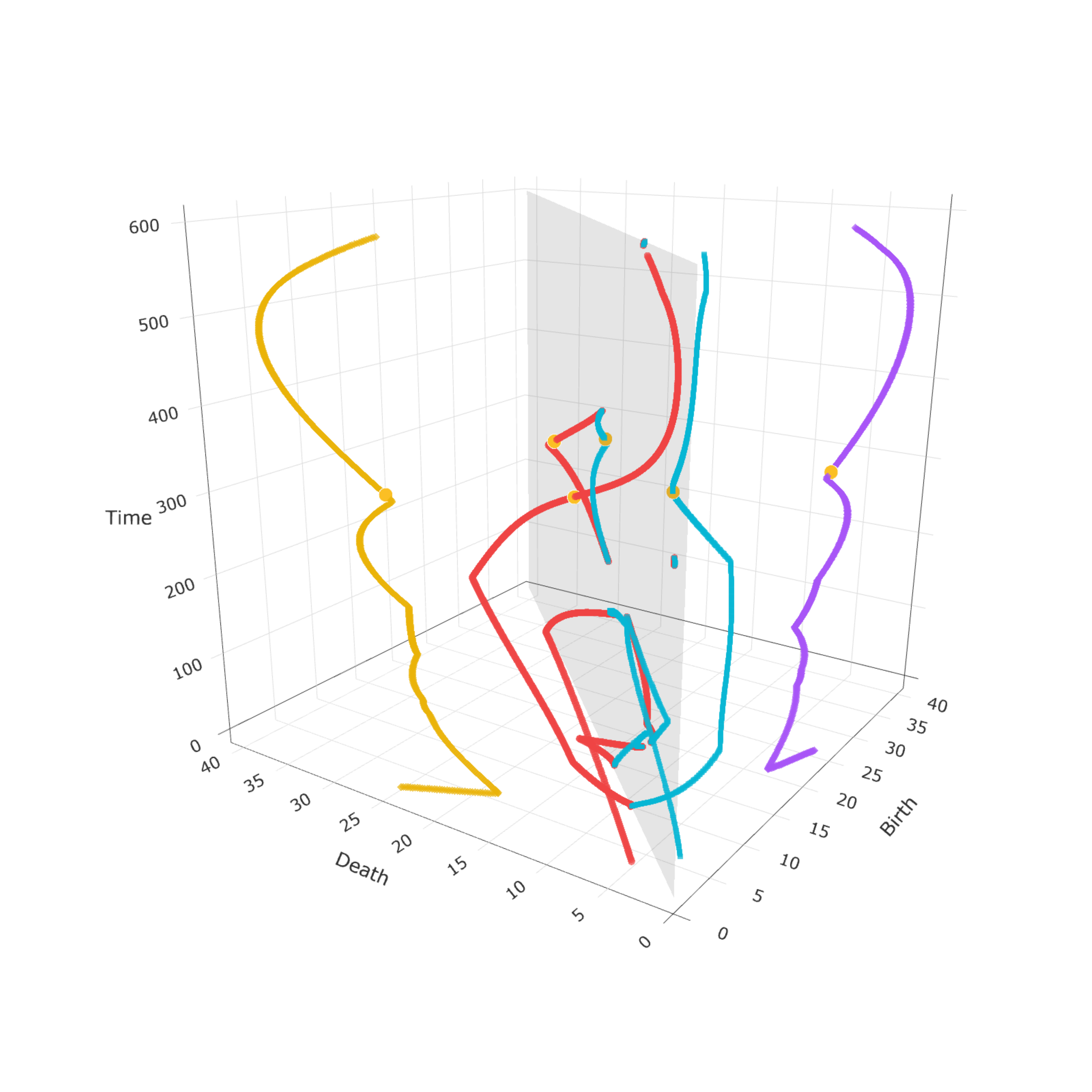}}
    \fcolorbox{gray!60}{white}{%
    \includegraphics[width=0.31\linewidth]{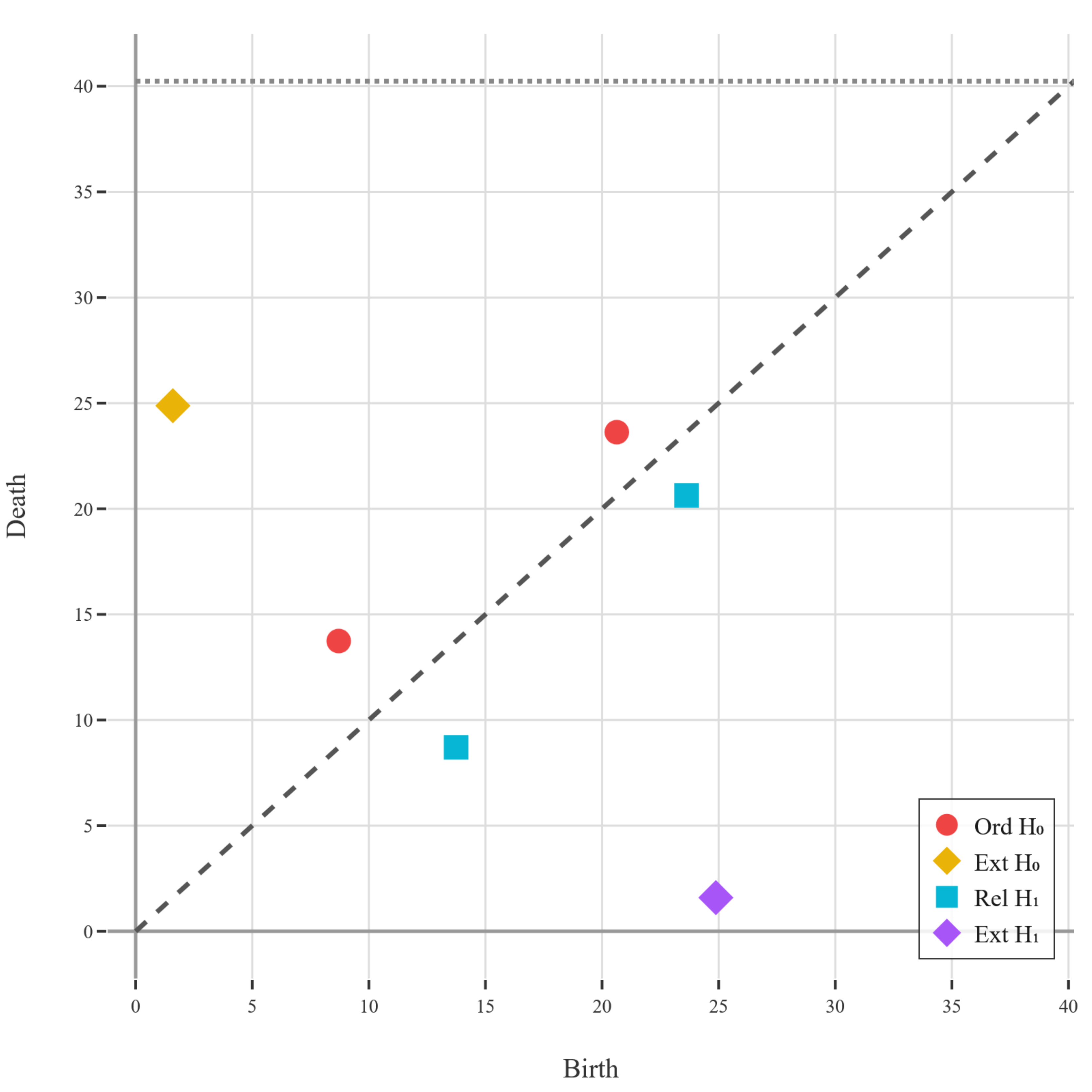}}
  \caption{Vineyards along a circular observation loop (top) and along a loop drawn as a spline (bottom): the curve and the loop (left), the vineyard (centre), and the extended persistence diagrams corresponding to the yellow point (right).}
  \label{fig:b2d-loops}
\end{figure}

\subsection{BouquetPHT}

\textsc{BouquetPHT} computes the vineyard of the PHT of surfaces, space curves and any simplicial complex in $\R^3$, which can be imported to the tool or from a preset, along a loop of directions edited on a sphere. For the PHT of a surface or a curve, it computes the inflection set and the simultaneity set and draws them on the sphere of directions.

\subparagraph{Inflection and simultaneity sets} For a surface, the two sets are computed for the implicit presets, and on a mesh they are estimated by jet fitting or computed on the jet blend (Algorithm~\ref{alg:jet_blend}). 
{The (pairs of) points $(p,q)$ in the product space $\M \times \M$ such that the (affine) tangent space are equal, i.e. $T_p\M=T_q\M$, form a one dimensional stratified space, whose projection to $\M$ is drawn in blue on the surface, see Figure~\ref{fig:pht-sets}. The image of this projection under the Gauss map is precisely the simultaneity set. }
The parabolic curves, which is the preimage of the inflection set under the Gauss map are depicted in purple in Figure~\ref{fig:pht-sets}. For a curve, they are computed through the splines (Figure~\ref{fig:pht-curves}). For a plane curve lifted to the paraboloid, their parts in the upper hemisphere correspond to the focal and symmetry set of the plane curve (Figure~\ref{fig:pht-lift}), as computed by \textsc{Bouquet2D}.

\begin{figure}[htbp]
  \centering
    \fcolorbox{gray!60}{white}{%
    \includegraphics[width=0.47\linewidth]{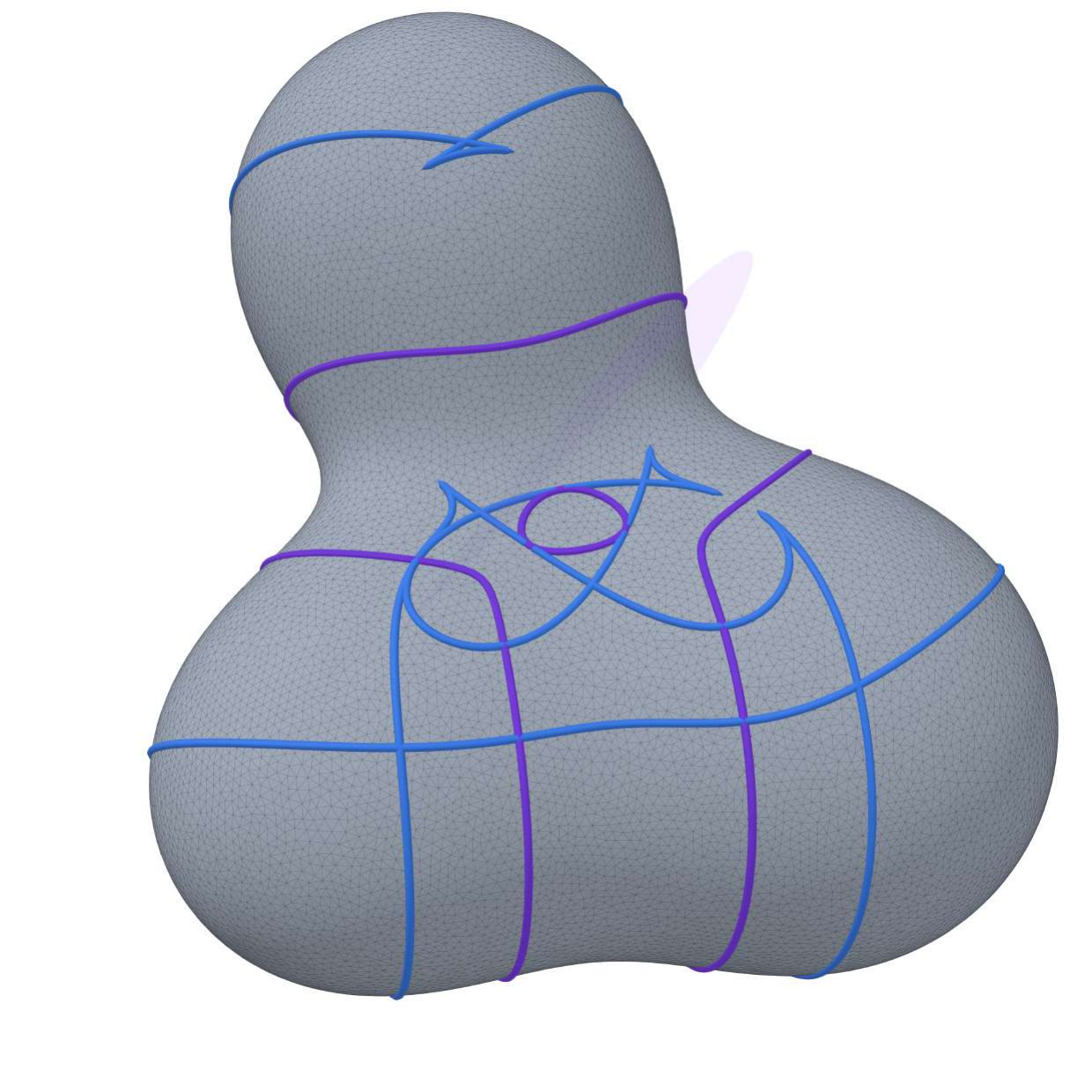}}
    \hfill
    \fcolorbox{gray!60}{white}{%
    \includegraphics[width=0.47\linewidth]{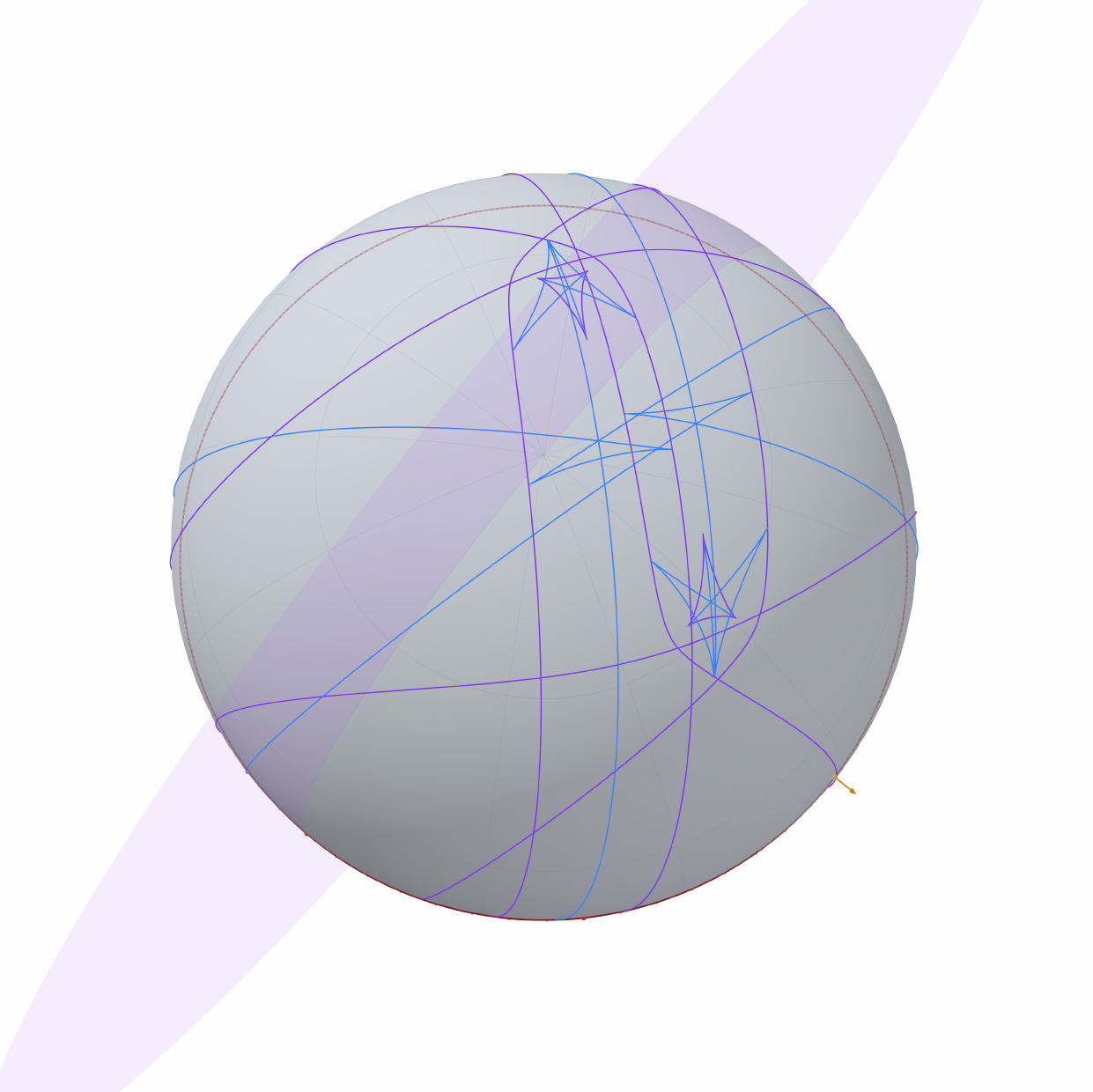}}
  \caption{The inflection set (in purple) and simultaneity set (in blue) on the surface (left) and on the sphere of directions (right).}
  \label{fig:pht-sets}
\end{figure}

\begin{figure}[htbp]
  \centering
    \fcolorbox{gray!60}{white}{%
    \includegraphics[width=0.47\linewidth]{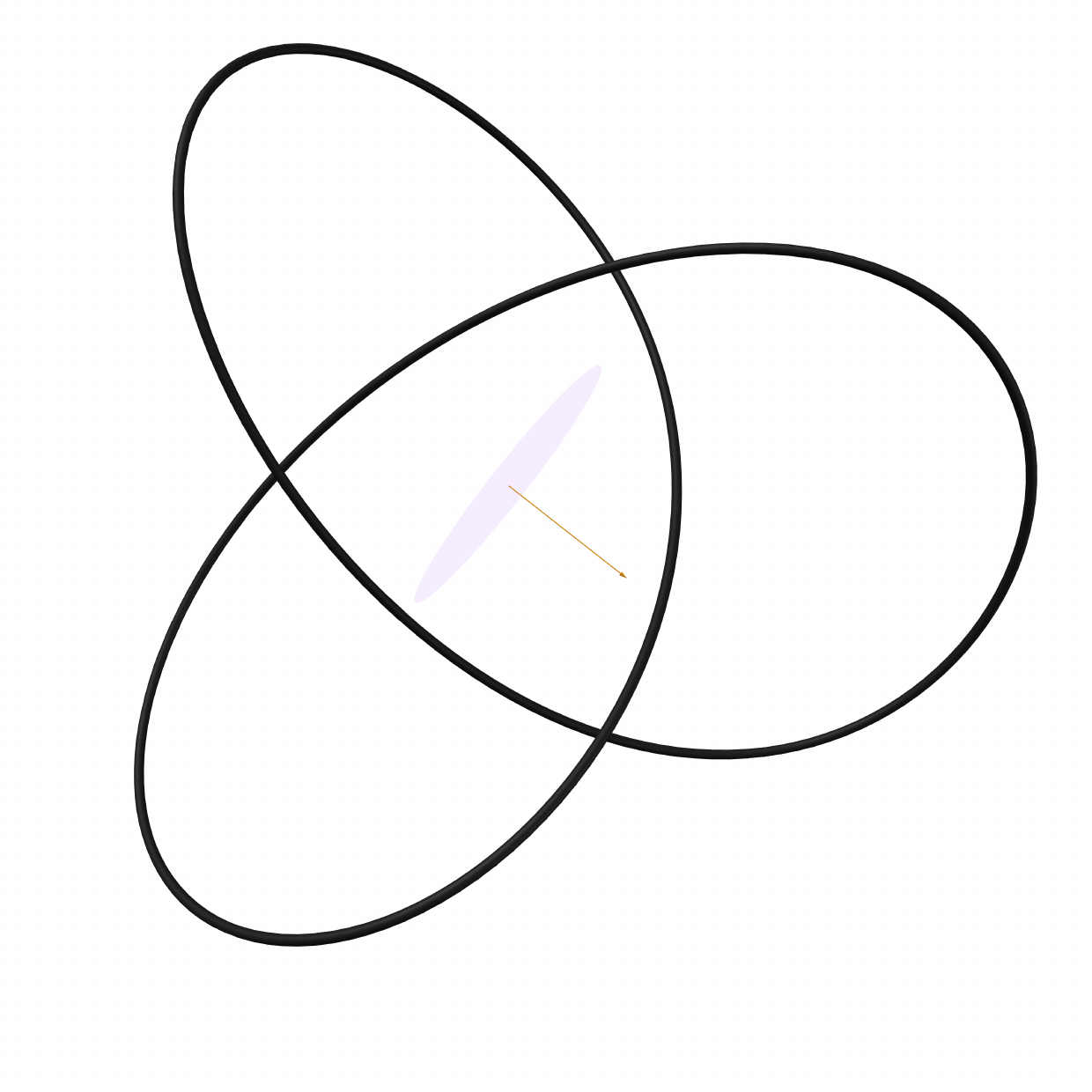}}
    \hfill
    \fcolorbox{gray!60}{white}{%
    \includegraphics[width=0.47\linewidth]{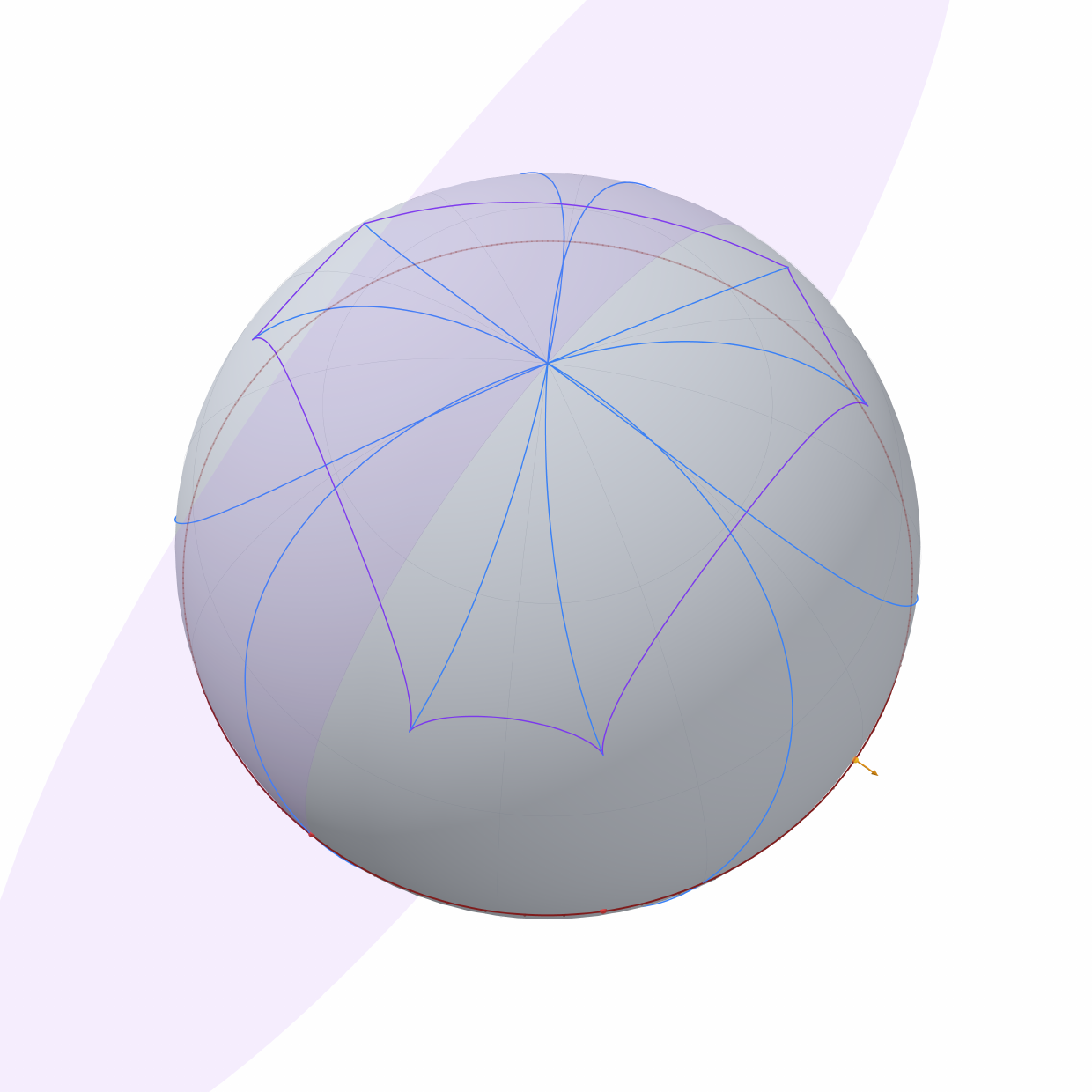}}
  \caption{The inflection set (violet) and simultaneity set (blue) of the trefoil knot (left). {This shows that the algorithm in works well in practive even if the input curve is non-generic. } }
  \label{fig:pht-curves}
\end{figure}

\begin{figure}[htbp]
  \centering
    \fcolorbox{gray!60}{white}{%
    \includegraphics[width=0.31\linewidth]{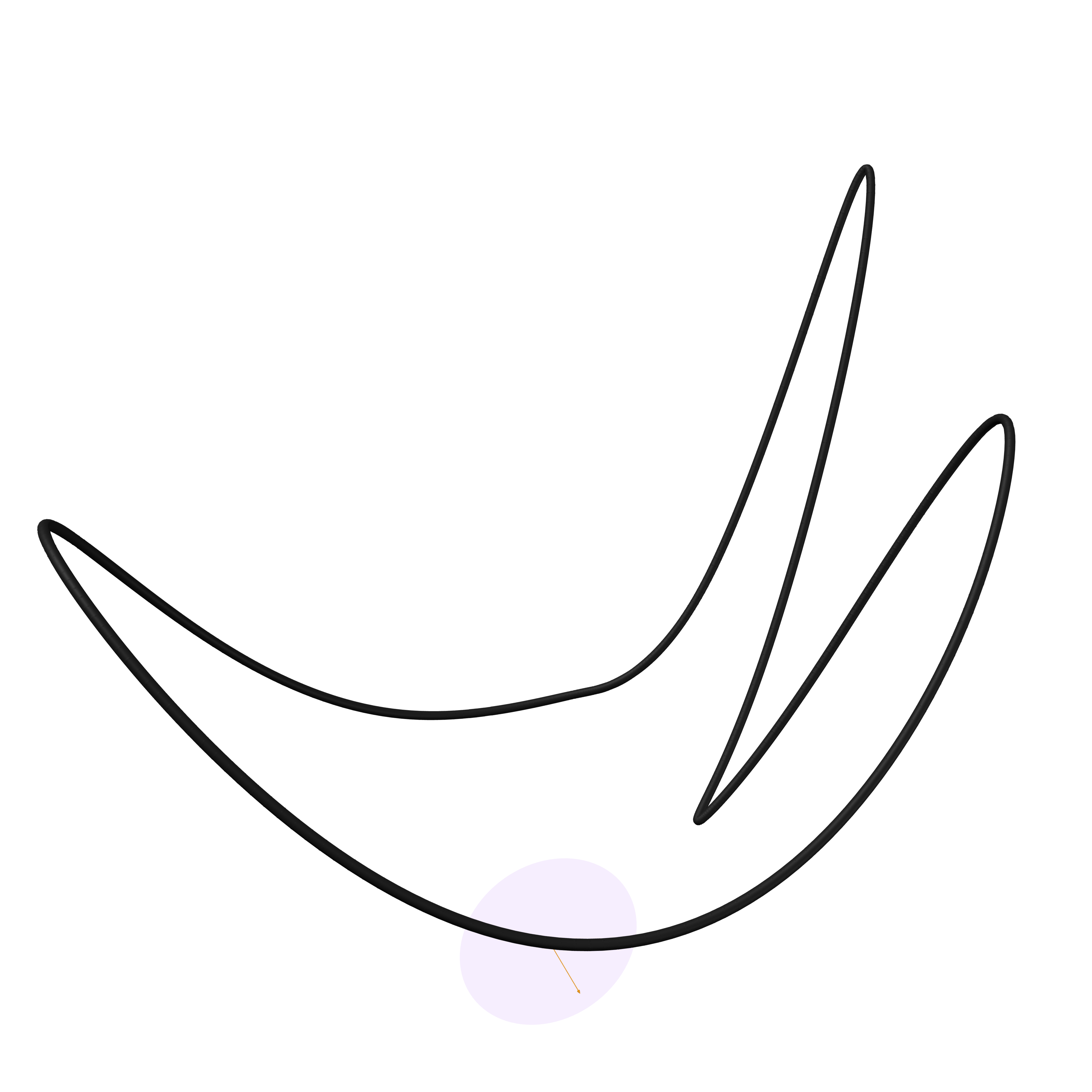}}
    \fcolorbox{gray!60}{white}{%
    \includegraphics[width=0.31\linewidth]{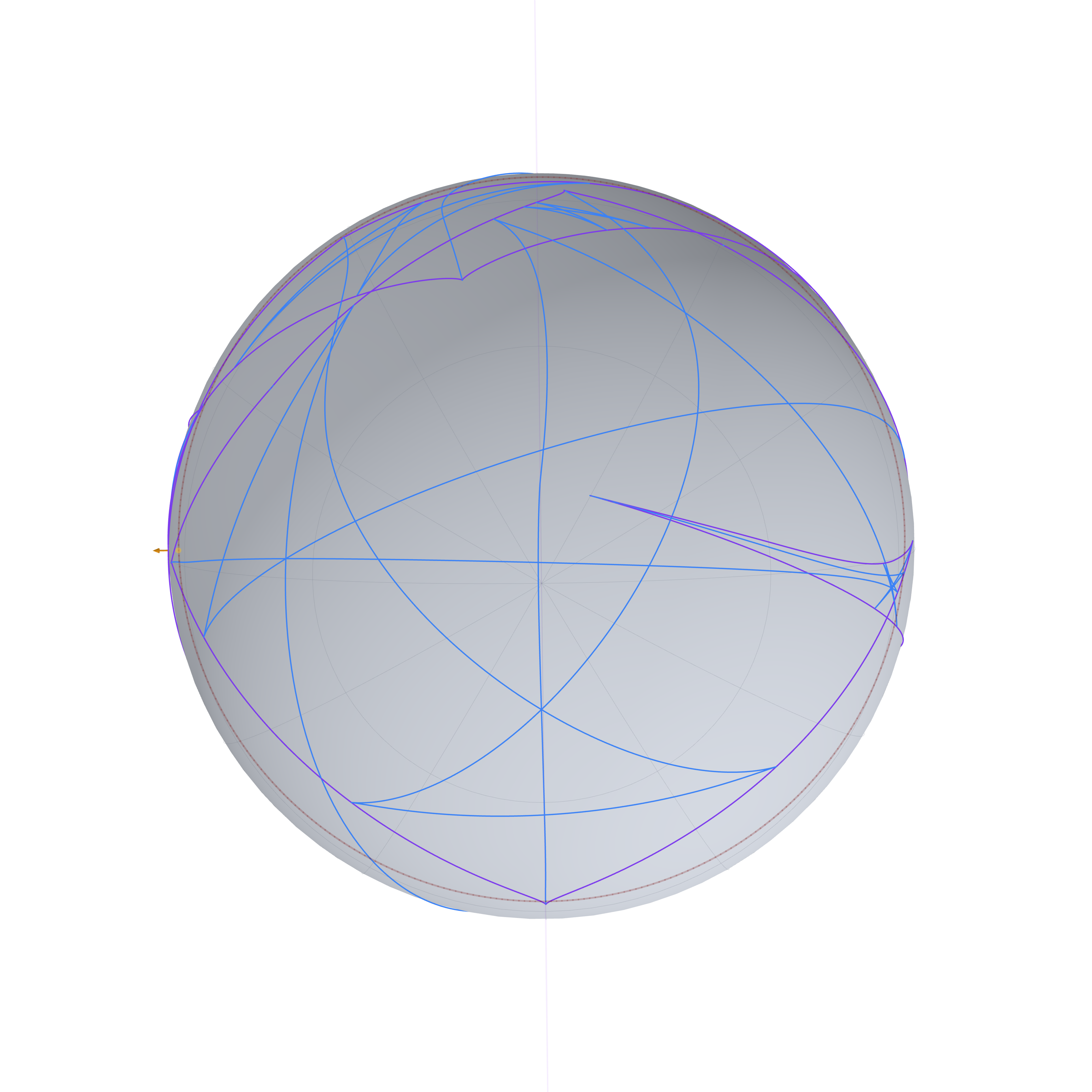}}
    \fcolorbox{gray!60}{white}{%
    \includegraphics[width=0.31\linewidth]{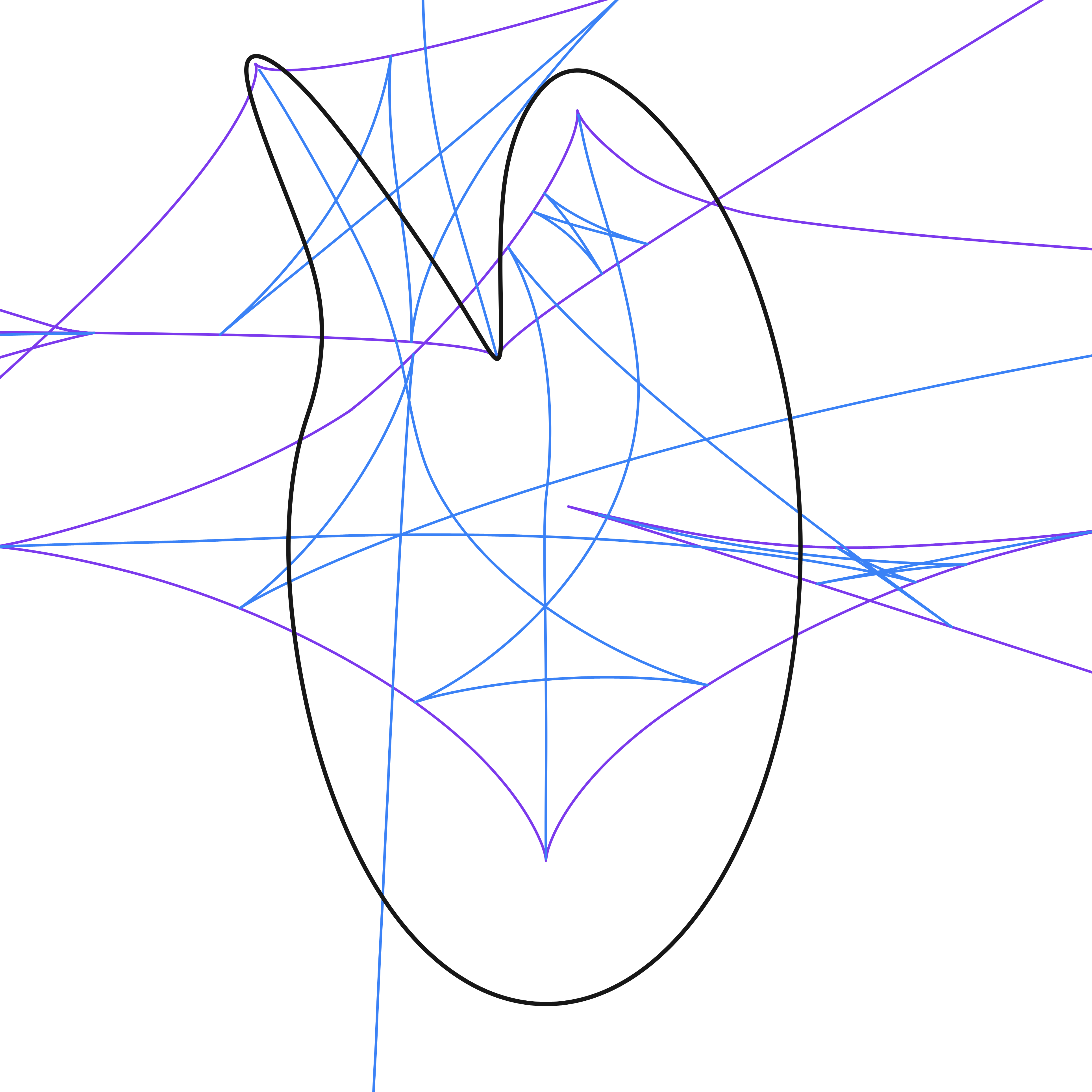}}

    \fcolorbox{gray!60}{white}{
    \includegraphics[width=0.47\linewidth]{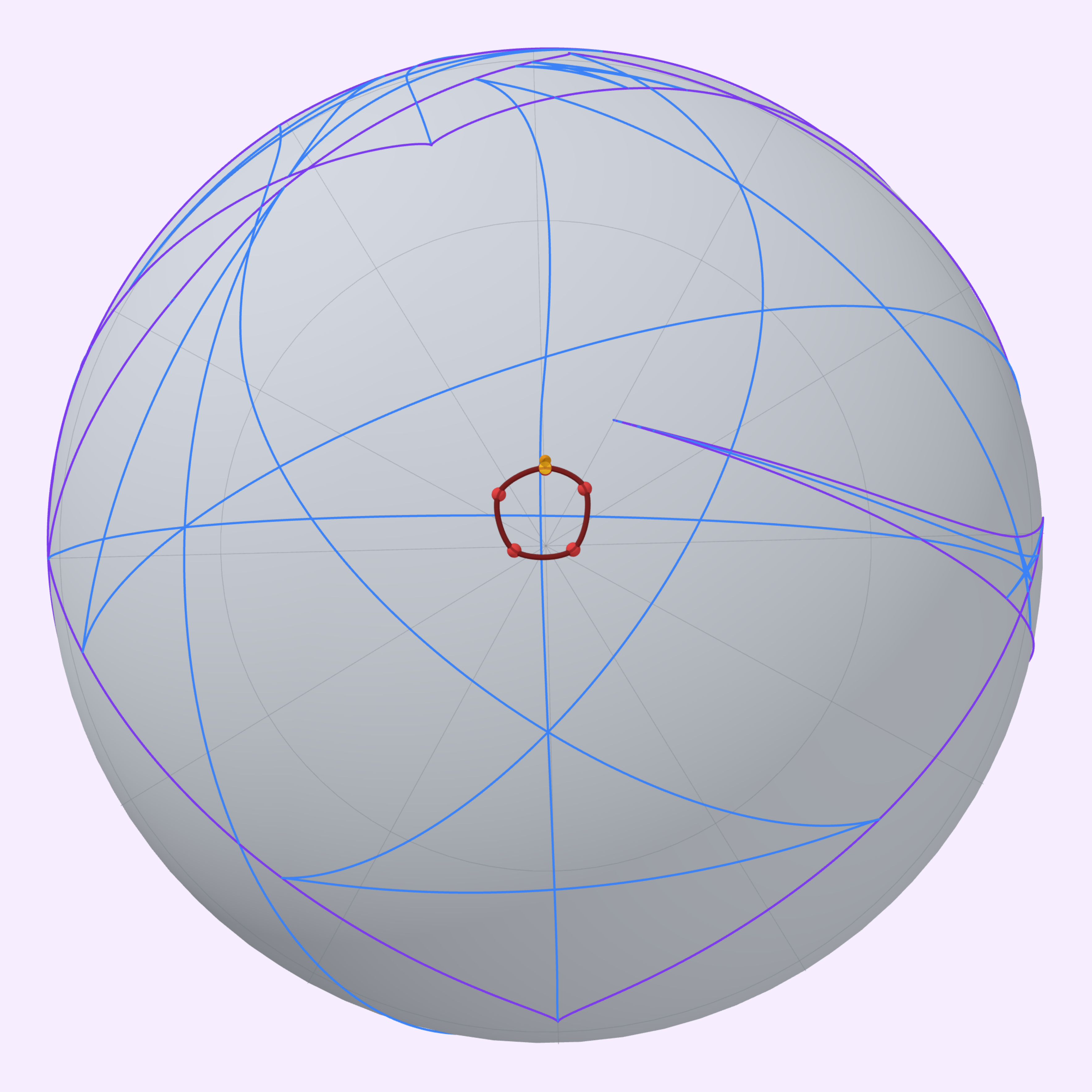}}
    \hfill
    \fcolorbox{gray!60}{white}{
    \includegraphics[width=0.47\linewidth]{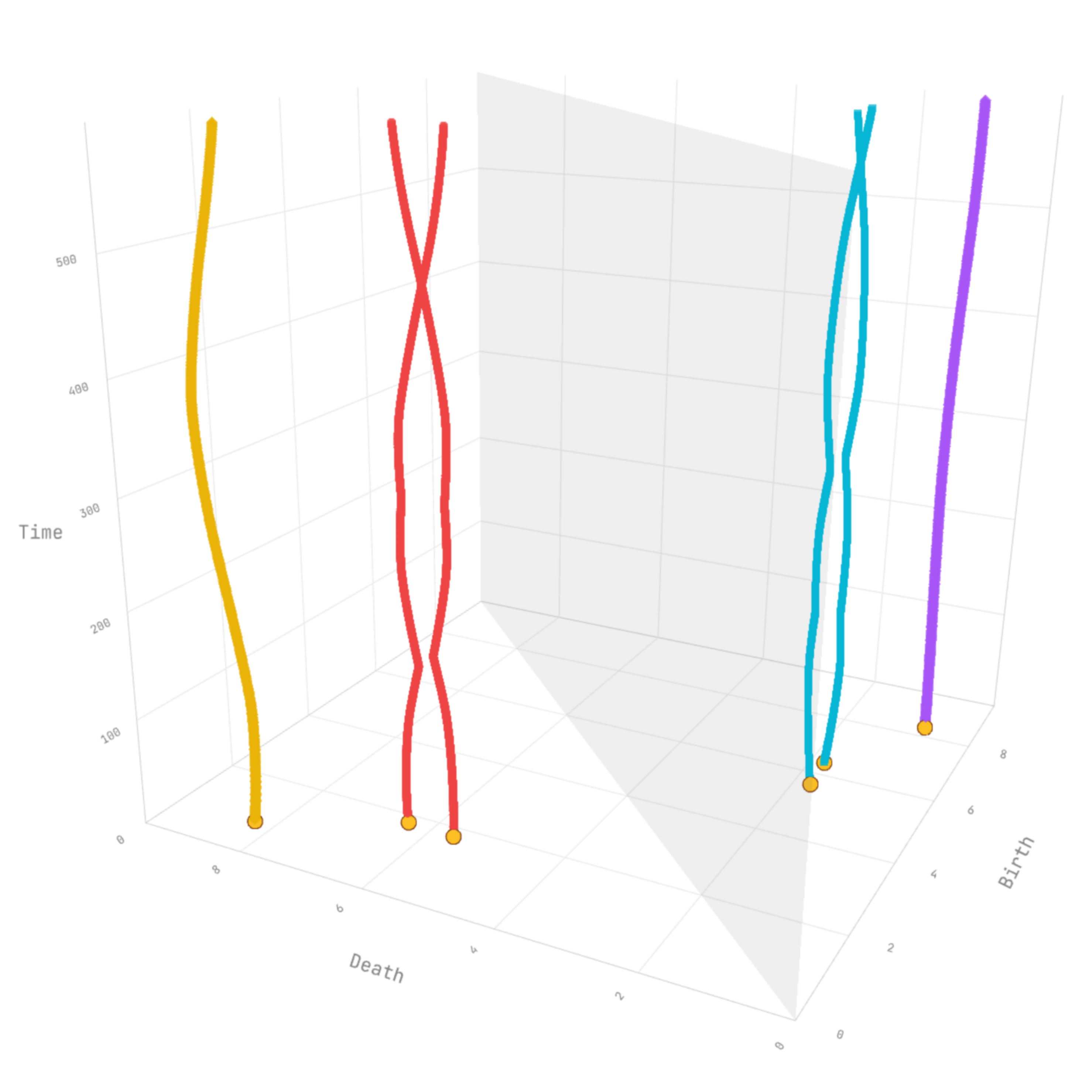}}
    \fcolorbox{gray!60}{white}{
    \includegraphics[width=0.47\linewidth]{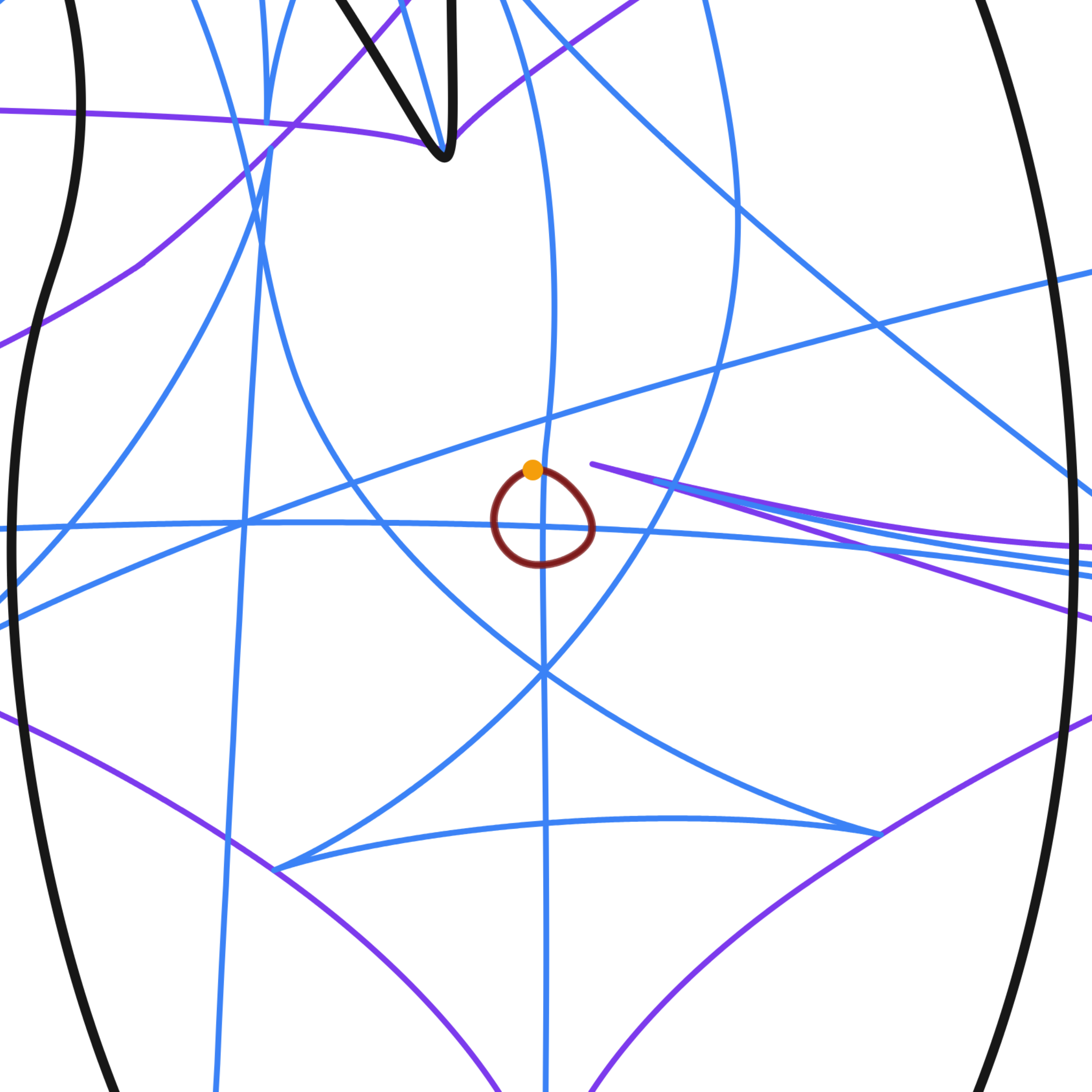}}
    \hfill
    \fcolorbox{gray!60}{white}{
    \includegraphics[width=0.47\linewidth]{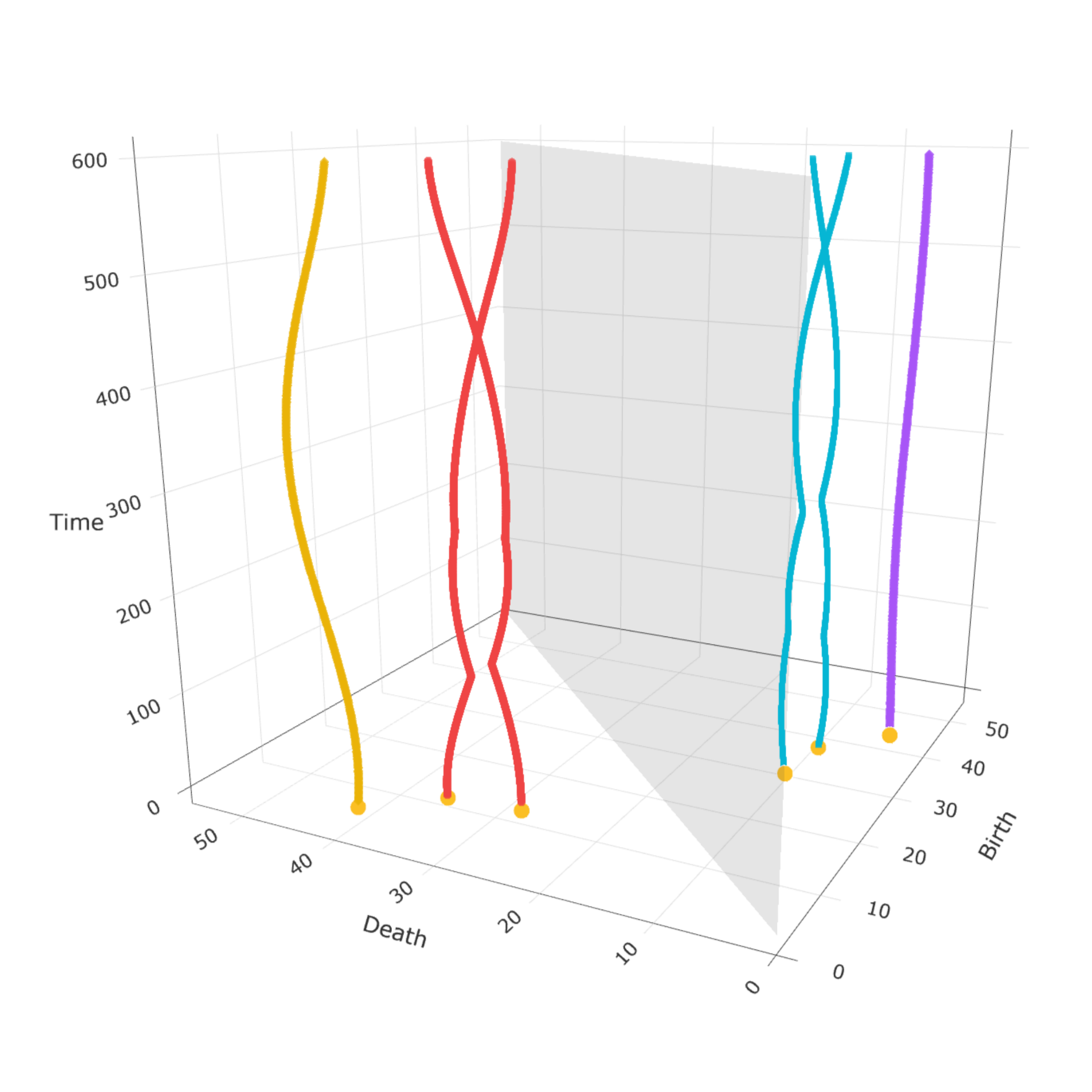}}
    
    \caption{The inflection set and simultaneity set (middle) of a deformed ellipse lifted to a paraboloid (left). It corresponds to the focal and symmetry sets of the same plane curve. {We see that the monodromy of the vineyard for the indicated observation loop on the sphere for the lifted deformed ellipse in the PHT setting is the same as the corresponding vineyard for the deformed ellipse in the plane in the RPT, c.f. \cite{chambers2026singularsourcevineyardmonodromy}. This gives experimental confirmation of the discussion of lifting to the paraboloid and indicates that our tools can be used to find monodromy in examples.}}
    \label{fig:pht-lift}
\end{figure}

\subparagraph{Vineyards}
Similar to \textsc{Bouquet2D}, the vineyard stacks the extended persistence diagrams of the height function with each direction decided by a loop, which is input by the user, on the sphere of directions. The observation loop can be drawn as a spline loop (Figure~\ref{fig:bpht-tanglecube}) on the sphere, or for a more global overview, by editing a loop along the equator of the sphere using handles (Figure~\ref{fig:bpht-chair}). For all cases, there is also a slider which helps to hide spurious persistence points which may pop up close to the diagonal. {The user can choose to hide pairs with persistence value less than some fraction of the maximum persistence value, as set by the slider. This is for display purposes only.} 

\begin{figure}[htbp]
  \centering
    \fcolorbox{gray!60}{white}{%
    \includegraphics[width=0.47\linewidth]{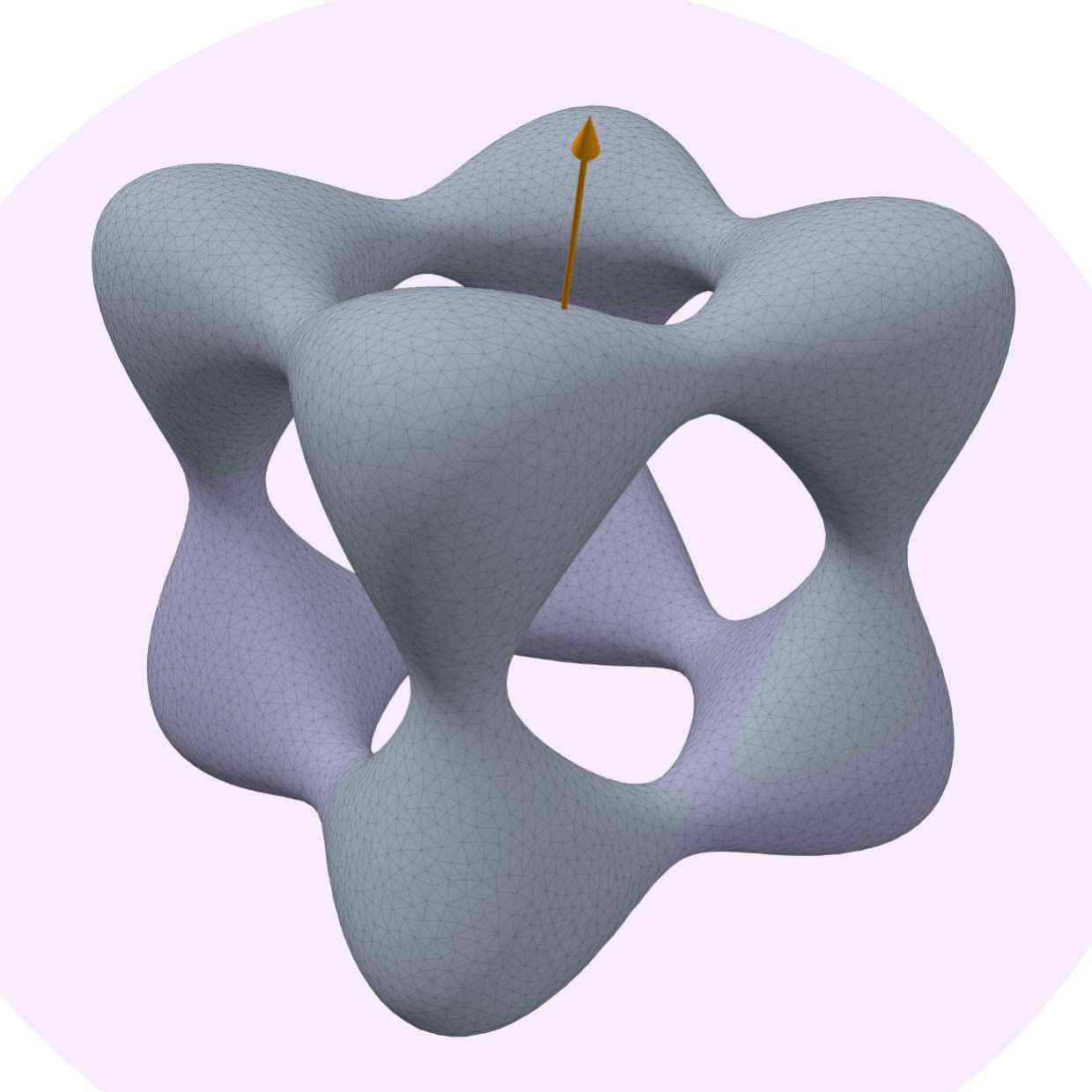}}
    \hfill
    \fcolorbox{gray!60}{white}{%
    \includegraphics[width=0.47\linewidth]{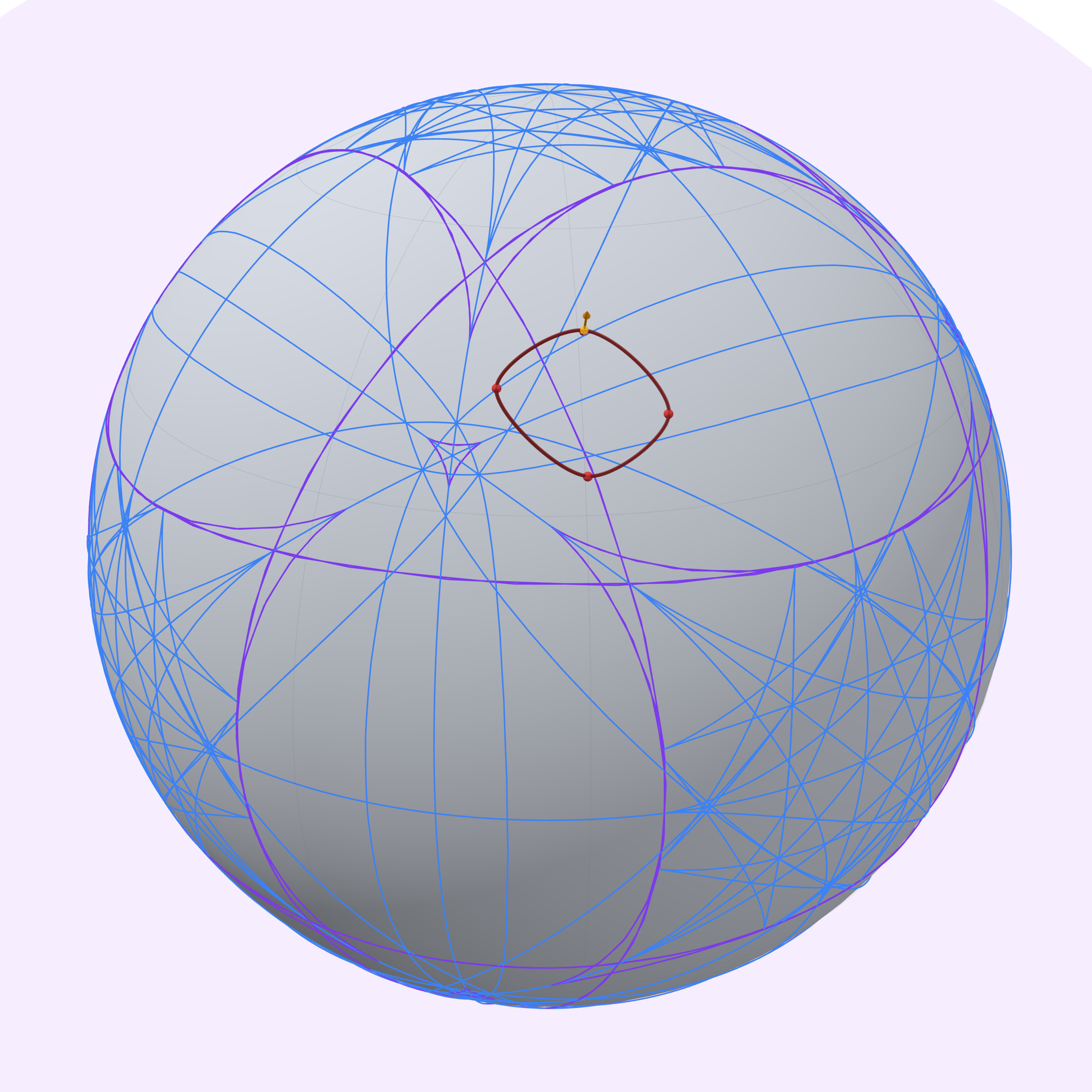}}

    \fcolorbox{gray!60}{white}{%
    \includegraphics[width=0.47\linewidth]{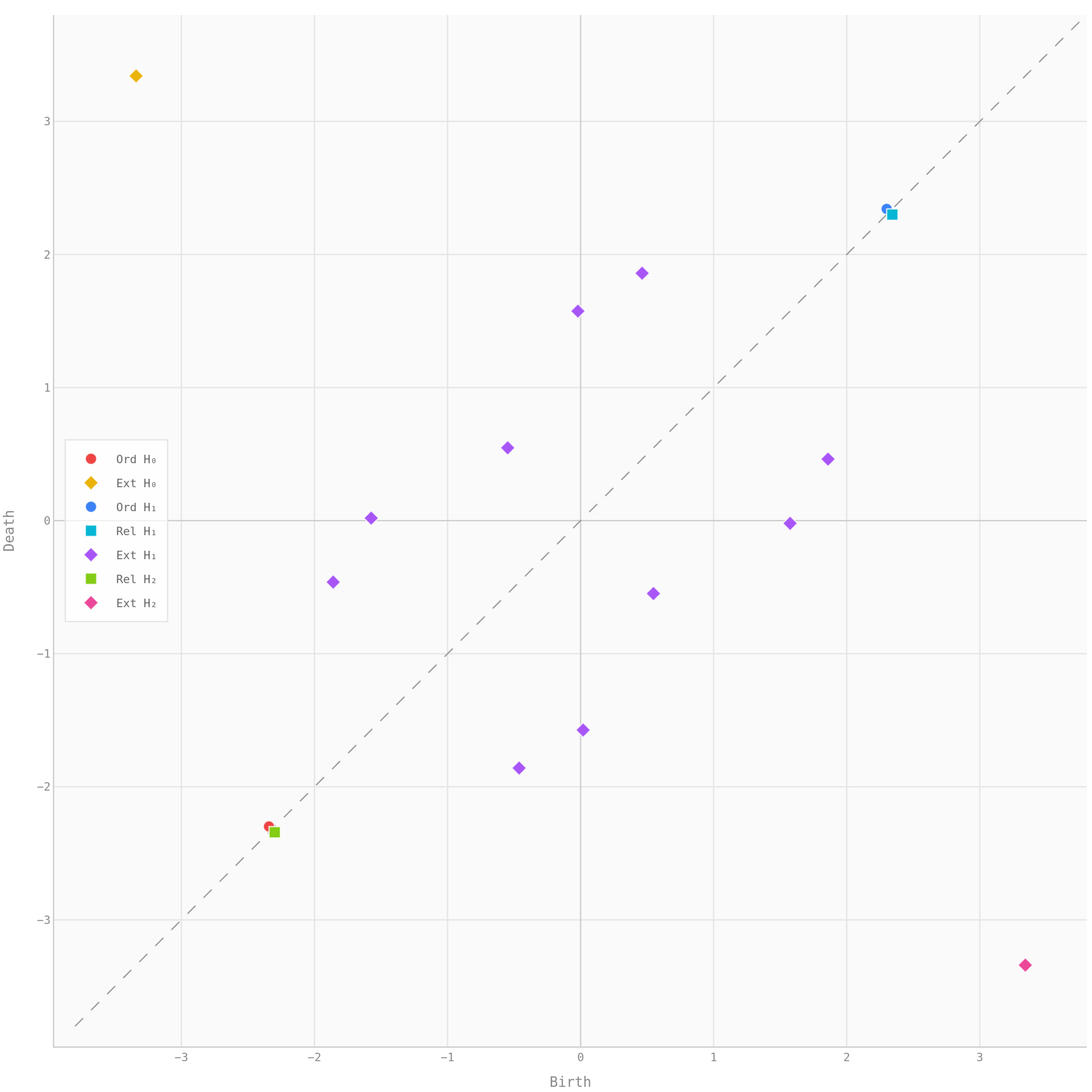}}
    \hfill
    \fcolorbox{gray!60}{white}{%
    \includegraphics[width=0.47\linewidth]{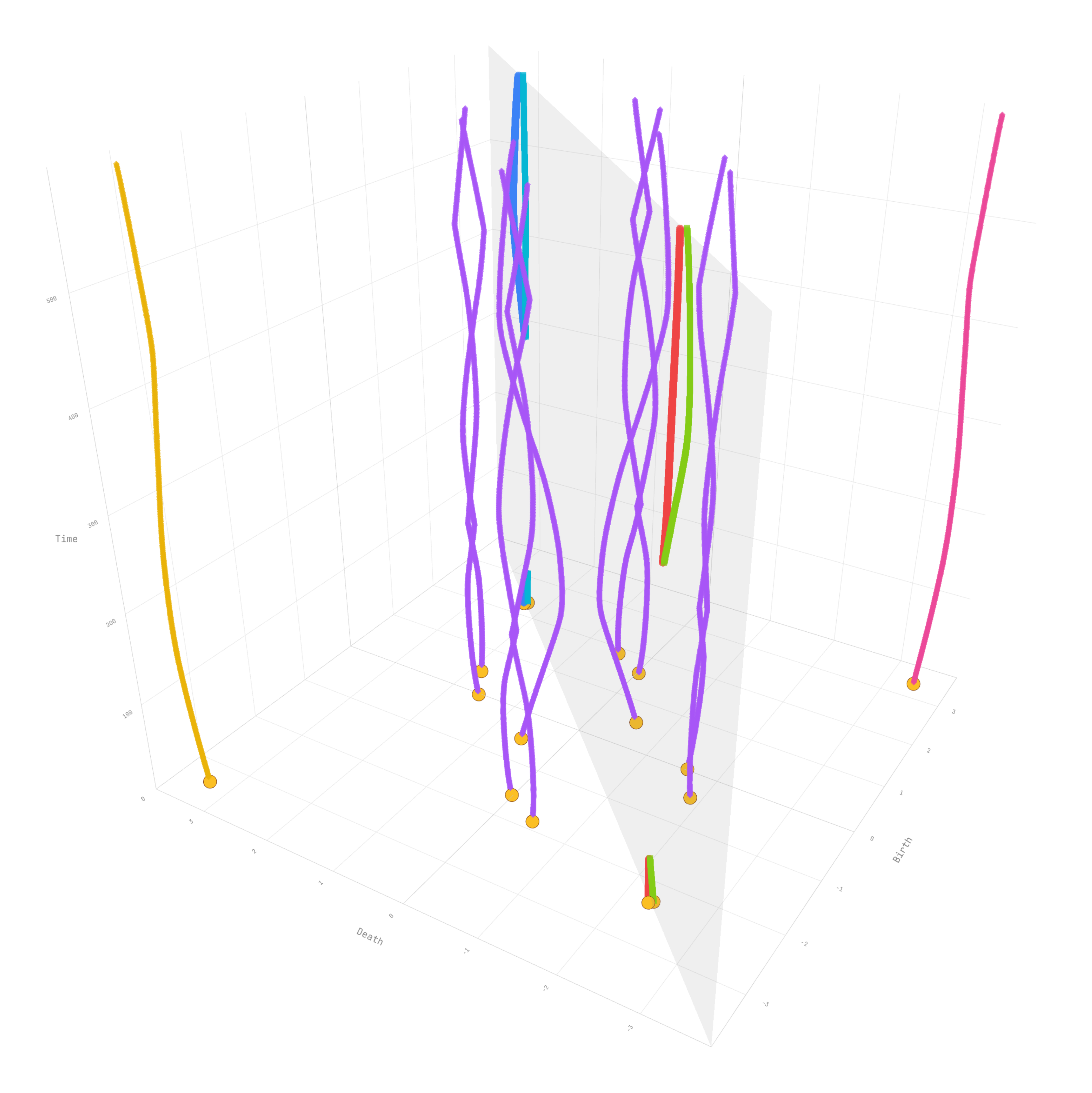}}
  \caption{The bifurcation set of a tanglecube with the user drawn spline observation loop (top), the corresponding persistence diagram and vineyard (bottom).}
  \label{fig:bpht-tanglecube}
\end{figure}

\begin{figure}[htbp]
  \centering
    \fcolorbox{gray!60}{white}{%
    \includegraphics[width=0.47\linewidth]{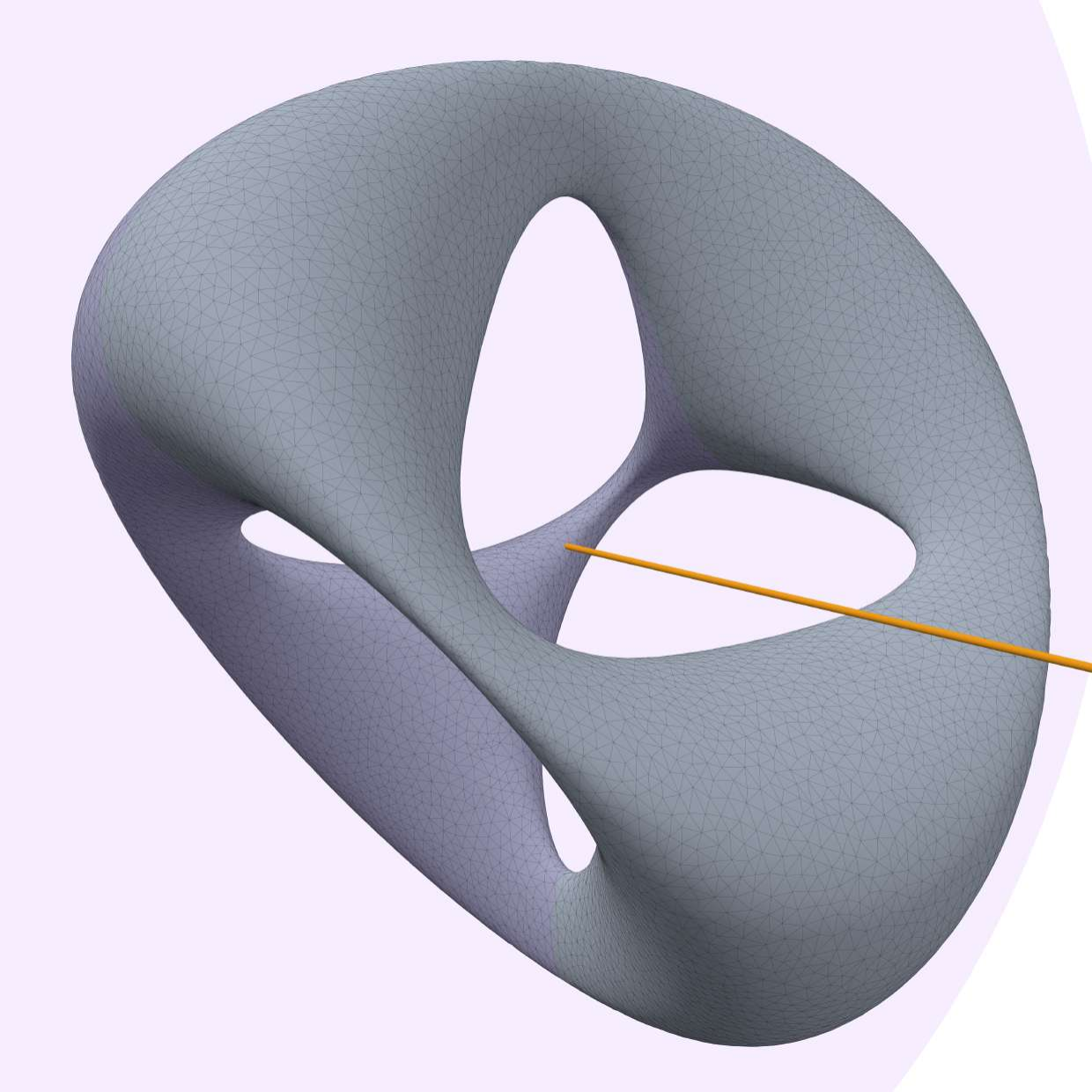}}
    \hfill
    \fcolorbox{gray!60}{white}{%
    \includegraphics[width=0.47\linewidth]{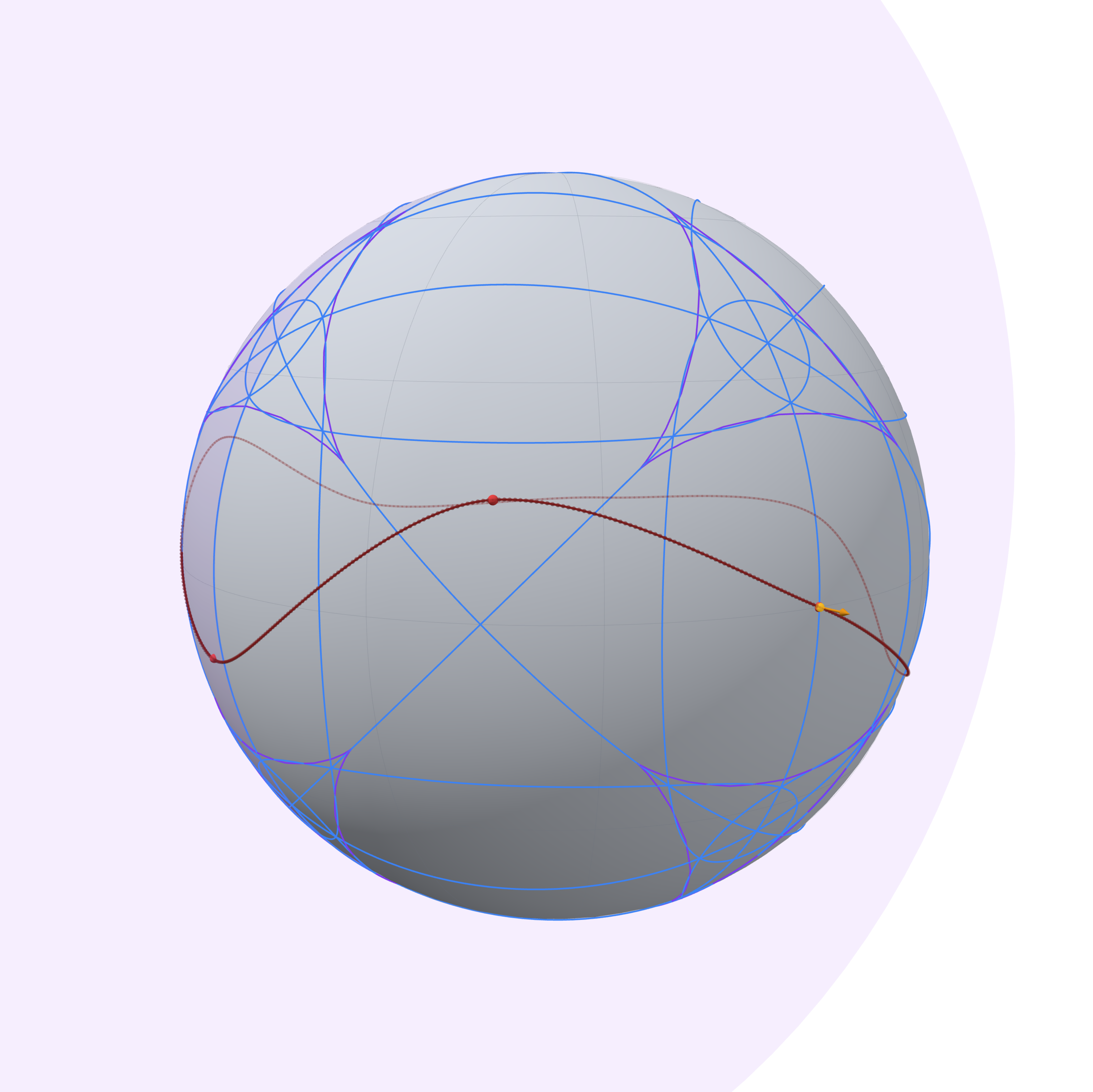}}

    \fcolorbox{gray!60}{white}{%
    \includegraphics[width=0.47\linewidth]{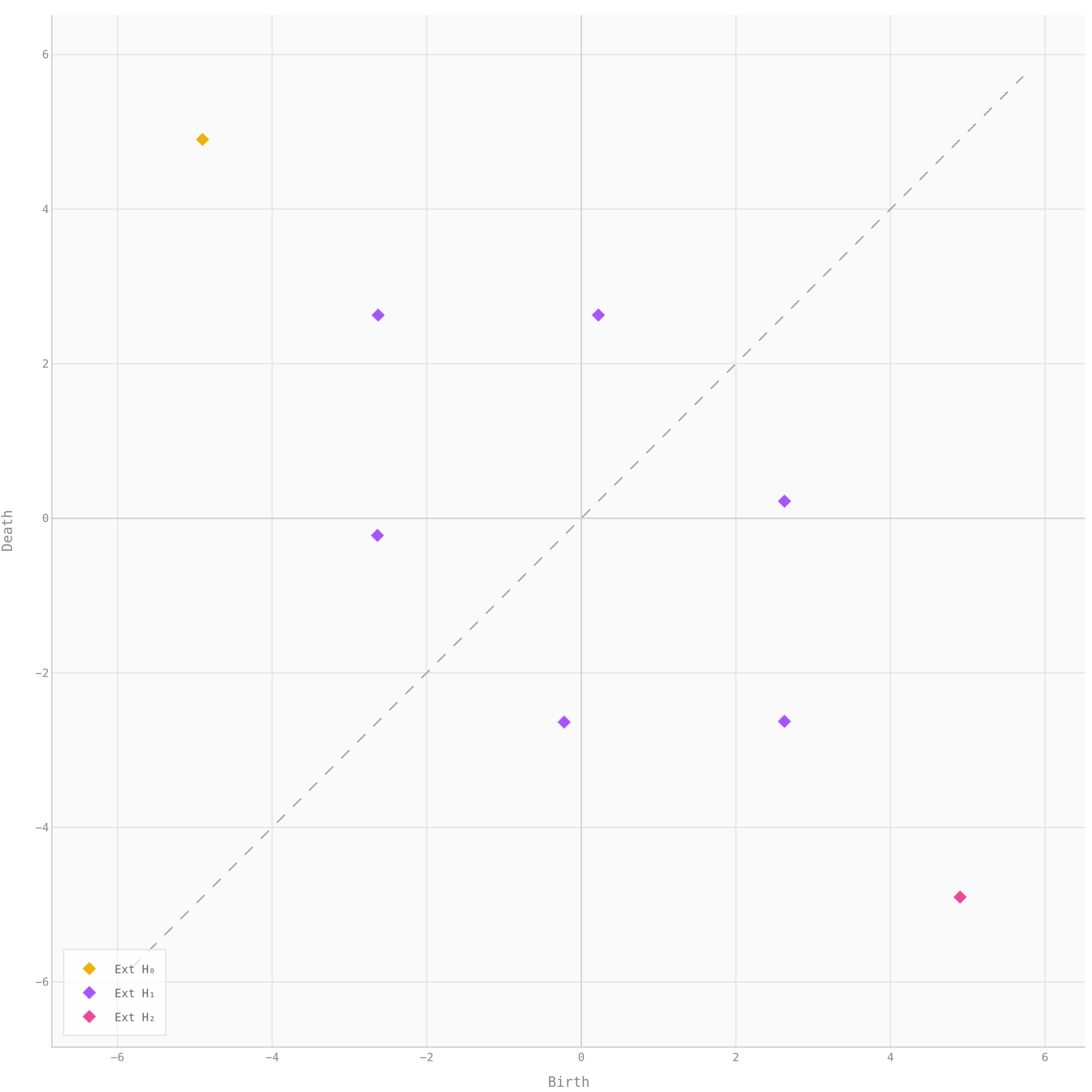}}
    \hfill
    \fcolorbox{gray!60}{white}{%
    \includegraphics[width=0.47\linewidth]{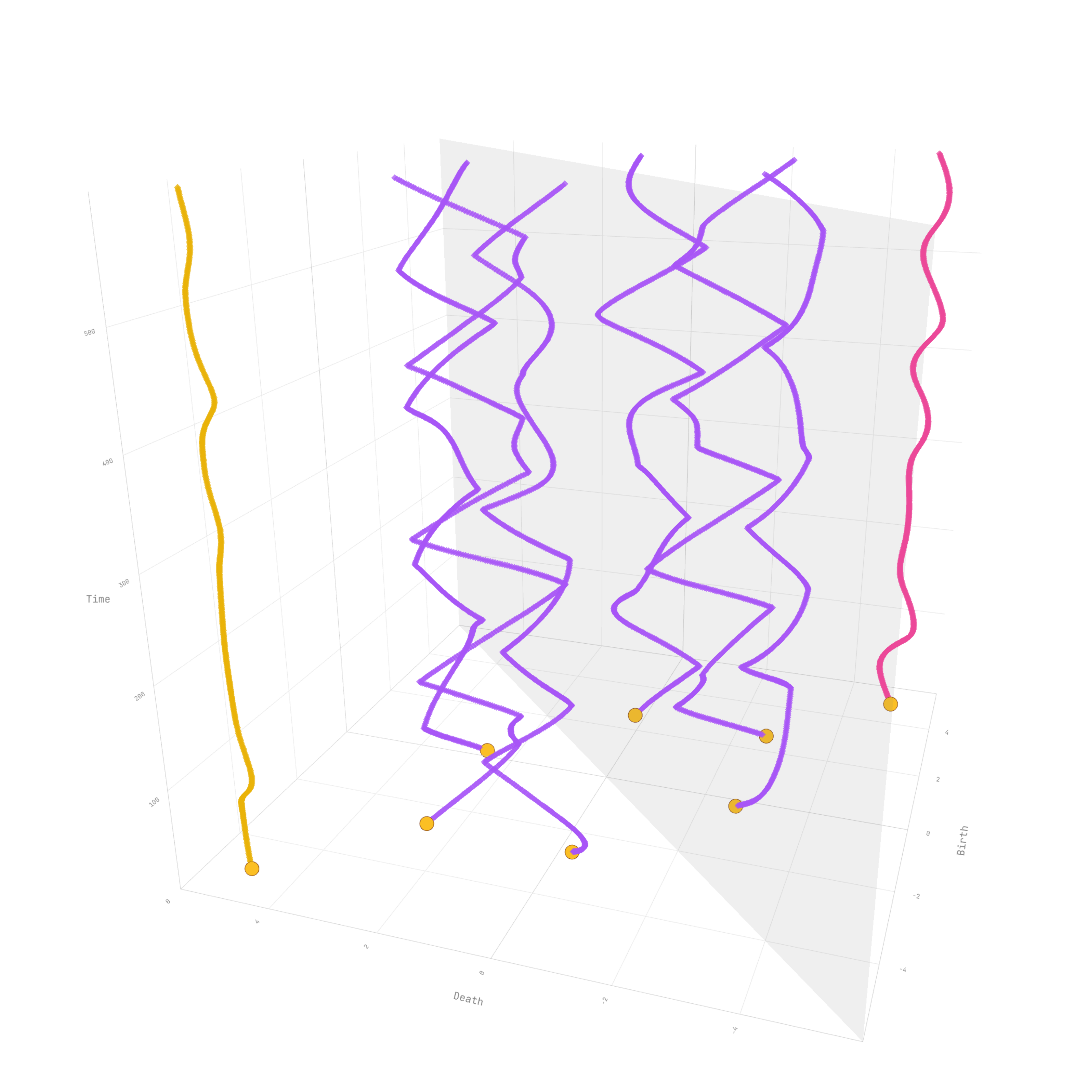}}
  \caption{The bifurcation set of a chair, with an observation loop near the equator on the sphere of directions (top), with the corresponding persistence diagram and vineyard (bottom).}
  \label{fig:bpht-chair}
\end{figure}

}

\section{Evaluation Overview}
\label{sec:evaluation}

\begin{figure}[htbp]
  \centering
  \includegraphics{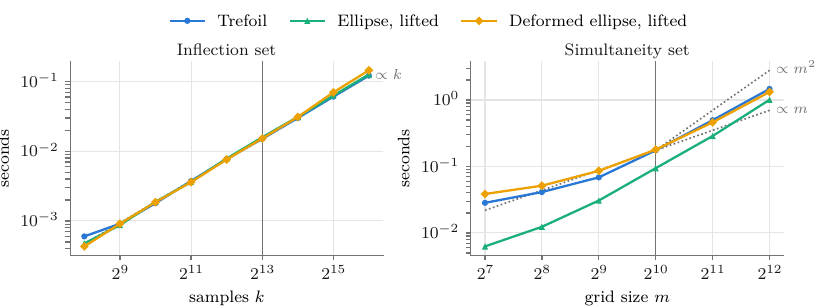}
  \caption{Running times of the inflection set against the number $k$ of samples (left) and of the simultaneity set against the grid size $m$ (right), for three curves; vertical lines: the defaults.}
  \label{fig:eval-curves1}
\end{figure}

\begin{figure}[htbp]
  \centering
  \includegraphics{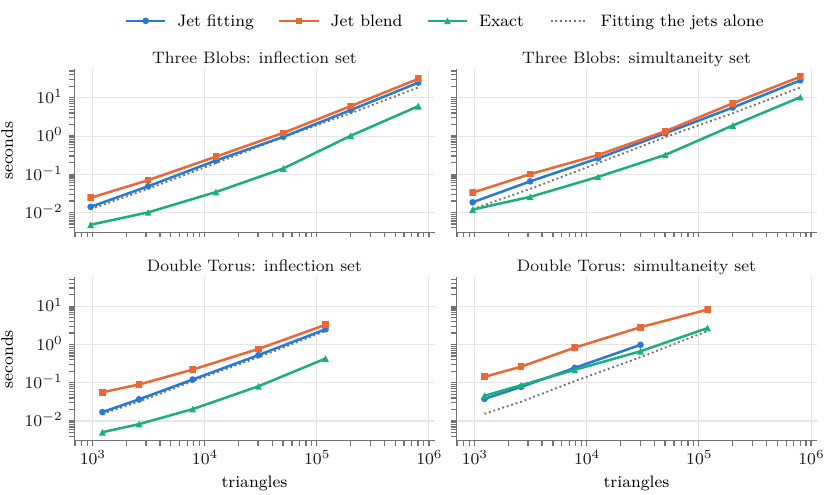}
  \caption{Running times of the three methods against the number of triangles, for two implicit surfaces meshed at levels 3 to 8; dotted: fitting the jets alone (Table~\ref{tab:eval-surfaces}).}
  \label{fig:eval-surfaces1}
\end{figure}

We timed \textsc{BouquetPHT} on a laptop with an Intel Core i7-13850HX and 32 GB of RAM. 
At the default resolution, $k=8192$ samples for the inflection set and an $m\times m$ grid with $m=1024$ for the simultaneity set (Section~\ref{subsec:bpht-curves}), the inflection set of a curve takes about 15ms and its simultaneity set 0.04 to 0.2s, nearly independently of the number of points (Figure~\ref{fig:eval-curves1}). 
For surfaces, the bifurcation sets from jet fitting, the jet blend, and isosurfaces all take time about linear in the number of triangles (Figure~\ref{fig:eval-surfaces1}).
On Three Blobs, computing as an isosurface is fastest, while the jet blend takes 13 to 78\% longer than the jet fitting. Accuracy wise, 95\% of the jet blend's sets lie within $0.25^\circ$ of that of the isosurface, while the jet fitting's simultaneity set breaks into hundreds of pieces. We also use two methods of mesh subdivision, for a better resolution of the bifurcation sets. Appendices~\ref{app:refine} and~\ref{app:evaluation} give further details on the setup, as well as the more complete complexity analyses and the accuracy measurements. 

\section{
Future directions}


We see several natural directions for further work. 
{
In our examples, vines were always easy to track visually. However, in more complicated cases, the vineyard algorithm~\cite{CohenSteiner2006}, as implemented in GUDHI~\cite{gudhi:PersistenceMatrix}, can be applied to the coned filtration that defines extended persistence, and will be a part of the application in a future update.}
The most immediate extension is a \textsc{Bouquet3D} tool for the radial
persistence transform of curves and surfaces in $\mathbb{R}^3$, where loops of
centres move through space. Beyond that similar tools for the larger family of persistence transforms described in~\cite{Shoving} are obvious further targets.

\clearpage 

\bibliography{references}

\paragraph*{AI Statement}

AI was used in drafting portions of the text, as well as for background literature searches and for simplifying and checking some of calculations.
In addition, portions of the code for the tools were written using AI, primarily with regard to the interface.

\clearpage 

\appendix

\section{More preliminaries: geometry of curves and surfaces}
\label{sec:geometryBackground}

\subsection{2D: Focal and Symmetry Set}

Let $\mathcal{M}$ be a smooth plane curve with an arc-length parametrization $\gamma(s)$.
Write $\mathbf{t}(s)=\gamma'(s)$ for the unit tangent and let $\mathbf{n}(s)$ be the unit normal obtained by rotating $\mathbf{t}(s)$ counterclockwise through $90^\circ$. 
The focal set of $\mathcal{M}$ is its evolute, the locus of its centres of curvature~\cite{porteous2001geometric}.

\begin{definition}[Curvature and Radius of Curvature]
The \textbf{curvature} $\kappa(s)$ is the rate of change of the tangent vector in the direction of the normal,
$    \mathbf{t}'(s) = \kappa(s) \mathbf{n}(s)$.
The \textbf{radius of curvature} $\rho(s)$ is the reciprocal of the curvature:
\begin{equation*}
    \rho(s) = \frac{1}{\kappa(s)}, \quad \text{for } \kappa(s) \neq 0
\end{equation*}
\end{definition}

\begin{definition}[Evolute]
The \textbf{evolute} (or focal set) of $\mathcal{M}$ is the curve $E(s)$ defined by the centres of osculating circles {of the plane curve} $\mathcal{M}$,
$E(s) = \gamma(s) + \rho(s) \mathbf{n}(s)$,
where $\mathbf{n}(s)$ is the unit normal vector to the curve at $\gamma(s)$.
\end{definition}

A point $\gamma(s)$ is critical for the squared-distance function $d_{\mathbb{E}}(\cdot,p)^2|_{\mathcal{M}}$ precisely when $p$ lies on the normal line at $\gamma(s)$.
Writing $p=\gamma(s)+u\mathbf{n}(s)$, the second derivative with respect to arc length at this critical point is $2(1-u\kappa(s))$. 
It vanishes precisely when $\kappa(s)\neq 0$ and $u=1/\kappa(s)$, so the focal set consists of the centres for which the squared-distance function has a degenerate critical point.

\begin{definition}[Symmetry set, \cite{Bruce1985symmetry}] \label{def:symmetry_set}
Let $\M \subset \mathbb{R}^d$ be a smooth manifold. The symmetry set $\symm (\M)$ of $\M$ is 
the set of points $p$ in $\mathbb{R}^d$, such that there is a radius $r$ so that $B(p,r)$ is tangent to $\M$ in at least two places.
\end{definition}

\begin{figure}[htbp]
    \centering
    \includegraphics[width=0.65\textwidth]{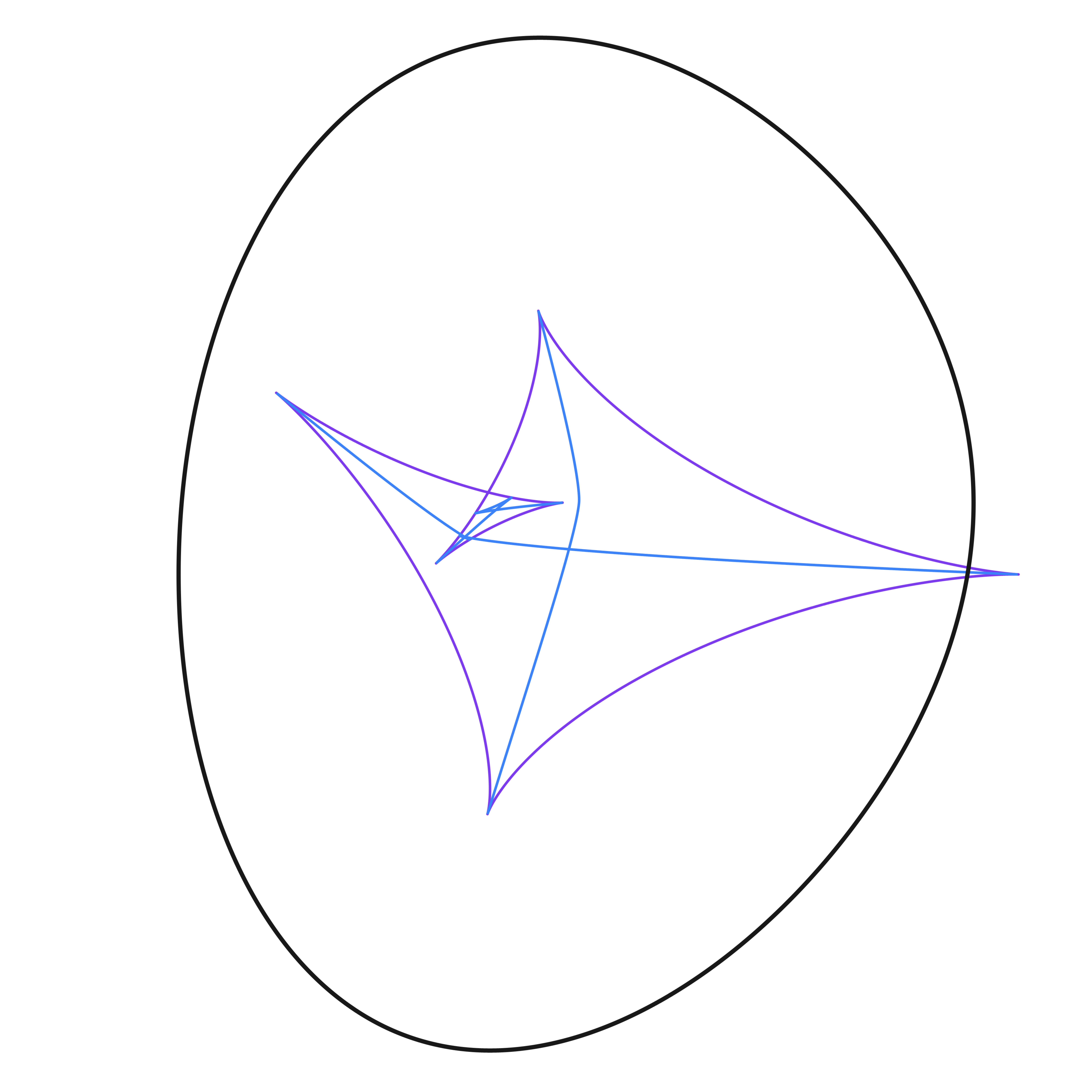}
    \caption{Visualising the focal set (evolute) and symmetry set of a spline-defined curve $\mathcal{M}$. The purple locus represents the evolute. The blue locus represents the symmetry set.}
    \label{fig:focal_set_visualiser}
\end{figure}

In the plane, the centres in Definition~\ref{def:symmetry_set} before taking the closure are precisely those for which the squared-distance function has two distinct critical points at a common value. 
Indeed, the radius to each point of tangency is normal to $\mathcal{M}$, and the square of that radius is the common critical value.
The union of the symmetry and focal sets is called the \emph{generalized symmetry set}, which is the bifurcation set of the planar squared-distance family.
Its local configurations are described by the classification of singularities in~\cite{Bruce1985symmetry}.
Figure~\ref{fig:focal_set_visualiser} shows the two sets for a spline-defined curve.

\subsection{Curves in 3D: the Frenet frame} \label{sec:Frenet}

We 
recall {some notions from differential geometry of curves in $\mathbb{R}^3$ and in particular}  the Frenet frame following the conventions of~\cite[Ch. 2.3]{ONeill2006}. {In light of the applications below, we denote our curve by $\Gamma(t)$ and we write $l(t)$ for its length. } 
Let $\bar\Gamma$ be the unit-speed reparametrization of $\Gamma(t)$, so that $\Gamma(t)=\bar\Gamma(l(t))$, with arc length $s$. So, derivatives of $\bar\Gamma$ and of its frame are taken in $s$, and those of $\Gamma$ in $t$. The unit tangent of $\bar\Gamma$ is $T=\bar\Gamma'$, and its \emph{curvature} is $\kappa=\norm{T'}$. Where $\kappa>0$, the \emph{principal normal} is $N=T'/\kappa$ and the \emph{binormal} is $B=T\times N$. These 3 orthonormal vectors $\{T,N,B\}$ make up the \emph{Frenet frame}. We then have the \emph{torsion} $\tau$ defined\footnote{do Carmo~\cite{doCarmo2016} defines the torsion by $B'=\tau N$, which changes its sign.} by $B'=-\tau N$, and the frame moves by the Frenet formulae:
\begin{align*}
  T'&=\kappa N,&N'&=-\kappa T+\tau B,&B'&=-\tau N.
\end{align*}
The plane through $\bar\Gamma(s)$ orthogonal to $B(s)$, spanned by $T(s)$ and $N(s)$, is the \emph{osculating plane}. Near $s_0$, with $\sigma=s-s_0$ and the frame, $\kappa$ and $\tau$ taken at $s_0$, the Frenet approximation
\begin{equation*}
  \bar\Gamma(s)\approx\bar\Gamma(s_0)+\sigma T+\kappa\frac{\sigma^2}{2}N+\kappa\tau\frac{\sigma^3}{6}B
\end{equation*}
keeps the leading term of $\bar\Gamma(s)-\bar\Gamma(s_0)$ along each of $T$, $N$ and $B$. So $\bar\Gamma$ stays in its osculating plane up to second order, and $\tau$ measures how fast it twists out of it. 

The frame, the curvature and the torsion of $\Gamma$ at $t$ are those of $\bar\Gamma$ at $s(t)$. Hence, we get the following Frenet formulae for our original parametrization:
\begin{equation}
  T'=\kappa\norm{\Gamma'}N,\qquad N'=-\kappa\norm{\Gamma'}T+\tau\norm{\Gamma'}B,\qquad B'=-\tau\norm{\Gamma'}N,
  \label{eq:FrenetSeretFormulae}
\end{equation}
which lead us to
\begin{gather}
  T=\frac{\Gamma'}{\norm{\Gamma'}},\qquad N=B\times T,\qquad B=\frac{\Gamma'\times\Gamma''}{\norm{\Gamma'\times\Gamma''}},
  \nonumber \\
  \kappa=\frac{\norm{\Gamma'\times\Gamma''}}{\norm{\Gamma'}^3},\qquad
  \tau=\frac{\scalprod{\Gamma'\times\Gamma''}{\Gamma'''}}{\norm{\Gamma'\times\Gamma''}^2}=\frac{\det(\Gamma',\Gamma'',\Gamma''')}{\norm{\Gamma'\times\Gamma''}^2}. \label{eq:FormulaTau}
\end{gather}
In particular, the osculating plane at $\Gamma(t)$ is spanned by $\Gamma'(t)$ and $\Gamma''(t)$, and $B(t)$ is its unit normal. Note that the curvature is positive only when $\Gamma'\times\Gamma''\neq0$.

\subsection{The geometry of surfaces in 3D} \label{sec:surfaceGeometry}


We recall some standard facts pertaining to surfaces in $\R^3$, following~\cite{doCarmo2016, ONeill2006}. Let $\M$ be a smooth oriented surface with unit normal $N$, which we view as the \emph{Gauss map} $N:\M\to S^2$. The speed at which the normal turns as $p$ moves on $\M$ measures how much $\M$ bends. At each point $p$, the differential $dN_p$ is a self-adjoint linear map  (a symmetric matrix in local coordinates) of the tangent plane $T_p\M$ (the tangent plane of $S^2$ at $N(p)$ is also the plane orthogonal to $N(p)$), and its negative $S_p=-dN_p$ is referred to as the \emph{shape operator}. The eigenvectors of $S_p$ are two orthogonal directions, called the \emph{principal directions}, and its eigenvalues $k_1,k_2$ are the \emph{principal curvatures}. Geometrically speaking, cut $\M$ by a plane through $p$ containing $N(p)$, and take the curvature at $p$ of the curve so obtained, counted positive when the curve bends towards $N(p)$. If the plane makes the angle $\theta$ with the first principal direction, this curvature is $k_1\cos^2\theta+k_2\sin^2\theta$. So, with $k_1\ge k_2$, the principal curvatures are its largest and smallest values over all such planes, attained when the plane contains a principal direction. We define the product $K=k_1k_2=\det dN_p=\det S_p$ as the \emph{Gaussian curvature}.

All of this can be read off from a local {description} 
of $\M$. Considering $e_1,e_2,e_3$ as the standard Euclidean basis for $\R^3$, move $\M$ by a rigid motion so that $p$ is the origin, $N(p)=e_3$, and the principal directions are $e_1,e_2$. The tangent plane at $p$ is then the plane $z=0$, and near $p$, the surface is the graph $z=f(x,y)$ of a smooth function, with $f(0,0)=\nabla f(0,0)=0$ (since it is tangent at $p$). A function such that the surface is (locally) the graph of that function is called the \emph{Monge function} of the surface and the induced parametrization $\M$ the \emph{Monge form}. Using this description,
the normal of the graph is $N=(-f_x,-f_y,1)/\sqrt{1+f_x^2+f_y^2}$, so at the origin, 
\begin{equation*}
  S_p{ | _{p=0} } =-dN_p {|_{p=0}}=\begin{pmatrix}f_{xx}&f_{xy}\\f_{xy}&f_{yy}\end{pmatrix}.
\end{equation*}

Hence the shape operator is the Hessian of $f$, and it is diagonal with entries $k_1,k_2$, because the axes are principal directions. A Taylor's expansion of the Monge function of $\M$ at $p$ now gives,
\begin{equation*}
  z=f(x,y)=\tfrac12\bigl(k_1x^2+k_2y^2\bigr)+O\bigl(\norm{(x,y)}^3\bigr).
\end{equation*}
So, up to second order, $\M$ is the quadric $z=\frac{1}{2}(k_1x^2+k_2y^2)$ at $p$.  With a slight abuse of terminology, we identify jets with their corresponding truncated Taylor expansion: 
The Taylor polynomial of degree $d$ of $f$, is called the \emph{$d$-jet} of $\M$ at $p$.

The sign of $K(p)$ tells the shape of $\M$ near $p$, and the points are  identified based on it~\cite{doCarmo2016}. 

\begin{itemize}
  \item If $K(p)>0$, then $k_1$ and $k_2$ have the same sign. The quadric is a cap, and near $p$ the surface lies on one side of its tangent plane. The point $p$ is \emph{elliptic}.
  \item If $K(p)<0$, then $k_1$ and $k_2$ have opposite signs. The quadric is a saddle, and the surface crosses its tangent plane along two curves through $p$. These curves are tangent at $p$ to the two \emph{asymptotic directions}, the lines given by the solution set  of $k_1x^2+k_2y^2=0$ along which the surface does not bend up to second order. The point $p$ is \emph{hyperbolic}.
  \item If $K(p)=0$ but $k_1,k_2$ are not both zero, say $k_1\neq0=k_2$, the quadric is the parabolic cylinder $z=\frac12k_1x^2$. It bends in one direction only, and stays flat along a single asymptotic direction, here $e_2$. The point $p$ is \emph{parabolic}, and the terms of order three of $f$ decide how the surface meets its tangent plane. If $k_1,k_2=0$ we say the surface is flat. Here the surface coincides up to second order with its tangent plane.
\end{itemize}

The Gaussian curvature is a smooth function on $\M$. On a generic surface, the points where it vanishes form closed curves, called the \emph{parabolic curves}, which separate the elliptic from the hyperbolic regions.
{
On a generic surface, no point has both principal curvatures zero, so there are no flat points, and the parabolic curves are smooth curves, closed when $\M$ is compact~\cite[Ch. 13.2]{porteous2001geometric}.
}
Since $\det (dN_p)=K(p)$, the derivative of the Gauss map is non-degenerate away from the parabolic curves and flat points, hence the Gauss map is a local diffeomorphism {there.} 

On a parabolic curve, $dN_p$ has rank 1, and its kernel is the asymptotic direction, which means moving $p$ along that direction does not turn the normal, up to first order~\cite[Ch. 3-2]{doCarmo2016}. 
{Geometrically, the Gauss map \emph{folds} along the parabolic curve. Points close to the curve on either side of it have their normals on the same side of the image of the curve, so the image of $\M$ turns back on itself. 
{
This holds at a generic point of the parabolic curve; the exceptions are the points where the asymptotic direction is tangent to the parabolic curve itself. There the Gauss map has a \emph{cusp}, called a \emph{cusp of Gauss}, and the curve traced on the sphere by the normals along the parabolic curve has a cusp too~\cite[Ch. 13.2]{porteous2001geometric}, see also~\cite{BanchoffGaffneyMcCrory1982}.
}

}

\section{Proofs}

{
\begin{proof}[Proof of Lemma \ref{lem:binormal_cusp}] 
Because the torsion can be expressed as a determinant or signed volume it is clear that $\tau$ generically becomes zero, precisely where at sign changes of the signed volume. On the other hand, for a generic curve the zero of $\tau$ do not coincide with the zeros of its derivative: Taking the derivative of the numerator in the expression for $\tau$ in \eqref{eq:FormulaTau} yields $\langle \Gamma' \times \Gamma '' , \Gamma^{(4)}\rangle$, where $f^{(4)}$ denotes the fourth order derivative of $f$. This means that assume there is a zero of $\tau$ at $t_0$ we can ensure that the zero of $\tau'$ does not coincide by increasing the fourth order derivative at $t_0$. 

We now assume that $\tau|_{t_0}=0$, but $\tau'|_{t_0}\neq 0$.
We write $\nu = | \Gamma'|$.
Taking the derivatives of the Frenet formula \eqref{eq:FrenetSeretFormulae} for $B$ we see that
\begin{align}
B'=&-\tau \nu N 
\nonumber 
\\
&\implies   B'|_{t_0} = 0 
\nonumber 
\\ 
B''=& - \tau ' \nu N - \tau \nu' N -\tau \nu N' 
\nonumber 
\\
&\implies  B''|_{t_0}=  - \tau ' \nu N  |_{t_0} 
\nonumber 
\\
B''' =&   - \tau'' \nu N -2 \tau' \nu' N - \tau \nu'' N -2 \tau '\nu N' - 2\tau \nu'N'-\tau \nu N''  
\nonumber 
\\
& \implies B'''|_{t_0}=  - \tau'' \nu N -2 \tau' \nu' N- 2 \tau '\nu N' |_{t_0}
\nonumber 
\\  
&\phantom{ \implies B'''|_{t_0}}=   - \tau'' \nu N -2 \tau' \nu' N- 2 \tau '\nu (- \kappa \nu T + \tau \nu B) |_{t_0}
\tag{using the Frenet formulae}
\\  &\phantom{ \implies B'''|_{t_0}}=   - \tau'' \nu N -2 \tau' \nu' N+ 2 \tau ' \kappa \nu^2   T  |_{t_0} .
\nonumber 
\end{align}
Taylor's theorem implies that 
\begin{align*}
B(t) = B(t_0) +B'(t_0) (t-t_0)  +\frac{1}{2} B''(t_0)   (t-t_0)^2 + \frac{1}{6}B'''(t_0) (t-t_0) ^3 +\mathcal{O}((t-t_0)^4),
\end{align*}
so that by plugging in the expression for the derivatives of $B$ at $t_0$ we find
\begin{align*}
B(t) = &B(t_0) -  \frac{1}{2}  \tau ' \nu N  |_{t_0}  (t-t_0) ^2 -\frac{1}{6}\left( \tau'' \nu N +2 \tau' \nu' N- 2 \tau ' \kappa \nu^2   T \right)  |_{t_0} (t-t_0)^3 
\\
& +\mathcal{O}((t-t_0)^4).
\end{align*}
We suppress the dependence on $t_0$ from the expressions for $N, T, B, \tau, \kappa, \nu$, that is if no explicit point is indicated it is understood to be taken at $t_0$. 
If we only preserve leading orders in the $N(t_0)$, this means that 
\begin{align*}
    B(t) - B(t_0) &= x(t-t_0) N + y(t-t_0) T +z(t-t_0) B,
\end{align*}
with
\begin{align*}
    x(t-t_0) &= -\frac{1}{2}  \tau ' \nu   (t-t_0) ^2 +\mathcal{O}((t-t_0) ^3)
    \\
    y(t-t_0) &= -\frac{1}{3} \tau ' \kappa \nu^2 (t-t_0)^3 +   \mathcal{O}((t-t_0) ^4)
    \\
    z(t-t_0) &=   \mathcal{O}((t-t_0) ^4).
\end{align*}
We now see that $B(t) - B(t_0)$ is up to fourth order and Euclidean motion, and anisotropic scaling equal to a cusp described by $(t^2, t^3, 0)$. Figure~\ref{fig:cusp} shows such a cusp. Figure~\ref{fig:frenet} shows the frame and the inflection set of a curve with four zeros of the torsion.
\end{proof}
}

\begin{proof}[Proof of Lemma \ref{lem:behaviorF}]
Expanding at $t$ with $h=s-t$ gives $\Gamma(s)-\Gamma(t)=h\Gamma'(t)+\frac{h^2}2\Gamma''(t)+\frac{h^3}6\Gamma'''(t)+O(h^4)$ and $\Gamma'(s)=\Gamma'(t)+h\Gamma''(t)+\frac{h^2}2\Gamma'''(t)+O(h^3)$. The first column {in the matrix used in the definition} of $\mathfrak{C}$ is $\Gamma'(t)$, so the multiples of $\Gamma'$ in the other two columns do not contribute, and
\begin{align*}
  \mathfrak{C}(t,s)&=-\det\Bigl(\Gamma',\ h\Gamma''+\tfrac{h^2}2\Gamma''',\ \tfrac{h^2}2\Gamma''+\tfrac{h^3}6\Gamma'''\Bigr)(t)+O(h^5)
  \\ 
  &=\tfrac{h^4}{12}\det(\Gamma',\Gamma'',\Gamma''')(t)+O(h^5)
  \\
  &=\tfrac{h^4}{12}\,\tau(t)\,\|\Gamma'(t)\times\Gamma''(t)\|^2 +O(h^5),
\end{align*}
so $\mathfrak{C}$ vanishes to 4th order on $\Delta$. Let $w(\theta)=(2\sin(\theta/2))^4$, the fourth power of the length of the chord of the unit circle between the angles {$\varphi$ and $\varphi+\theta$ (for any $\varphi$)}: it is $2\pi$-periodic, positive except at $\theta=0$, and $w(\theta)=\theta^4+O(\theta^6)$. This implies that $\mathfrak{F}$ is $C^1$. 
We now expand around a point $t_0$, which we can assume to be $0$ without loss of generality. 
Let $h=s-t$, $m=(s+t)/2$, and write $G_j=\Gamma^{(j)}(0)$.
The Taylor expansion of $\mathfrak{C}(t,s)$ up to total degree five is 
\begin{align}
\mathfrak{C}(t,s)
=&\frac{h^4}{12}\det(G_1,G_2,G_3)
+\frac{mh^4}{12}\det(G_1,G_2,G_4)
+O\bigl(\lVert(s,t)\rVert^6\bigr)
\nonumber
\\
=&\tfrac{h^4}{12}\,\tau(0)\,\|G_1\times G_2\|^2 
+\frac{mh^4}{12}\det(G_1,G_2,G_4)
+O\bigl(\lVert(s,t)\rVert^6\bigr)
.
\tag{cf. \eqref{eq:FormulaTau}}
\end{align} 
We note that, 
\begin{align*}
     \tau' &= 
\frac{d}{dt}
\frac{\scalprod{G_1\times G_2}{G_3}}     {\norm{G_1\times G_2}^{2}}
=
\frac{\scalprod{G_1 \times G_2}{G_4}}
     {\norm{G_1\times G_2}^{2}}
-
2\frac{
  \scalprod{G_1 \times G_2}{G_3}
  \scalprod{G_1 \times G_2}{G_1 \times G_3}
}{
  \norm{G_1\times G_2}^{4}}
\\ 
  &= \frac{\det(G_1,G_2,G_4)}{\norm{G_1\times G_2}^{2}} - 2 \tau (0)  \frac{
   \scalprod{G_1 \times G_2}{G_1 \times G_3}
}{
  \norm{G_1\times G_2}^{2}}
\end{align*}
where we used that $\kappa \neq 0$ and thus $\norm{\Gamma'\times\Gamma''} \neq 0$ for a generic curve. It follows that if $\tau (0)=0 $, then 
\[
\det(G_1,G_2,G_4) = \norm{G_1\times G_2}^{2} \tau '= \norm{G_1}^6 \kappa^2 \tau ', 
\]
which is (critically for the argument) non-zero, because $\kappa \neq 0$ and $\tau'\neq 0$ when $\tau=0$ if $\M$ is generic. 
It follows that the solution set of $\mathfrak{C}(t,s)=0$ away from the zeros of $\tau$ is given by $h=0$ up to leading order. For points where $\tau$ is zero the solution set consists of $h=0$, i.e. the diagonal $s=t$, and $m=0$, i.e. the points where $s=-t$ up to leading order. We know thanks \eqref{eq:LimitIsB} that the limit $v$ of pairs $t,s=-t$ is a vector $\pm B$ which,  by Lemma~\ref{lem:binormal_cusp} is a cusp of $\mathcal{D}(\Gamma)$ if $\tau=0$. So the simultaneity set ends on the cusps of the inflection set. Figure~\ref{fig:simultaneity} shows this for the curve of Figure~\ref{fig:frenet}.
 \end{proof}

{

\section{Refining a mesh}
\label{app:refine}


On a coarse mesh, the piecewise-linear sets are only as fine as the triangles, and small curves can be missed altogether: a parabolic loop around a bump smaller than a triangle has no vertex inside it, so $K$ does not change sign along any edge, and the loop gets no segment, nor a starting point for Algorithm~\ref{alg:jet_blend}. On a mesh of long thin triangles, such as those of CAD models, the jets are poorly determined~\cite{CazalsPouget2005}.  So \textsc{BouquetPHT} can first refine it, either by splitting every triangle into four, as in Loop subdivision~\cite{Loop1987}, and moving the vertices onto the jet blend, or by isotropic remeshing~\cite{BotschKobbelt2004}. Both methods are implemented in CGAL~\cite{cgal:s-ssm2-26b,cgal:lty-pmp-26b}. 

The piecewise-linear sets of Algorithms~\ref{alg:mesh_inflection} and~\ref{alg:mesh_simultaneity} are computed from $N$ and $K$ at the vertices only, and have one segment per triangle they cross, so they follow the curves only as finely as the triangles allow, and small curves can be missed. For instance, a closed parabolic curve with no vertex inside it, such as one around a bump smaller than a triangle, gives no change of the sign of the Gaussian curvature $K$ along any edge. It then has no segment, and in Algorithm~\ref{alg:jet_blend} no starting point from which to trace it. \textsc{BouquetPHT} can therefore first refine the mesh $\M$ as loaded, by $s\in\{1,2,3\}$ levels, each with about four times as many triangles as the one before and edges about half as long, in one of the two ways described below. The refined mesh then replaces $\M$ and then the jets, and for Algorithm~\ref{alg:jet_blend} the jet blend, is fitted on it. 

\subparagraph{Midpoint scheme}
Each level splits every triangle into four. A new vertex is put at the midpoint of every edge, shared by the two triangles at that edge, and each triangle is replaced by the three triangles at its corners and the one between them. This is the split of Loop subdivision~\cite{Loop1987}; \textsc{BouquetPHT} computes it with CGAL~\cite{cgal:s-ssm2-26b}, leaving the geometry unchanged. The new vertices lie on the flat triangles of $\M$, so the splits alone refine the triangles but not the surface. Loop subdivision then moves every vertex to a fixed weighted average of its neighbours, so that the meshes converge to a smooth surface determined by $\M$ alone. The Midpoint scheme instead moves every vertex, old and new, onto the jet blend $\{F=0\}$, fitted once, on $\M$. It uses the Newton steps $x\gets x-F(x)\,\nabla F(x)/\norm{\nabla F(x)}^2$ of Algorithm~\ref{alg:jet_blend}, which are along $\nabla F$, at right angles to the level sets of $F$, so that $x$ reaches a nearby point of $\{F=0\}$. A vertex that would move by more than $\max_iR_i$, or leave the region where $F$ is defined, is left where it is, and \textsc{BouquetPHT} reports how many were. Before these moves, the four triangles are copies of their parent at half its size, so the refined mesh keeps the shapes of the triangles of $\M$, changed only by the moves. It also keeps the topology of $\M$, which need not be that of $\{F=0\}$. Midpoint scheme thus suits meshes whose triangles are already well shaped, and that the jet blend fits well.

\subparagraph{Isotropic meshing}
Some meshes, such as those exported from CAD models, have long thin triangles, and sharp edges where smooth pieces meet. The jet blend fits them poorly. Thin triangles leave the neighbours of a vertex spread unevenly around it, so its jet is poorly determined in some directions, and no jet follows a sharp edge, so the blend rounds it off. The Midpoint scheme would keep the thin triangles, and move the vertices onto this poor fit. Isotropic meshing instead remeshes $\M$ into triangles close to equilateral, all of about the same size, with the isotropic remeshing of Botsch and Kobbelt~\cite{BotschKobbelt2004} as implemented in CGAL~\cite{cgal:lty-pmp-26b}. With a target edge length $L=\ell/2^s$, which gives about as many triangles as $s$ levels of the Midpoint scheme, it repeats three times:
\begin{enumerate}
  \item split every edge longer than $\frac43L$ at its midpoint;
  \item collapse every edge shorter than $\frac45L$, unless this would make an edge longer than $\frac43L$;
  \item flip every edge whose flip brings the numbers of edges at its four vertices closer to $6$ ($4$ on the boundary);
  \item move every vertex towards the average of its neighbours, keeping only the part of the move in its tangent plane;
  \item move every vertex back onto $\M$, to the nearest point of the piece of $\M$, between sharp edges, that it lies in.
\end{enumerate}
The splits and collapses even out the lengths of the edges, the flips the numbers of edges at the vertices, and the moves the shapes of the triangles. Beforehand, the edges of $\M$ at which the normals of the two triangles differ by more than $45^\circ$ are marked as sharp. These and the edges of the boundary are constrained: they can be split or collapsed, but not flipped, and their vertices are not moved, so the sharp edges and the boundary are kept. Isotropic meshing fits no jet blend, all the vertices stay on $\M$, so it gives better-shaped triangles, not a smoother surface, and the jets are then fitted on these. 

\subsection{Runtime Evaluation}
Table~\ref{tab:eval-subdivision} gives the times of the two schemes of Appendix~\ref{app:refine}, with $a=3$, $d=2$ and $\sigma=3$ (as defined in Appendix~\ref{app:jetfit_implementations}), on the bumpy torus of \textsc{BouquetPHT}, CGAL's cow (see Figure~\ref{fig:cow-mesh}), and CGAL's spool, a CAD model with flat faces and sharp edges.
The Midpoint scheme splits the triangles in time linear in the result, fits the jet blend once, on the loaded mesh, and moves every vertex onto it, in $O(m_\sigma)$ time per vertex.
Isotropic meshing runs three iterations of CGAL's remeshing, each linear in the result but for the logarithmic cost of projecting its vertices onto the loaded mesh, with a tree of its triangles.
Isotropic meshing grows about fourfold per level, and the Midpoint scheme less at first, as the jet blend, fitted once, is a large part of its time; at $s=3$, Midpoint scheme takes 0.7 to 1.7\,s and Isotropic meshing 0.8 to 4.6\,s.
On the spool, the Midpoint scheme can move only about half of the vertices onto the jet blend, which fits the flat faces and sharp edges poorly; this is the case for which Isotropic meshing is meant.

\begin{figure}[htbp]
  \centering
    \fcolorbox{gray!60}{white}{%
    \includegraphics[width=0.31\linewidth]{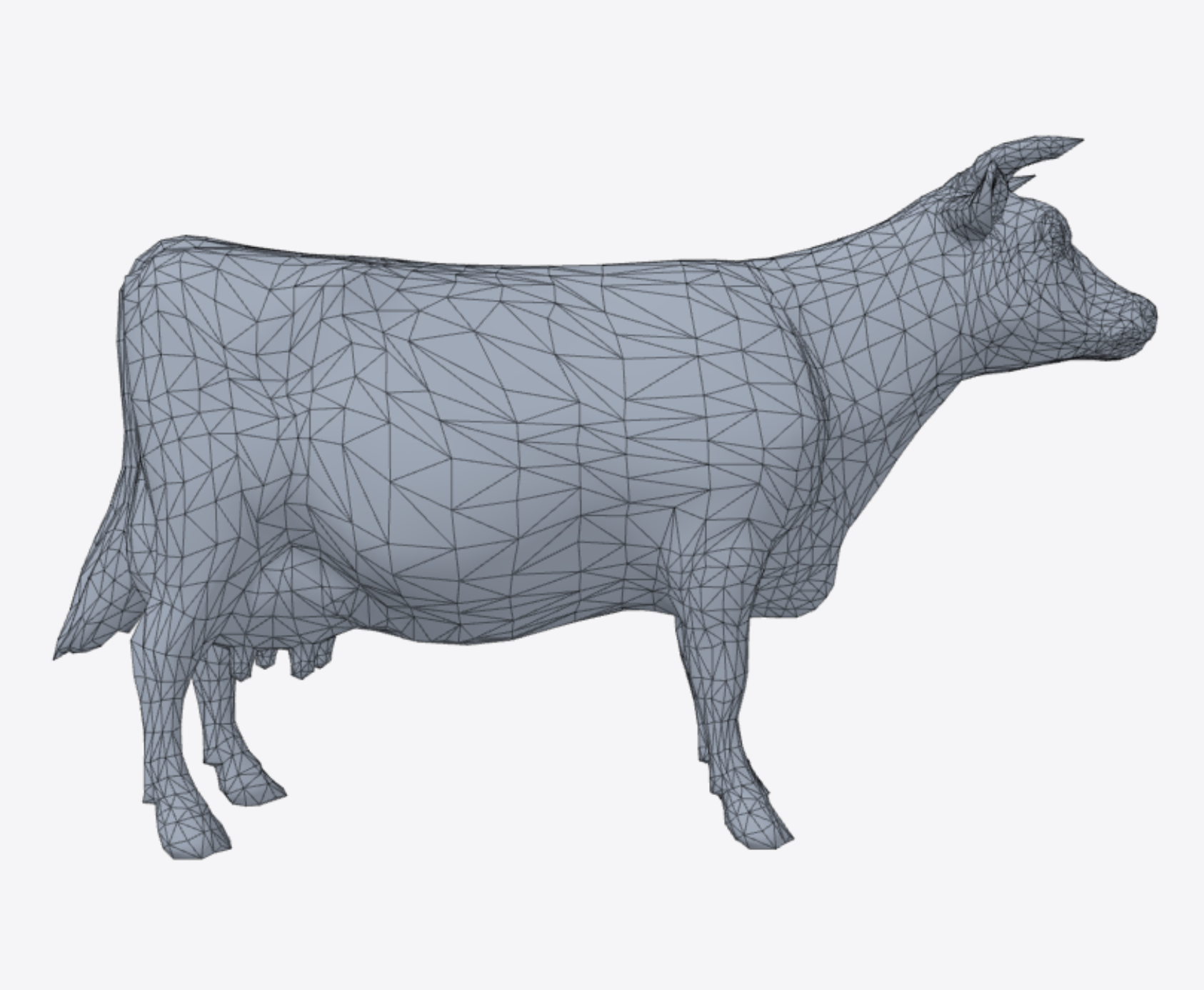}}
    \hfill
    \fcolorbox{gray!60}{white}{%
    \includegraphics[width=0.31\linewidth]{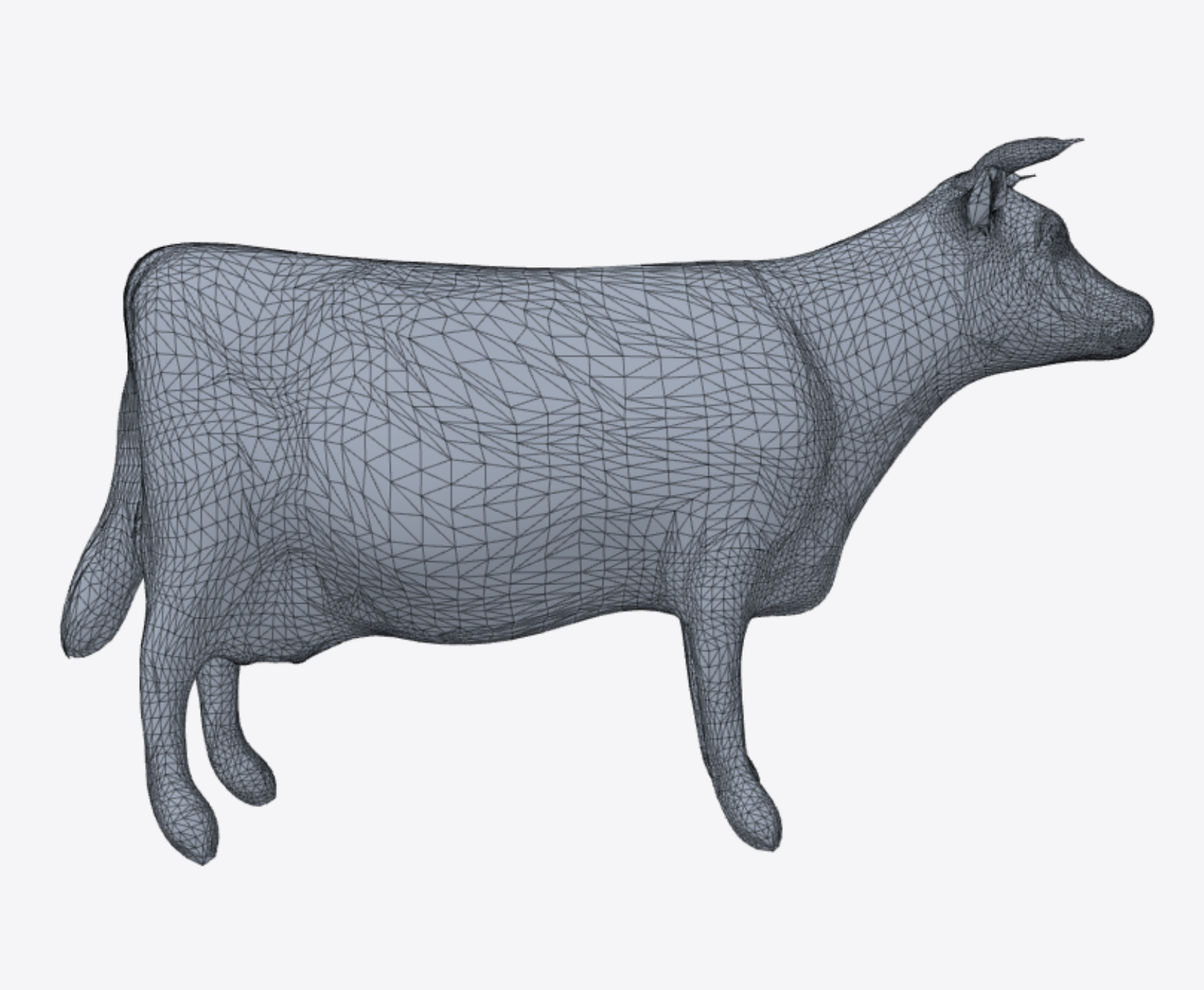}}
    \hfill
    \fcolorbox{gray!60}{white}{%
    \includegraphics[width=0.31\linewidth]{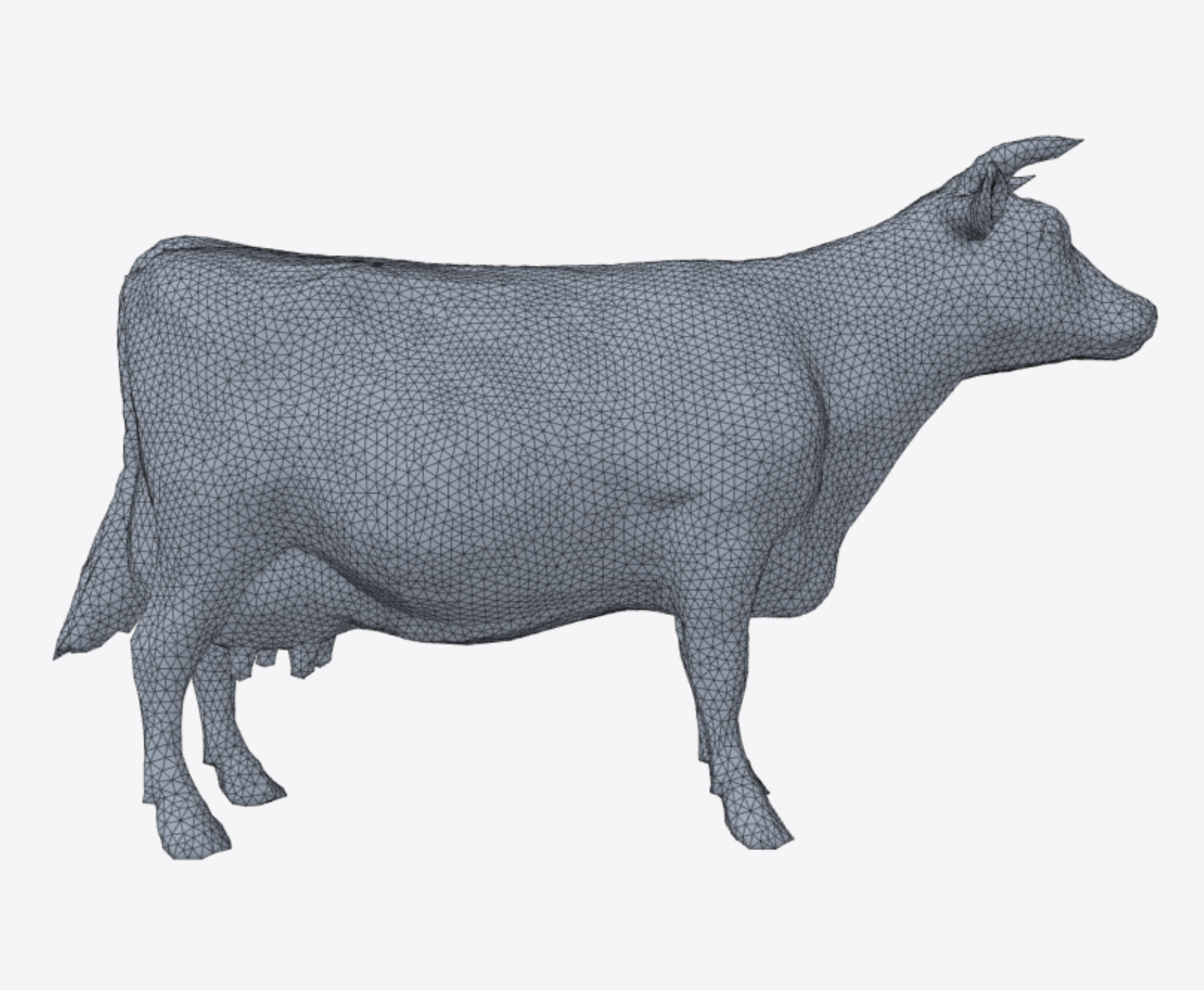}}
  \caption{The mesh of the cow from CGAL (left), along with the level-1 subdivisions of the Midpoint scheme (middle) and Isometric meshing (right).}
  \label{fig:cow-mesh}
\end{figure}

\begin{table}[htbp]
  \centering
  \small
  \setlength{\tabcolsep}{4pt}
  \begin{tabular}{@{}lrlrrrrrr@{}}
  \toprule
   & & & \multicolumn{2}{c}{$s=1$} & \multicolumn{2}{c}{$s=2$} & \multicolumn{2}{c}{$s=3$} \\
  \cmidrule(lr){4-5}\cmidrule(lr){6-7}\cmidrule(l){8-9}
  Mesh & triangles & scheme & time & triangles & time & triangles & time & triangles \\
  \midrule
  Bumpy torus & 4{,}096 & Midpoint & 0.088 & 16{,}384 & 0.22 & 65{,}536 & 0.74 & 262{,}144 \\
   &  & Isotropic & 0.12 & 16{,}922 & 0.55 & 69{,}116 & 2.6 & 287{,}016 \\
  \addlinespace
  Cow & 5{,}804 & Midpoint & 0.18 & 23{,}216 & 0.48 & 92{,}864 & 1.7 & 371{,}456 \\
   &  & Isotropic & 0.22 & 24{,}950 & 0.92 & 99{,}118 & 4.6 & 396{,}616 \\
  \addlinespace
  Spool & 1{,}294 & Midpoint & 0.074 & 5{,}176 & 0.23 & 20{,}704 & 0.87 & 82{,}816 \\
   &  & Isotropic & 0.054 & 5{,}758 & 0.19 & 23{,}352 & 0.78 & 92{,}536 \\
  \bottomrule
  \end{tabular}
  \caption{Running times, in seconds, of the two refinement schemes of Appendix~\ref{app:refine} for $s=1$, $2$ and $3$ levels, and the number of triangles they give.}
  \label{tab:eval-subdivision}
\end{table}
}


\section{Jet fitting implementations}
\label{app:jetfit_implementations}

\subparagraph{Normals and curvature by jet fitting}
At each vertex $p_i$, CGAL's jet fitting~\cite{CazalsPouget2005} fits a polynomial height function of degree $d\in\{2,3,4\}$ (default $2$) to the vertices within $a$ 
rings of $p_i$ (default $3$), that is, the vertices joined to $p_i$ by a path of at most $a$ edges, by least squares. Such a polynomial has $\frac{(d+1)(d+2)}{2}$ coefficients, so if there are fewer vertices than that within $a$ rings, $p_i$ is skipped and $N_i$ or $K_i$ is not assigned. Otherwise, with heights measured from the plane  that best fits these vertices, the graph of the polynomial is a smooth surface that approximates $\M$ near $p_i$. As a least squares fit, it need not pass through $p_i$; so the point $o_i$ above $p_i$ is the approximation of $p_i$ that CGAL gives. The Monge form of this surface at the point $o_i$ gives 
the principal directions $d_{1,i},d_{2,i}$ and curvatures $k_{1,i},k_{2,i}$, the unit normal $n_i$, oriented like the mean normal of the triangles at $p_i$, and the jet $J_i(X,Y)=\frac12(k_{1,i}X^2+k_{2,i}Y^2)+\cdots$ of degree $d$ over the tangent plane. Then $N_i=n_i$ and $K_i=k_{1,i}k_{2,i}$. 

\subparagraph{Bifurcation sets on an isosurface}
The sets above are those of piecewise-linear interpolations of $N$ and $K$: their segments are not joined into curves, and they are only as accurate as the estimated normals. If instead the surface is given implicitly, as $\M=\{F=0\}$ for a smooth $F:\R^3\to\R$ with $F<0$ inside and exact $\nabla F$ and $H_F$, both sets can be computed exactly. Then $N=\nabla F/\norm{\nabla F}$, and $K_F=\nabla F^{T}\operatorname{adj}(H_F)\,\nabla F/\|\nabla F\|^4$, see~\cite{Goldman2005}. 

The set with zero curvature is the one dimensional solution set to the equation two equations $F=K_F=0$ and its image under the Gauss maps is the inflection set.  
A pair $z=(p,q)\in\R^6$ has a common tangent plane exactly when
\begin{equation*}
  G(z)=\left(F(p),\ F(q),\ \scalprod{\nabla F(q)}{u},\ \scalprod{\nabla F(q)}{u'},\ \scalprod{p-q}{\nabla F(p)}\right)=0,
\end{equation*}
each component scaled by $1/\norm{\nabla F}$, where $(u,u')$ is an orthonormal basis of the plane normal to $\nabla F(p)$. These are five independent equations in the six unknowns $z$, and their solutions give the simultaneity set.
Both systems thus have one unknown more than equations, and their solutions {generically} form curves. Recall that Newton's method solves $n$ equations $G(z)=0$ in $n$ unknowns by the iteration $z\gets z-J(z)^{-1}G(z)$, with $J$ the Jacobian of $G$: each step solves the linearized equations $G(z)+J(z)\,\Delta z=0$, and near a solution where $J$ is invertible, the iteration converges quadratically. Here $J$ is an $n\times(n+1)$ matrix, and the linearized equations have a line of solutions $\Delta z$. Of these we take the shortest, $\Delta z=-J^+G(z)$, with $J^+=J^T(JJ^T)^{-1}$ the Moore--Penrose pseudo-inverse of $J$. This step is orthogonal to the null vector of $J$, so it moves $z$ straight towards the solution curve rather than along it, and the iteration still converges quadratically, to a point of the curve near the starting point~\cite{AllgowerGeorg2003}. For the parabolic curve, $z=x$ and $G=(F,K_F)$. 

{
The two sets of $\{F=0\}$ are computed numerically, starting from the piecewise-linear ones (Figure~\ref{fig:continuation}). Algorithms~\ref{alg:mesh_inflection} and~\ref{alg:mesh_simultaneity} are run on a mesh on $\{F=0\}$, with $N$ and $K_F$ at its vertices computed from $\nabla F$ and $H_F$ rather than estimated by jet fitting, and the ends of their segments are used only as starting points. Newton's method moves each of them onto the curve of solutions, the zero set of $(F,K_F)$ or of $G$. The points it finds lie on these curves up to the tolerance of Newton's method, which is the sense in which the sets are \emph{exact}. 

From each such point, the curve is followed in both directions by continuation~\cite{AllgowerGeorg2003}: a step of length $\ell$ along the tangent of the curve, the unit null vector of $J$ (the predictor), leaves the curve slightly where it bends, and Newton's method brings it back onto the curve (the corrector). This is repeated until the curve closes up, runs into a curve traced before, or cannot be continued, where Newton's method fails even with shorter steps or $J$ loses rank. Starting points on a curve traced before are skipped, so each curve is traced once. Every pair $(p,p)$ with $p\in\M$ also solves $G=0$: the diagonal $p=q$ is trivially part of the solution set, and since it is a surface, $J$ loses rank on it. A curve of pairs ends on the diagonal, where $p$ and $q$ meet, which is at a cusp of the inflection set; starting pairs with $\norm{p-q}<\ell$ are therefore dropped, and a curve of pairs is traced only until $p$ and $q$ come within $\ell$ of each other. The result is a set of polylines on $\M$, the parabolic curves and the curves of the pairs of contact points, whose vertices lie on the exact curves, about $\ell$ apart (Figure~\ref{fig:parabolic_newton}). Their normals $\pm\nabla F/\norm{\nabla F}$ give $\mathcal{D(M)}$ and $\mathcal{C(M)}$ as curves on $S^2$, joined up, unlike the segments of Algorithms~\ref{alg:mesh_inflection} and~\ref{alg:mesh_simultaneity}; Algorithm~\ref{alg:jet_blend} lists the steps.

\begin{figure}[htbp]
  \centering
  \includegraphics{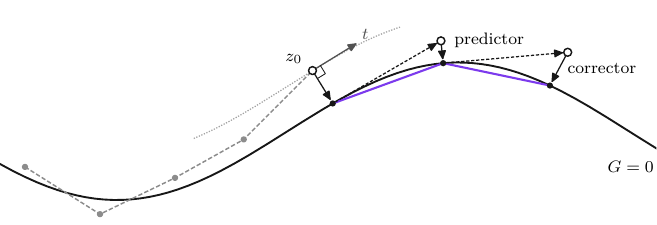}
  \caption{Newton's method and continuation, on a model in the plane: one equation $G(z)=0$ in two unknowns, whose solutions form a curve (black). An end $z_0$ of the piecewise-linear set (dashed) is moved onto the curve by Newton's method. Its step is orthogonal to the unit null vector $t$ of $J$, which is tangent to the level set of $G$ through $z_0$ (dotted), so it moves $z_0$ towards the curve rather than along it. From there the curve is followed by continuation: a step of length $\ell$ along $t$ (the predictor, dashed) leaves the curve where it bends, and Newton's method brings it back onto the curve (the corrector). The points found make up the traced curve (purple). Only the steps in one direction are drawn here.}
  \label{fig:continuation}
\end{figure}

\begin{figure}[htbp]
  \centering
  \includegraphics{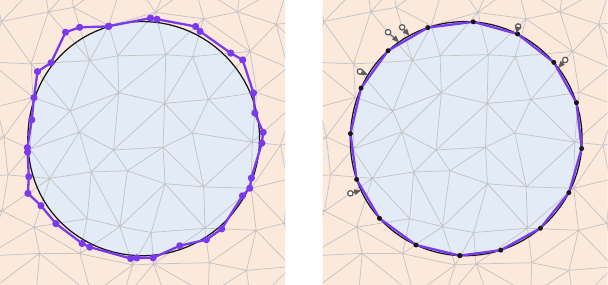}
  \caption{Part of the inflection computation on the surface of Figure~\ref{fig:fold}, given by an equation $F=0$, seen from above on the same mesh: the parabolic curve around the top of the right bump, with the exact curve (black), and $K>0$ shaded blue, $K<0$ orange. Left, before Newton's method: the segments of Algorithm~\ref{alg:mesh_inflection} (purple), with $K$ computed from the derivatives of $F$ at the vertices. Right, after: Newton's method moves each end of a segment onto the exact curve (grey arrows, drawn where the move is visible), and continuation from one of these points traces the curve until it closes up (purple, its points about $\ell$ apart).}
  \label{fig:parabolic_newton}
\end{figure}

}

\subparagraph{The jet blend} 
For a triangle mesh not given as an implicit surface, a smooth function $F$ with $\M\approx\{F=0\}$ is fitted through the mesh by blending the jets of the vertices. Each jet gives a local function $g_i$ that vanishes on its graph, and $F$ is their average, weighted by the partition of unity $w_i/\sum_jw_j$, as in~\cite{Ohtake2003}:
\begin{gather*}
  F(x)=\frac{\sum_i w_i(x)\,g_i(x)}{\sum_i w_i(x)},\qquad g_i(x)=Z-J_i(X,Y),\\
  w_i(x)=\max\left(0,\ 1-\frac{\norm{x-o_i}^2}{R_i^2}\right)^5,
\end{gather*}
{where the sums run over the vertices $p_i$ that the jet fitting did not skip. Recall that $o_i$ is the approximation of $p_i$ given by its fit, $d_{1,i},d_{2,i}$ and $n_i$ are the principal directions and the unit normal at $o_i$, and $J_i$ is the jet; $(X,Y,Z)$ are the coordinates of $x-o_i$ in the frame $(d_{1,i},d_{2,i},n_i)$. The weight $w_i$ is zero outside the ball of radius $R_i$ about $o_i$, where $R_i$ is $\sigma$ times the mean length of the edges at $p_i$, for a parameter $\sigma>0$ (default $3$); a larger $\sigma$ averages more jets at each point, which makes $F$ smoother but lets it follow the mesh less closely.}
Near a vertex, $F=0$ follows the jet of that vertex, so it keeps its curvature and, in degree 3 and 4, the derivatives of the curvature, on which the ends of the simultaneity set depend. The weights are polynomials in $\norm{x-o_i}^2$, and are $C^4$ where they vanish, so $F, \nabla F$ and the Hessian $H_F$ are smooth and computed in closed form. Far from the mesh only few small weights are left, and $F$ is left undefined there. Algorithm~\ref{alg:jet_blend} builds the jet blend (if the input is a mesh), moves the vertices of the mesh onto it, and computes the exact bifurcation sets as above.

\section{Equivalence of RPT and PHT via a parabolic lift}
\label{sec:paraboliclift}


\subparagraph{The lift and filtration equivalence}
\label{subsec:pl-filtrations}

The lift $\Phi(x)=(x,\|x\|^2)$ of $\mathbb{R}^d$ onto a paraboloid in $\mathbb{R}^{d+1}$ underlies the classical computation of a Delaunay triangulation as the projected lower convex hull of a lifted sample~\cite{Gallier2001, deBerg2008, Boissonnat_Yvinec_1998}.
The main relevant {property}
of that lift here is that a non-vertical hyperplane cuts the paraboloid in the lift of a sphere.
Concretely, for $p\in\mathbb{R}^d$,
\begin{equation}
\label{eq:pl-key}
 \bigl\langle \Phi(x),(-2p,1)\bigr\rangle
 =\|x\|^2-2\langle x,p\rangle
 =\|x-p\|^2-\|p\|^2 { = f_p(x) - \|p \|^2},
\end{equation}
so parallel hyperplanes with normal $(-2p,1)$ cut out the spheres centred at $p$, and their lower halfspaces cut out the corresponding closed balls; see Figure~\ref{fig:paraboloid}.

Write $\mathcal{M}^{\uparrow}=\Phi(\mathcal{M})$, and let $h_u(y)=\langle y,u\rangle$, $u\in S^d$, be the height functions defining its PHT~\cite{PL-TMB2014}.
{We now introduce some notation to rewrite~\eqref{eq:pl-key}, in particular we normalize~$(-2p,1)$,}
\begin{equation}
\label{eq:pl-center-data}
 \lambda_p=\sqrt{1+4\|p\|^2},\qquad
 u_p=\iota(p)=\frac{(-2p,1)}{\lambda_p},\qquad
 A_p(\beta)=\lambda_p\beta+\|p\|^2 .
\end{equation}
The map $\iota$ is a diffeomorphism from $\mathbb{R}^d$ onto the open upper hemisphere $S^d_+=\{(u_x,u_z)\in S^d:u_z>0\}$, with inverse $(u_x,u_z)\mapsto -u_x/(2u_z)$.

\begin{theorem}[Radial--directional correspondence]
\label{thm:pl-correspondence}
For every $p\in\mathbb{R}^d$,
\begin{equation}
\label{eq:pl-identity}
 f_p=A_p\circ h_{u_p}\circ\Phi .
\end{equation}
Consequently $\Phi$ maps $\{f_p\le a\}$ onto $\{h_{u_p}\le A_p^{-1}(a)\}$ for all $a$, compatibly with inclusions, and
\begin{equation}
\label{eq:pl-diagrams}
 \operatorname{Dgm}(f_p)=(A_p)_\#\operatorname{Dgm}(h_{u_p}),
\end{equation}
{where $(A_p)_\#$ indicates the affine coordinate transformation of both the birth and death coordinates by the map $A_p$.} 
\end{theorem}

\begin{proof}
{The equation~\eqref{eq:pl-identity} is a reformulation of~\eqref{eq:pl-key}.
In words equation~\eqref{eq:pl-identity} says that $f_p (x)$ equals $h_{u_p}\circ\Phi =\langle \Phi (x),u_p\rangle$ up to a rescaling and a shift. This means that up to this rescaling and a shift the sublevel sets on $\M$ induced by this function are the same (because the function is the same). Applying homology functor immediately gives~\eqref{eq:pl-diagrams}. We note that the diagrams are well defined for smooth manifolds $\M$ by $q$-tameness~\cite{PL-CDGO2016}.    } 
\end{proof}


We note for completeness that equatorial directions $(w,0)$ give the ordinary heights $\langle x,w\rangle$, and lower-hemisphere directions give radial \emph{superlevel} filtrations.

\subparagraph{Consequences of the equivalence}
\label{subsec:pl-vineyards}

{Let $\mathcal{D}_{\mathrm{rad}}= E(\M) \subset\mathbb{R}^d$ be the set of centres $p$ for which $f_p$ has a degenerate critical point, that is the focal set of $\M$, and $\mathcal{C}_{\mathrm{rad}}$ the set of centres for which two distinct critical points share a value, that is the symmetry set. We define $\mathcal{D}_{\mathrm{dir}}$ to be the inflection set and $,\mathcal{C}_{\mathrm{dir}}\subset S^d$ the simultaneity set.
With this notation, Theorem \ref{thm:pl-correspondence} has the following immediate consequence: 

\begin{corollary}
\label{cor:pl-bifurcations}
We have that
$\iota(\mathcal{D}_{\mathrm{rad}})=\mathcal{D}_{\mathrm{dir}}\cap S^d_+$ and
$\iota(\mathcal{C}_{\mathrm{rad}})=\mathcal{C}_{\mathrm{dir}}\cap S^d_+$.
The vineyard for the RPT based on a loop  $\gamma\colon S^1\to\mathbb{R}^d$ is the same as that of the PHT for directions $u_t=\iota(\gamma(t)): S^1 \to S^d$, up to the the affine coordinate transformation $A_{\gamma(t)}$, which acts on every time slice. In particular all topological properties of the vineyard is preserved under this transformation.  
\end{corollary}
}

\section{Calculation of the Symmetry Set}
\label{sec:symmAlg2d}

The Symmetry Set (SS) is the locus of centres of circles bitangent to a curve at two or more points. 
We follow the algorithm described in \cite{Bruce1985symmetry} for the computation of the symmetry set.
Consider sampled points $\mathcal{P}=\{p_1,p_2,\dots, p_k\}$ from $\M$ and corresponding tangents $\{t_1,t_2,\dots,t_k\}$ and normals $\{n_1, n_2,\dots, n_k\}$ at these points. 
Algorithm \ref{alg:symmetry_set} describes our implementation.

\subparagraph{Bitangency Condition} 
We identify potential bitangencies by detecting zero-crossings of the functions 
    $f_{\pm}(i, j) = (p_i - p_j) \cdot (t_i \pm t_j)$.
A sign change in $f_{\pm}$ between adjacent samples $p_j, p_{j+1}$ indicates a local bitangent condition.

\subparagraph{Intersection Calculation}
When a zero-crossing is detected, the centre $C$ is found by intersecting the normal lines $L_i = p_i + \lambda n_i$ and $L_j = p_j + \mu n_j$. We solve for $\lambda$ by projecting the  $(p_i-p_j)$ onto the combined normal vector:
\begin{equation*}
    \lambda = \frac{-(p_i - p_j) \cdot (n_i \pm n_j)}{\|n_i \pm n_j\|^2}
\end{equation*}
The candidate centre is $C = p_i + \lambda n_i$. We retain $C$ only if it satisfies the equidistance constraint $|\|C-p_i\| - \|C-p_j\|| < \epsilon_{rad}$, which ensures numerical stability against discretization artifacts.

\begin{algorithm}[t]
\caption{Discrete Symmetry Set Computation }
\label{alg:symmetry_set}
\DontPrintSemicolon
\KwIn{Sampled curve points $\mathcal{P} = \{p_1, \dots, p_k\}$ with tangents $\{t_1, \dots, t_k\}$ and normals $\{n_1, \dots, n_k\}$. Thresholds $\epsilon_{chord}, \epsilon_{rad}$.}
\KwOut{List of Symmetry Set centres $\mathcal{S}$}

$\mathcal{S} \gets \emptyset$\;
\For{$i \gets 1$ \textbf{to} $k$}{
    $v_{prev}^{\pm} \gets \text{NaN}$\;
    \For{$j \gets i+1$ \textbf{to} $k$}{
        $\Delta p \gets p_i - p_j$\;
        \lIf{$\|\Delta p\|^2 < \epsilon_{chord}$}{\textbf{continue}}

        \tcp{Check tangent condition: $\Delta p \cdot (t_i \pm t_j) = 0$}
        \If{$|{t_i \cdot t_j}| < 1 - \epsilon$}{ 
            $v_{curr}^{\pm} \gets \Delta p \cdot (t_i \pm t_j)$\;
            \If{$v_{prev}^{\pm} \cdot v_{curr}^{\pm} < 0$}{
                \tcp{Sign change detected: Normals approx intersect}
                $C \gets \text{ComputeIntersection}(p_i, n_i, p_j, n_j)$\;
                $r_i \gets \|C - p_i\|, \quad r_j \gets \|C - p_j\|$\;
                \If{$|r_i - r_j| < r_i \cdot \epsilon_{rad}$}{
                    $\mathcal{S} \gets \mathcal{S} \cup \{C\}$\;
                }
            }
            $v_{prev}^{\pm} \gets v_{curr}^{\pm}$\;
        }
    }
}
\Return{$\mathcal{S}$}
\end{algorithm}

\section{Vineyard Computation}
\label{sec:vineyardComputation}


The vineyard $\mathcal{V}$ is constructed by stack-wise concatenation of persistence diagrams generated from a parameterized family of distance functions. Methods have been proposed by e.g. \cite{tamalrevisit} to compute vineyards effectively, but an elementary approach suffices here.{\footnote{Each diagram is computed from scratch, independently of the others, so the diagrams of different $t$ are computed in parallel; this is fast enough, see the running times in Appendix~\ref{sec:vine_comp}.}

Both tools sample the loop at $m$ parameters $t\in S^1$ and compute one diagram for each. In \textsc{Bouquet2D}, the loop of centres $\gamma$ is a circle of user-defined centre and radius, or a spline drawn by the user~\cite{deBoor1978}. In \textsc{BouquetPHT}, the loop of directions $v$ is a closed spline through handles on $S^2$, projected onto the sphere.
}

\subparagraph{Persistence}
{
For a given parameter of the observation loop, we compute the extended persistence~\cite{CohenSteiner2008} of the lower-star filtration of the squared distance function for the RPT on the closed polylines through the points of the curves in \textsc{Bouquet2D}. Similarly for the PHT, we compute that of the height function on the curves and surface meshes in \textsc{BouquetPHT}, or any simplicial complex for that matter for that parameter. It is computed with the simplex tree~\cite{BoissonnatMaria2014} of GUDHI and its extended persistence~\cite{gudhi:FilteredComplexes}: the complex is coned off, with the ascending values of the filtration on the complex and descending ones on the cone, and the persistent cohomology of this single filtration, which GUDHI computes with the compressed annotation matrix~\cite{BoissonnatDeyMaria2013,gudhi:PersistentCohomology}, gives the ordinary, relative and extended pairs. The coned complex is built once, and for each parameter of the observation loop only its filtration values change.
}

\subparagraph{Vine Tracking}
{
Both tools collect the ordinary, relative and extended pairs of the $m$ diagrams as points $(t, \text{birth}, \text{death})$ of the vineyard, along $\gamma$ for the RPT or along $v$ for the PHT. These points form the vines.}
By visualising these vines, the user can observe the \textit{braiding} of topological features, in accordance with \cite{Arya2024,chambers2025braidingvineyards}.  We note that the actual computation of the vines in an algebraic sense is a bit more complex, see i.e.~\cite{turner2026representingvineyardmodules}, but away from singularities the evolution of our vines is clear.


    
    



\section{Evaluation}
\label{app:evaluation}

{
We measure how the running time of each algorithm grows with the size of its input, and how far the sets of the approximate methods are from the exact ones. All times are from a laptop with an Intel Core i7-13850HX processor and 32 GB of memory under Ubuntu~24.04, pinned to the processor's 8 performance cores (16 threads). 

The code is deterministic, so each time is the shortest of 5 runs (3 for the largest inputs), the run least disturbed by the rest of the machine. Only the Newton refinement of the starting points and the vineyard computation run in parallel, and everything else is a single core process. 

\subsection{Curves}

\subparagraph{Complexity}
Let $n$ be the number of points through which the spline passes (control points). Setting up the spline takes $\Theta(n)$ time, and as its pieces cover equal intervals of $t$, which is the parameter for the curve $\Gamma$, finding the piece that contains a given $t$ takes $O(1)$ time. Algorithm~\ref{alg:curve_inflection} evaluates $\Gamma'$ and $\Gamma''$ at $k$ samples in the whole curve, which makes running time for this algorithm $\Theta(n+k)$.

With given grid size $m$, Algorithm~\ref{alg:curve_simultaneity} evaluates $\mathfrak{F}$ at the $m(m+1)/2$ points of the grid on one side of the diagonal and visits as many cells, in $\Theta(m^2)$ time. Its other steps take time proportional to the number $c$ of cells that the zero set crosses, with at most 10 Newton steps per pair and one bisection of $\mathfrak{F}(t,t)$ to close each end of a path on the diagonal $\Delta$ at a zero of the torsion. So in total, it takes $\Theta(n+m^2+c)$ time, where $c=O(Lm)$ for a zero set of length $L$ on the torus of solutions. 
In both, the resolution is set by $k$ and $m$, by default $8192$ and $1024$, and not by the number of control points.

\subparagraph{Runtime}
Table~\ref{tab:eval-curves} gives the times of the curve presets of \textsc{BouquetPHT} at the defaults of $k=8192$ samples and $m\times m$ grid with $m=1024$, and Figure~\ref{fig:eval-curves2} how they grow with $k$ and $m$. The inflection set takes 14 to 16\,ms for every curve, and grows linearly with $k$. 
The simultaneity set takes 0.04 to 0.2s for most curves, and when $m$ doubles, its running time grows 
with $m$, in a range from 1.3 to 2.0 (from $m=128$ to $256$) to 2.9 to 3.5 (from $2048$ to $4096$), but stays below 4.
Each of the $m^2/2$ values of $\mathfrak{F}$ on the grid is one determinant of precomputed vectors, and most of the time goes to the cells that the zero set crosses, whose number grows linearly with $m$, and to the Newton steps on their points. For splines through $n=32$ to $8192$ points of the trefoil, both times vary by less than 7\%.


\begin{table}[htbp]
  \centering
  \small
  \begin{tabular}{@{}lrrrrrr@{}}
  \toprule
   & & & \multicolumn{1}{c}{Inflection set} & \multicolumn{3}{c}{Simultaneity set} \\
  \cmidrule(lr){4-4}\cmidrule(l){5-7}
  Curve & $n$ & $\lambda$ & time (ms) & time (ms) & segments & curves \\
  \midrule
  Meridian loop & 12 & -- & 14 & 42 & 0 & 0 \\
  Trefoil & 240 & -- & 15 & 144 & 3{,}157 & 3 \\
  Figure-eight knot & 240 & -- & 15 & 182 & 4{,}612 & 5 \\
  Ellipse (lifted) & 240 & 0.25 & 16 & 85 & 2{,}056 & 4 \\
  Deformed ellipse (lifted) & 27 & 0.2 & 16 & 178 & 4{,}839 & 10 \\
  \bottomrule
  \end{tabular}
  \caption{The curve presets of \textsc{BouquetPHT} at the defaults, $k=8192$ and $m=1024$: the number $n$ of points of the spline, $\lambda$ for the plane curves, lifted to the paraboloid, the running times, and the segments and curves of the simultaneity set; the inflection set always has $k$ segments. The meridian loop has no simultaneity set.}
  \label{tab:eval-curves}
\end{table}

\begin{figure}[htbp]
  \centering
  \includegraphics{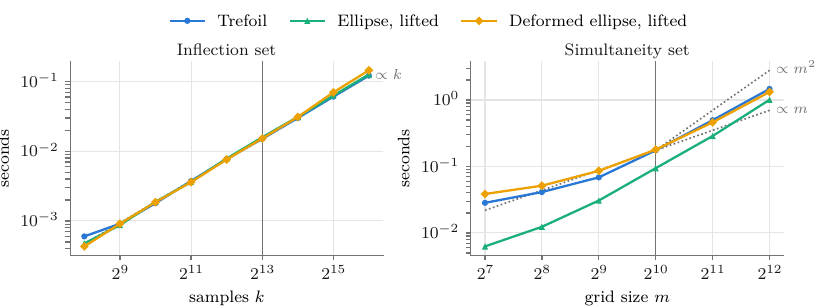}
  \caption{Running times of the curve sets against their resolution, for three of the curves of Table~\ref{tab:eval-curves}. Left: the inflection set against the number $k$ of samples. Right: the simultaneity set against the grid size $m$. Dotted: proportional to $k$, $m$ and $m^2$, through the trefoil's time at the defaults (thin vertical lines).}
  \label{fig:eval-curves2}
\end{figure}

\subparagraph{Accuracy}
For a curve given by points, \textsc{BouquetPHT} computes the sets of the spline through them, so their error is that of the spline. To measure it, we sample the trefoil $1.3(\sin t+2\sin2t,\,\cos t-2\cos2t,\,-\sin3t)$ and the ellipse $(4\cos t,\,2.5\sin t)$, lifted with $\lambda=1/4$, at $n$ equally spaced parameters, and compare the sets of the spline through the samples with those of the formula, computed at $k=65536$ and $m=4096$: for every vertex of the spline's sets, we take its angle on $S^2$ to the nearest point of the formula's set, $\pm v$ alike (Figure~\ref{fig:eval-curves-error}). The median angle falls as about $n^{-3}$ for the inflection set, and as $n^{-4}$ for the simultaneity set of the trefoil until it levels off near $10^{-8}$ degrees. The largest angle falls as $n^{-2}$; it is reached mostly next to the cusps of the inflection set, where the simultaneity curves end, and as it depends on how the samples fall near them, it varies more from one $n$ to the next.
With 256 points, about as many as the 240 of the presets, the largest angle is below $0.01^\circ$, and the median below $10^{-4}$ degrees. 

\begin{figure}[htbp]
  \centering
  \includegraphics{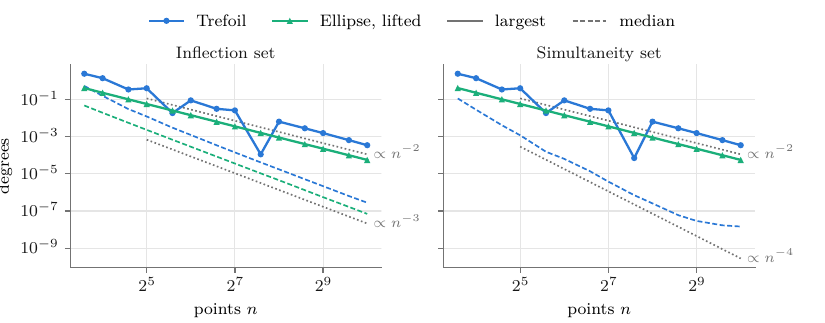}
  \caption{The sets of the spline through $n$ equally spaced points of a curve, against those of the curve's formula: the largest and the median angle on $\Sphere^2$ from a vertex of the spline's sets to the formula's. The lifted ellipse's simultaneity set lies on its axes of symmetry, which the spline through symmetric samples keeps, so its median is at the level of rounding and not drawn. Dotted: powers of $n$, for comparison.}
  \label{fig:eval-curves-error}
\end{figure}

\subsection{Surfaces}

\subparagraph{Complexity}
Let $\M$ be a surface with total complexity (faces, edges, and vertices) $n$.
Jet fitting fits, at every vertex, a polynomial of degree $d$, with $c_d=(d+1)(d+2)/2$ coefficients, to the $m_a$ vertices of its $a$ rings by least squares, in $O(m_a c_d^2)$ time. So, it takes $\Theta(n)$ time for fixed $a$ and $d$, with a substantial constant. Algorithm~\ref{alg:mesh_inflection} visits every triangle once, so it takes $\Theta(n)$ time. 

Algorithm~\ref{alg:mesh_simultaneity} builds the $4n$ image triangles in $\Theta(n)$ time and finds their crossings with CGAL, which intersects the bounding boxes of the triangles, in $O(n\log^3n+B)$ time for $B$ overlapping pairs of boxes~\cite{ZomorodianEdelsbrunner2002}, then decides, with exact predicates, whether the two triangles of each such pair actually cross. For the exact sets, $N$ and $K_F$ at a vertex come from one evaluation of $F$ and its derivatives. For a formula, an evaluation takes $O(1)$ time, so all the vertices take $\Theta(n)$ time. Algorithms~\ref{alg:mesh_inflection} and~\ref{alg:mesh_simultaneity}, run on these values, then give the starting points. Newton's method moves each starting point onto a curve in a bounded number of steps. Continuation then traces the curves point by point: each new point takes one correction by Newton's method, again of a bounded number of steps, and one check of whether the curve has reached a curve traced before, or its own start. The points traced so far are stored by grid cell, in a balanced tree, so this check takes $O(\log P)$ time for $P$ points. These points are about $\ell$ apart along curves of fixed length, and $\ell\propto n^{-1/2}$, so $P=\Theta(\sqrt n)$ and the continuation takes $O(\sqrt n\log n)$ time. Most of the time of the exact sets thus goes to computing their starting points, which takes at least linear time. 

The jet blend first fits the jets, in $\Theta(n)$ time. At any point, only the weights of the jets whose balls contain it are nonzero; let $m_\sigma$ be their number. An evaluation of $F$ sums over the jets registered in one cell of a grid, so it takes $O(m_\sigma)$ time instead of $O(1)$. Two more steps evaluate $F$, or its weights, at every vertex, and so take $\Theta(nm_\sigma)$ time each: the total weight at the origin of every jet, which decides where $F$ is defined, and the projection of the vertices onto $\{F=0\}$ by Newton's method.
So all three methods take time close to linear in $n$, and they differ in their constants, which we measure next.

\subparagraph{Runtime}
We use two of the implicit surfaces of \textsc{BouquetPHT}, $\{F=0\}$ for
\begin{align*}
  \text{Three Blobs:}\quad F(x)&=\tfrac12-e^{-\|x-c_1\|^2}-e^{-\|x-c_2\|^2/0.81}-0.9\,e^{-\|x-c_3\|^2/0.64},\\
  \text{Double Torus:}\quad F(x,y,z)&=(x^4-x^2+y^2)^2+z^2-(0.03+0.008x+0.004y),
\end{align*}
with $c_1=(1.125,0,0)$, $c_2=(-0.9,0.54,0.18)$ and $c_3=(0.09,-1.125,0.36)$.
Three Blobs is a generic surface of genus 0, and the Double Torus a thin tube of genus 2 around a figure eight, with small parabolic loops.
Both are meshed with CGAL's Mesh\_3~\cite{cgal:rty-m3-26b} at levels 3 to 8, each level halving the size of the triangles; \textsc{BouquetPHT} offers levels 3 to 6.
Figure~\ref{fig:eval-surfaces2} and Table~\ref{tab:eval-surfaces} give the times of the three methods, with $a=3$, $d=2$ and $\sigma=3$.
All grow about linearly with the number of triangles, as the analysis predicts: on Three Blobs, from 964 to 803{,}554 triangles, the slopes of the times against the number of triangles, on logarithmic scales, are between 1.01 and 1.11.
The exact sets are the fastest, as they need no fitting; on Three Blobs, they are 3 to 7 times faster than jet fitting for the inflection set, and 1.6 to 4 times for the simultaneity set.
Fitting the jets takes most of the time of both jet methods (dotted in Figure~\ref{fig:eval-surfaces2}): on Three Blobs, 75 to 99\% of that of jet fitting for the inflection set, and 64 to 79\% for the simultaneity set.
Building the blend on these jets adds 3 to 19\%, and moving the vertices onto it 5 to 16\%; with its costlier evaluations of $F$, the jet blend takes 13 to 78\% longer than jet fitting.
On the Double Torus, the simultaneity sets of the jet methods are much larger than the exact one (Table~\ref{tab:eval-errors}), and slower to find: the jet blend of the thin tube has many small curves of pairs, which its continuation traces, and the piecewise-linear set of jet fitting many spurious crossings, with 236{,}789 segments at level 7, more than the 100{,}000 that the server returns. 

\begin{figure}[htbp]
  \centering
  \includegraphics{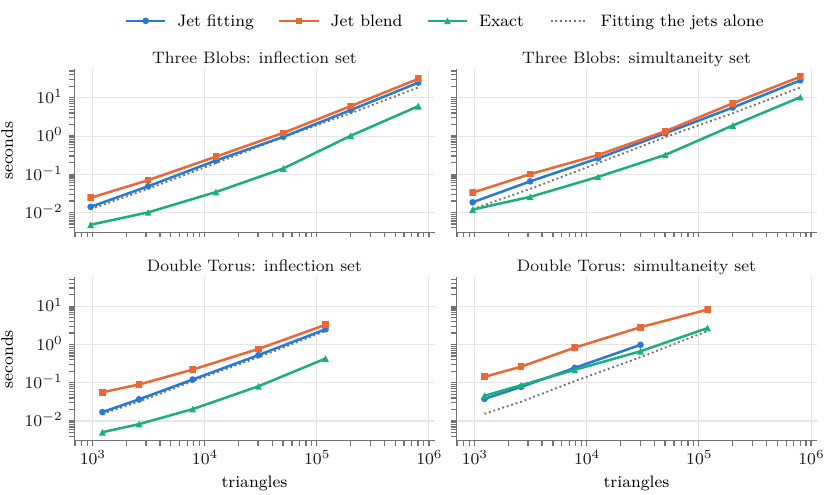}
  \caption{Running times of the three methods for surfaces against the number of triangles, on Three Blobs and the Double Torus meshed at levels 3 to 8 (Table~\ref{tab:eval-surfaces}). Dotted: fitting the jets alone, with which both jet methods start. The simultaneity set of jet fitting is missing for the Double Torus at level 7 since it has more segments than the server returns.}
  \label{fig:eval-surfaces2}
\end{figure}

\begin{table}[htbp]
  \centering
  \footnotesize
  \setlength{\tabcolsep}{4pt}
  \begin{tabular}{@{}lrr@{\hspace{8pt}}rrr@{\hspace{8pt}}rrr@{\hspace{8pt}}rr@{}}
  \toprule
   & & & \multicolumn{3}{c}{Jet fitting} & \multicolumn{3}{c}{Jet blend} & \multicolumn{2}{c}{Exact} \\
  \cmidrule(lr){4-6}\cmidrule(lr){7-9}\cmidrule(l){10-11}
  Surface & level & triangles & fit & $\mathcal{D}$ & $\mathcal{C}$ & fit & $\mathcal{D}$ & $\mathcal{C}$ & $\mathcal{D}$ & $\mathcal{C}$ \\
  \midrule
  \multirow{6}{*}{Three Blobs} & 3 & 964 & 0.012 & 0.014 & 0.019 & 0.016 & 0.024 & 0.033 & 0.0048 & 0.012 \\
   & 4 & 3{,}138 & 0.042 & 0.049 & 0.065 & 0.052 & 0.070 & 0.10 & 0.010 & 0.026 \\
   & 5 & 12{,}626 & 0.20 & 0.23 & 0.26 & 0.24 & 0.29 & 0.32 & 0.034 & 0.086 \\
   & 6 & 50{,}308 & 0.94 & 0.95 & 1.2 & 1.0 & 1.2 & 1.3 & 0.14 & 0.32 \\
   & 7 & 200{,}648 & 3.9 & 4.8 & 5.6 & 4.6 & 6.1 & 7.2 & 1.0 & 1.9 \\
   & 8 & 803{,}554 & 19 & 25 & 29 & 23 & 31 & 36 & 6.0 & 10 \\
  \addlinespace
  \multirow{5}{*}{Double Torus} & 3 & 1{,}228 & 0.015 & 0.017 & 0.038 & 0.020 & 0.056 & 0.14 & 0.0051 & 0.046 \\
   & 4 & 2{,}606 & 0.032 & 0.037 & 0.078 & 0.042 & 0.090 & 0.26 & 0.0083 & 0.086 \\
   & 5 & 7{,}830 & 0.11 & 0.12 & 0.25 & 0.13 & 0.22 & 0.83 & 0.020 & 0.22 \\
   & 6 & 30{,}184 & 0.46 & 0.53 & 0.98 & 0.54 & 0.77 & 2.8 & 0.081 & 0.67 \\
   & 7 & 119{,}668 & 2.2 & 2.5 & {--}\rlap{\textsuperscript{*}} & 2.4 & 3.3 & 8.2 & 0.43 & 2.7 \\
  \bottomrule
  \end{tabular}
  \caption{Running times, in seconds, of the inflection set $\mathcal{D}$ and the simultaneity set $\mathcal{C}$, from the mesh to the set, and of the fitting with which the jet methods start: the jets, with the normals and curvature they give, for jet fitting; the jets, the blend and the vertices moved onto it, for the jet blend. ${}^*$:~more than the 100{,}000 segments that the server returns.}
  \label{tab:eval-surfaces}
\end{table}

\subparagraph{Accuracy}
{
We run jet fitting and the jet blend of degree $d=2,3$ and $4$, on the level-5 subdivided mesh of each surface, and compare their sets with the exact sets at level 6. The exact sets are traced on $\{F=0\}$ itself, from starting points on the finer level-6 mesh. Each jet method runs once on the mesh as it is and once with Gaussian noise. To compare the two sets, we consider the inflection sets of both and we place points along these curves on $S^2$, at most $0.25^\circ$ apart, we take care to look at both antipodal points in the inflection set. We do the same for the simultaneity set. For every point of either bifurcation set obtained by jet fitting or blending we take the angle to the nearest point of the ground truth computed using the level-6 mesh. We call the 95th percentile of all these angles the \emph{error}. Table~\ref{tab:eval-errors} gives the error of the inflection set and of the simultaneity set, and the number of separate pieces of the simultaneity set. 
Even two samplings of the same curve have an error of about $0.12^\circ$, since a point of one can be up to half the spacing, $0.125^\circ$, from the nearest point of the other. So the error cannot show differences much smaller than $0.12^\circ$.
On Three Blobs, the row \emph{Exact}, which compares the exact sets at level 5 and 6 of the mesh, has errors of just this size, $0.12^\circ$ and $0.11^\circ$. On the clean mesh of the Three Blobs, the jet blend of degree 3 or 4 has the same errors as that of the exact ones. Jet fitting finds the inflection set almost as well at degree 3 or 4, but its simultaneity set breaks into about 500 pieces, some of them spurious (mostly near the inflection set), with an error of $8.4^\circ$. The higher degree jet approximations are more sensitive to noise. The jet blend of degree 2 keeps both errors below $2^\circ$, with 24 pieces.
At degrees 3 and 4, the jets start to fit the noise, and the errors of the jet blend grow to as much as $11^\circ$. Their inflection sets have spurious pieces, with errors of 22 to $45^\circ$, and their simultaneity sets have more than a thousand pieces (again near the inflection set), against 28 for the exact set. Even the exact inflection set at level 5 misses about 6\% of the one at level 6, as the small loops of this surface need the finer mesh.
}

\begin{table}[htbp]
  \centering
  \footnotesize
  \setlength{\tabcolsep}{3pt}
  \begin{tabular}{@{}l@{\hspace{6pt}}rrr@{\hspace{8pt}}rrr@{\hspace{10pt}}rrr@{\hspace{8pt}}rrr@{}}
  \toprule
   & \multicolumn{6}{c}{Three Blobs (12{,}626 triangles)} & \multicolumn{6}{c}{Double Torus (7{,}830 triangles)} \\
  \cmidrule(lr){2-7}\cmidrule(l){8-13}
   & \multicolumn{3}{c}{clean} & \multicolumn{3}{c}{noise $0.05\,\ell$} & \multicolumn{3}{c}{clean} & \multicolumn{3}{c}{noise $0.05\,\ell$} \\
  \cmidrule(lr){2-4}\cmidrule(lr){5-7}\cmidrule(lr){8-10}\cmidrule(l){11-13}
  Method & $\mathcal{D}$ & $\mathcal{C}$ & pieces & $\mathcal{D}$ & $\mathcal{C}$ & pieces & $\mathcal{D}$ & $\mathcal{C}$ & pieces & $\mathcal{D}$ & $\mathcal{C}$ & pieces \\
  \midrule
  Exact & 0.12 & 0.11 & 4 & 0.12 & 0.11 & 4 & 1.55 & 0.12 & 29 & 1.55 & 0.12 & 29 \\
  \addlinespace
  Jet blend, $d=2$ & 0.24 & 0.11 & 4 & 1.27 & 1.90 & 24 & 33.65 & 3.59 & 1{,}470 & 36.35 & 3.67 & 1{,}317 \\
  Jet blend, $d=3$ & 0.12 & 0.11 & 4 & 5.50 & 8.31 & 53 & 32.02 & 2.79 & 1{,}089 & 41.77 & 3.48 & 1{,}350 \\
  Jet blend, $d=4$ & 0.12 & 0.11 & 4 & 9.24 & 10.84 & 131 & 33.35 & 2.11 & 1{,}180 & 44.60 & 3.84 & 2{,}184 \\
  \addlinespace
  Jet fitting, $d=2$ & 1.08 & 0.90 & 409 & 1.22 & 7.68 & 522 & 22.07 & 3.42 & 3{,}317 & 26.82 & 3.36 & 3{,}661 \\
  Jet fitting, $d=3$ & 0.17 & 8.37 & 498 & 1.39 & 11.18 & 803 & 28.15 & 2.57 & 5{,}828 & 30.39 & 3.06 & 6{,}499 \\
  Jet fitting, $d=4$ & 0.14 & 8.41 & 505 & 8.42 & 11.79 & 796 & 39.95 & 2.77 & 6{,}186 & 40.04 & 3.37 & 6{,}723 \\
  \bottomrule
  \end{tabular}
  \caption{The estimated sets at level 5 against the exact sets at level 6: the 95th percentile, in degrees, of the angles on $\Sphere^2$ between them, for the inflection set $\mathcal{D}$ and the simultaneity set $\mathcal{C}$, and the number of pieces of $\mathcal{C}$; the exact sets at level 6 have 4 and 28. Noise: Gaussian, of standard deviation $0.05\,\ell$ in each coordinate of each vertex. The row \emph{Exact} compares the exact sets at level 5 with those at level 6.}
  \label{tab:eval-errors}
\end{table}

\subsection{Vineyard Computation Runtime Analysis}
\label{sec:vine_comp}
Vineyards are computed in the same way for curves and surfaces, by creating a complex using the closed polyline through the points of a curve, with $N=2n$ simplices for $n$ points, or the mesh of a closed surface, with $N\approx6n$ simplices for $n$ vertices. 
For each of the $Q$ observation points along the loop, which are centres or directions, it computes the extended persistence~\cite{CohenSteiner2008} of the function, distances or heights, given at the vertices. As mentioned in the persistence paragraph in Appendix~\ref{sec:vineyardComputation}, the coned complex of the extended filtration, with about $2N$ simplices, is built once, as a simplex tree~\cite{BoissonnatMaria2014} of GUDHI~\cite{gudhi:FilteredComplexes}, in $O(N\log N)$ time. Each persistence diagram then takes $\Theta(n)$ time for the values at the vertices, $\Theta(N)$ to give every simplex of the coned complex its filtration value and make the filtration monotone, $\Theta(N\log N)$ to sort the simplices, and the time of the persistent cohomology, which GUDHI~\cite{gudhi:PersistentCohomology} computes with the compressed annotation matrix~\cite{BoissonnatDeyMaria2013}; that time is superlinear in $N$ in the worst case, but close to linear on these complexes, as we see next.
The persistence diagrams do not depend on each other, so $W$ threads compute them in parallel, each on its own copy of the coned complex. The other steps run on a single thread, namely reading the request, building the coned complex, and writing the diagrams into the response. So with $W$ threads on $W$ cores, a vineyard takes about $Q/W$ times the time of one persistence diagram, plus the time of these other steps.

\subparagraph{Runtimes}
Figure~\ref{fig:eval-vineyard} gives the times of vineyards of 64 observation points, the default of \textsc{BouquetPHT}, on 16 threads: for the closed polylines through $n=256$ to $65{,}536$ points of the trefoil, with the PHT, and of the ellipse, with the radial transform, and for Three Blobs at levels 3 to 7, with both. They grow close to linearly with the number of simplices, with slopes of 1.04 for the curves, up to 0.84\,s for 131{,}072 simplices, and 1.19 for Three Blobs, up to 6.6\,s for 601{,}946 simplices. The PHT and the radial transform take the same time, within 9\%, as they differ only in the values at the vertices. 
For a fixed complex, the time grows linearly with the number of observation points. On 16 threads, the time of a vineyard is about 8\,ms plus 0.29\,ms per diagram for the trefoil through 4{,}096 points, and about 48\,ms plus 2.4\,ms per diagram for Three Blobs at level 5. With 16 threads instead of one, a vineyard is 5 to 6 times faster.

\begin{figure}[htbp]
  \centering
  \includegraphics{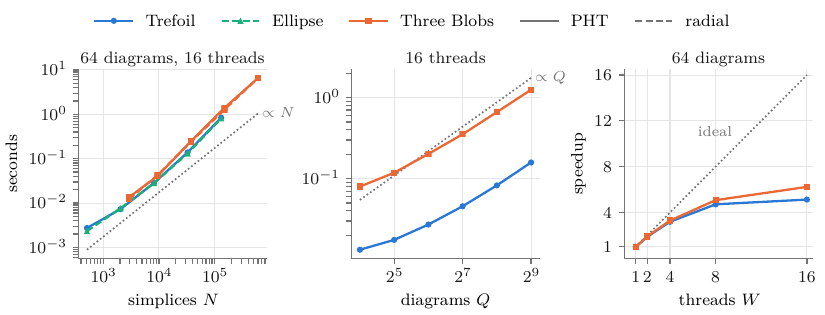}
  \caption{Running times of vineyards. Left: against the number of simplices of the complex, with 64 persistence diagrams on 16 threads, for closed polylines through points of the trefoil (PHT) and of the ellipse (radial), and for Three Blobs at levels 3 to 7 (PHT, solid; radial, dashed). Middle: against the number $Q$ of persistence diagrams, on 16 threads, for the trefoil through 4{,}096 points and Three Blobs at level 5. Right: the speedup over one thread, with 64 persistence diagrams, for the trefoil through 16{,}384 points and Three Blobs at level 5. The directions lie on a circle of latitude $30^\circ$, and the centres on a circle about the origin. Dotted: proportional to $N$ and to $Q$, and the ideal speedup.}
  \label{fig:eval-vineyard}
\end{figure}

}

\section{Pseudocode}

\begin{algorithm}[htbp]
\DontPrintSemicolon
\KwIn{A closed curve $\Gamma$ with $\Gamma',\Gamma''$; a number of samples $k$.}
\KwOut{The inflection set $\mathcal{D}\subset\Sphere^2$, as a polyline and its antipode.}

$\mathcal{D}\gets\emptyset$\;
\For{$i\gets 0$ \textbf{to} $k$}{
  $t_i\gets 2\pi i/k$ \tcp*{$t_k$ and $t_0$ give the same point, closing the polyline}
  $B_i\gets\Gamma'(t_i)\times\Gamma''(t_i)\,/\,\|\Gamma'(t_i)\times\Gamma''(t_i)\|$ \tcp*{$h_{\pm B_i}$ is degenerate at $t_i$}
  \If{$i\geq 1$}{
    \lIf{$\scalprod{B_{i-1}}{B_i}<0$}{$B_i\gets -B_i$ \tcp*[f]{$B$ jumps to $-B$ where $\Gamma'\times\Gamma''=0$}}
    $\mathcal{D}\gets\mathcal{D}\cup[B_{i-1},B_i]\cup[-B_{i-1},-B_i]$ \tcp*{a segment and its antipode}
  }
}
\Return{$\mathcal{D}$}

\caption{Inflection set of a closed curve}
\label{alg:curve_inflection}
\end{algorithm}

\begin{algorithm}[htbp]
\DontPrintSemicolon
\KwIn{A closed curve $\Gamma$ with $\Gamma',\Gamma'',\Gamma'''$; a grid size $m$.}
\KwOut{The simultaneity set $\mathcal{C}\subset S^2$, as polylines and their antipodes, with the polylines of the two contact points on $\Gamma$.}
$\delta\gets 2\pi/m$, \quad $t_i\gets i\,\delta$, with indices modulo $m$\;
\tcp{1. The zero set of $F$ on the grid}
\lFor{$0\le i\le j<m$}{$G[i,j]\gets G[j,i]\gets F(t_i,t_j)$ \tcp*[f]{$F$ is symmetric}}
\For{each cell $[t_i,t_{i+1}]\times[t_j,t_{j+1}]$ with $i\le j$}{
  join the zeros of $G$ on its edges \tcp*{a saddle: by $F$ at the centre}
}
$\mathcal{P}\gets$ the segments, joined into paths \tcp*{paths end at the diagonal}
write each zero on a path as $(t,s)$ or $(s,t)$ \tcp*{whichever is nearer the last}
\tcp{2. Refine the paths, and close their ends}
\For{each pair $z=(t,s)$ on a path of $\mathcal{P}$ with $|s-t|>\delta$}{
  \tcp{Newton steps, undone if $z$ moves by more than $\delta$}
  \lFor{at most $10$ steps}{$z\gets z-F(z)\,\nabla F(z)/\|\nabla F(z)\|^2$}
}
\For{each path of $\mathcal{P}$ that ends at the diagonal, in the cell $[t_i,t_{i+1}]^2$}{
  $t^*\gets$ the zero of $F(t,t)$ in $[t_i,t_{i+1}]$, by bisection \tcp*{a torsion zero}
  append $(t^*,t^*)$ to the path \tcp*{the contact points merge}
}
\tcp{3. The directions}
$\mathcal{C}\gets\emptyset$\;
\For{each path of $\mathcal{P}$}{
  $v_{\text{prev}}\gets 0$ \tcp*{so the first $v$ is kept}
  \For{each pair $(t,s)$ on the path}{
    $v\gets\Gamma'(s)\times(\Gamma(t)-\Gamma(s))\,/\,\|\Gamma'(s)\times(\Gamma(t)-\Gamma(s))\|$, or $B(t)$ if $s=t$\;
    \lIf{$\scalprod{v_{\text{prev}}}{v}<0$}{$v\gets-v$ \tcp*[f]{as for $\mathcal{D}$}}
    append $\pm v$ to the polylines of $\mathcal{C}$, and $\Gamma(t)$, $\Gamma(s)$ to those of the contact points\;
    $v_{\text{prev}}\gets v$\;
  }
}
\Return{$\mathcal{C}$}
\caption{Simultaneity set of a closed curve}
\label{alg:curve_simultaneity}
\end{algorithm}

\begin{algorithm}[htbp]
\DontPrintSemicolon
\KwIn{A triangle mesh $\M$, with $N_i$ and $K_i$ at its vertices.}
\KwOut{The inflection set $\mathcal{D}\subset S^2$ as segments, with the segments of the parabolic curve drawn on $\M$.}
$\mathcal{D}\gets\emptyset$\;
\For{each triangle of $\M$ on which $K$ changes sign}{
  \tcp{skipped if $K_i$ is undefined at one of its vertices}
  \For{each of its two edges $(a,b)$ on which $K$ changes sign, with $a<b$}{
    $\mu\gets K_a/(K_a-K_b)$ \tcp*{from $a$: the triangles at the edge agree}
    $x\gets(1-\mu)\,p_a+\mu\,p_b$, \quad $n\gets\bigl((1-\mu)N_a+\mu N_b\bigr)/\|(1-\mu)N_a+\mu N_b\|$\;
  }
  output the segment $[x_1,x_2]$ of the parabolic curve \tcp*{none if $x_1=x_2$}
  $\mathcal{D}\gets\mathcal{D}\cup[n_1,n_2]\cup[-n_1,-n_2]$\;
}
\Return{$\mathcal{D}$}
\caption{Inflection set of a triangle mesh}
\label{alg:mesh_inflection}
\end{algorithm}

\begin{algorithm}[htbp]
\DontPrintSemicolon
\KwIn{A triangle mesh $\M$ with vertices $p_i$, normals $N_i$ and mean edge length $\ell$.}
\KwOut{The simultaneity set $\mathcal{C}\subset S^2$ as segments, with the segments of the contact points $p$ and $q$ on $\M$.}
$o\gets$ the centroid of the vertices \tcp*{any origin gives the same set}
\lFor{each vertex $p_i$}{$d_i\gets\scalprod{p_i-o}{N_i}$ \tcp*[f]{$\mathfrak{m}(p_i)=(N_i,d_i)$}}
$R\gets 2\max_i|d_i|+\ell$ \tcp*{$R>|d_i|$, so $E$ is injective}
$S\gets$ the triangles of $\M$, with the vertices $E(\mathfrak{m}(p_i))$, and again with $E(-\mathfrak{m}(p_i))$\;
$\mathcal{C}\gets\emptyset$\;
\For{each pair of triangles $f,g$ of $S$ that cross in a segment $I$}{
  \tcp{found by CGAL, once in each copy: one is kept}
  \lIf{$f,g$ come from triangles of $\M$ within $3\ell$}{\textbf{continue} \tcp*[f]{a fold}}
  \For{each end $x$ of $I$}{
    $v\gets x/\|x\|$\;
    $p,q\gets$ the points of $\M$ with the barycentric coordinates of $x$ in $f$ and in $g$\;
  }
  $\mathcal{C}\gets\mathcal{C}\cup[v_1,v_2]\cup[-v_1,-v_2]$, and output $[p_1,p_2]$ and $[q_1,q_2]$\;
}
\Return{$\mathcal{C}$}
\caption{Simultaneity set of a triangle mesh}
\label{alg:mesh_simultaneity}
\end{algorithm}

\begin{algorithm}[htbp]
\DontPrintSemicolon
\KwIn{A triangle mesh $\M$ with mean edge length $\ell$; rings $a$ and degree $d$ for the jets; a fit radius
  $\sigma$.}
\KwOut{The parabolic curve and the curves of pairs with a common tangent plane, as polylines, with their
  directions $\mathcal{D}$ and $\mathcal{C}$ on $S^2$.}
\tcp{1. The jet blend (skipped for $F$ given by a formula)}
fit the jets $(o_i;\,d_{1,i},d_{2,i},n_i;\,J_i)$ at the vertices \tcp*{none at the skipped vertices}
\lFor{each fitted vertex $i$}{$R_i\gets\sigma\cdot$ the mean length of the edges at $p_i$}
$F\gets\sum_iw_i\,g_i/\sum_iw_i$, with $\nabla F$ and $H_F$ \tcp*{the $w_i$ at $x$ from a hash grid}
\tcp{$F$ is undefined where $\sum_iw_i<\frac15\operatorname{median}_j\sum_iw_i(o_j)$}
\For{each vertex $p$ of $\M$}{
  \lFor{at most $30$ steps}{$p\gets p-F(p)\,\nabla F(p)/\|\nabla F(p)\|^2$}
  \tcp{undone if $p$ moves by more than $\max_iR_i$, or $F$ becomes undefined}
}
\tcp{2. Starting points, from the piecewise-linear sets}
$N_i\gets\nabla F(p_i)/\|\nabla F(p_i)\|$, \quad $K_i\gets K_F(p_i)$, at every vertex\;
$P\gets$ the ends of the segments of Algorithm~\ref{alg:mesh_inflection}\;
$Z\gets$ the ends of the segments of Algorithm~\ref{alg:mesh_simultaneity}, as pairs $(p,q)$\;
move each $x\in P$ onto $F=K_F=0$ and each $z\in Z$ onto $G=0$, by Newton\;
\tcp{in parallel; at most $30$ Newton steps, $40$ for pairs}
\tcp{dropped if it moves by more than $6\ell$, or if $\|p-q\|<\ell$}
\tcp{3. Continuation}
\For{each $z_0\in P\cup Z$ that is not on a curve traced before}{
  \For{each direction $t\in\{t(z_0),-t(z_0)\}$, with $t(z)$ the unit null vector of $J(z)$}{
    $z\gets z_0$ \tcp*{$(p,q)$ and $(q,p)$ are one pair}
    \While{$z$ has not met a curve traced before, or this one}{
      $z\gets$ Newton's method from $z+\ell\,t$ \tcp*{at most $20$ steps}
      \tcp{if it fails: from $\ell/2$, $\ell/4$, $\ell/8$; then the curve ends}
      $t_{\text{prev}}\gets t$, \quad $t\gets t(z)$ \tcp*{the curve ends if $J(z)$ loses rank}
      \lIf{$\scalprod{t_{\text{prev}}}{t}<0$}{$t\gets-t$ \tcp*[f]{keep going the same way}}
    }
  }
}
$\mathcal{D}\gets\pm\nabla F/\|\nabla F\|$ along the parabolic curves\;
$\mathcal{C}\gets\pm\nabla F(p)/\|\nabla F(p)\|$ along the curves of pairs \tcp*{the sign kept continuous}
\Return{$\mathcal{D}$, $\mathcal{C}$}

\caption{Inflection and simultaneity sets from the jet blend}
\label{alg:jet_blend}
\end{algorithm}

\end{document}